\documentclass[12pt]{article} 

\usepackage[a4paper,left=2.5cm,right=2.5cm,top=2.5cm,bottom=2.5cm]{geometry}

\usepackage{amsmath}  
         
\usepackage{amsthm}           
\usepackage{amssymb,amsfonts}
\usepackage{booktabs}          
\usepackage{cite}
\usepackage{placeins}
\usepackage{xcolor}      
\usepackage{listings}       
\usepackage{array}
\usepackage{multirow}
\usepackage{makecell}
       
\usepackage{microtype}     
\usepackage{bbm} 
\usepackage{setspace}
\usepackage{enumitem}   
\setitemize{itemsep=0pt}

\newtheorem{theorem}{Theorem}

\newtheorem{lemma}{Lemma}
\newtheorem{definition}{Definition}

\newtheorem{assumption}{Assumption}
\newtheorem{remark}{Remark}
\newtheorem{proposition}{Proposition}

\usepackage{graphicx,floatrow} 
\usepackage{float}            
\usepackage{subcaption}       
\usepackage{algorithm,algpseudocode}
\usepackage{appendix}       
\usepackage[numbers]{natbib} 
\usepackage[colorlinks=True,
            linkcolor=blue,
            anchorcolor=black,
            citecolor=blue
            ]{hyperref} 
\newcommand{\footremember}[2]{%
    \footnote{#2}
    \newcounter{#1}
    \setcounter{#1}{\value{footnote}}%
}

\newcommand{\rev}[1]{{#1}}
\newcommand{\gfix}[1]{#1}

\numberwithin{equation}{section}

\def\ba{\boldsymbol{a}}
\def\bb{\boldsymbol{b}}
\def\be{\boldsymbol{e}}
\def\bg{\boldsymbol{g}}
\def\bu{\boldsymbol{u}}
\def\bv{\boldsymbol{v}}
\def\bw{\boldsymbol{w}}
\def\bz{\boldsymbol{z}}
\def\bZ{\boldsymbol{Z}}
\def\bbeta{\boldsymbol{\beta}}

\def\bA{\boldsymbol{A}}
\def\betastar{\boldsymbol{\beta}^*}
\def\bDelta{\boldsymbol{\Delta}}
\def\betahat{\widehat{\boldsymbol{\beta}}}

\def\bH{\boldsymbol{H}}
\def\bG{\boldsymbol{G}}
\def\bX{\boldsymbol{X}}
\def\bx{\boldsymbol{x}}

\def\bmu{\boldsymbol{\mu}}
\def\btheta{\boldsymbol{\theta}}
\def\bbE{\mathbb{E}}
\def\bbR{\mathbb{R}}
\def\bSigma{\boldsymbol{\Sigma}}

\allowdisplaybreaks[2]

\graphicspath{{./figures/}}

\title{~\vspace{-20mm}\\Sparse Environment-Invariant Generalized Linear Model:\\From Statistics to Optimization\thanks{This work is supported by the National Key R\&D Program of China (No. 2023YFA1011100). }
 \vspace{-2mm}
}

\author{Yuxuan Feng\footnotemark[3],~ Shenglong Zhou\footremember{corr}{Corresponding author: Shenglong Zhou.}\footremember{bjtu1}{School of Mathematics and Statistics, Beijing Jiaotong University, Beijing 100044, China.},~ Xu Guo\footremember{bjnu}{School of Statistics, Beijing Normal University, Beijing 100875, China},~ Lingchen Kong\footnotemark[3]
 \footremember{bjtu2}{Email: 23111513@bjtu.edu.cn, shlzhou@bjtu.edu.cn,   xustat12@bnu.edu.cn, lchkong@bjtu.edu.cn.}
}
\date{~}

\usepackage{abstract}
\begin{document}

\raggedbottom
	
	\maketitle
 
	\vspace{-30mm}
	\begin{abstract}
    \noindent \textbf{Abstract:}  Learning invariant predictive relationships across heterogeneous environments is crucial for out-of-distribution generalization and stable feature identification. In high-dimensional settings, covariate collinearity and spurious associations can impede identification of the invariant signal and recovery of its sparse support. To address these issues, we propose a sparse environment-invariant generalized linear model (SEIG) estimator for high-dimensional data. From a statistical perspective, we establish a novel population identifiability condition based on environmental heterogeneity, together with non-asymptotic estimation error bounds and support recovery guarantees. From an optimization perspective, we introduce a sharp-peak function to construct a continuous exact penalty model that shares the original problem's global minimizers, and develop an alternating proximal gradient descent algorithm exploiting the closed-form proximal operator of the sharp-peak penalty. Under suitable assumptions, we establish finite-step binary identification, convergence of the entire sequence, and a local linear convergence rate, together with an algorithmic estimation error bound and conditional global convergence. Numerical experiments on synthetic and yeast gene knockout data demonstrate the effectiveness of the proposed method for invariant feature selection and prediction.

    \vspace{1mm}

        \end{abstract}
        
    %{
    %\singlespacing
    %\tableofcontents
    %}	 

    \section{Introduction}
    \label{sec:introduction}
    
    % Regression models are fundamental tools for predicting outcomes and uncovering relationships between variables. From the classic ordinary least squares method to modern high-dimensional techniques such as Lasso \citep{tibshirani1996regression}, the goal has been to build models that are both accurate and interpretable. However, a critical challenge arises when data are collected from multiple environments or domains, where the underlying data distributions may shift. In such cases, traditional regression methods that focus solely on prediction accuracy within a single environment often fail to generalize, as they may capture spurious correlations that are not invariant across environments.

    Supervised learning models, including regression and classification methods, have played a fundamental role in predicting outcomes and uncovering relationships between variables. Classical approaches such as generalized linear models (GLMs) provide interpretable frameworks for modeling the relationship between predictors and responses. With the increasing availability of high-dimensional data, regularized methods including Lasso \citep{tibshirani1996regression}, SCAD \citep{fan2001variable}, adaptive Lasso \citep{zou2006adaptive}, and Elastic Net \citep{zou2005regularization} have been developed to achieve sparse and interpretable estimation.  However, these methods do not explicitly enforce stability across heterogeneous environments.  When data are collected from multiple environments or domains with heterogeneous distributions, models optimized for predictive performance in observed environments may capture environment-specific associations rather than stable underlying relationships, leading to poor generalization under distribution shifts.

    In many scientific and engineering applications, data are naturally collected across multiple environments, experimental conditions, or domains, where distributions may vary due to interventions \citep{peters2016causal}, selection mechanisms \citep{moreno2012unifying}, or shifts in underlying mechanisms \citep{rothenhausler2021anchor}. Such heterogeneity arises in genetic studies integrating the genome-wide association study summary data from different populations \citep{hou2025mreills}, climate change detection across climate models with different representations of internal variability \citep{sippel2021robust}, and real-world prediction tasks across hospitals, camera locations, and geographic regions \citep{koh2021wilds}.  In these scenarios, both regression and classification tasks may suffer from distribution shifts, making it challenging to construct models that remain reliable across unseen environments. This motivates the development of learning strategies that can identify invariant predictive relationships rather than relying on environment-specific correlations.

    \subsection{Environment-Invariant Models}

A fundamental assumption in invariant learning is that although marginal distributions may change across environments, the conditional relationship between predictors and responses can remain stable and reflect the causal mechanism. Based on this principle, several approaches have been proposed for causal inference and stable prediction, including invariant causal prediction \citep{peters2016causal},  invariant models for causal transfer learning \citep{rojas2018invariant}, and stabilized regression \citep{pfister2021stabilizing}. Optimization-based approaches, including invariant risk minimization \citep{arjovsky2019invariant} and CoCo \citep{yin2024optimization}, incorporate invariance requirements into learning objectives. Meanwhile, neural adversarial approaches provide a flexible framework for learning invariant relationships across heterogeneous environments \citep{gu2025causality}.

Despite these advances, invariant learning still faces challenges in both statistical analysis and computation. First, identifying invariant predictors requires assumptions on the underlying mechanisms and environmental heterogeneity, which may be difficult to verify in practice \citep{peters2016causal,rojas2018invariant}. Second, invariant risk minimization offers greater modeling flexibility but leads to nonconvex optimization problems when implemented with neural networks \citep{arjovsky2019invariant}. Establishing statistical guarantees together with convergence guarantees for the associated algorithms remains an important challenge.

    To address these challenges, \citet{fan2024environment} introduced the environment-invariant linear model (EILM). Specifically, a response variable $Y \in \mathbb{R}$ is predicted using a function of an explanatory vector $\bX \in \mathbb{R}^p$, leveraging data collected from $E$ environments $[E]:=\{1,2,\ldots,E\}$. Each environment $e \in [E]$ consists of $n_e$ independent and identically distributed (IID) random samples $\{(\bX_i^{(e)}, Y_i^{(e)})\}_{i=1}^{n_e}$ drawn from an environment-specific joint distribution $\mu^{(e)}$, which may vary across environments.  The EILM assumes that 
    \begin{align}\label{Model:ELGLM-Fan}
    Y^{(e)} =  \left\langle \bbeta _{S^*}^*,  \bX_{S^*}^{(e)} \right\rangle +   \varepsilon^{(e)}, \qquad\text{with} ~~ \bbE\left[ \varepsilon^{(e)} \big| \bX_{S^*}^{(e)}\right] \equiv 0, \quad \forall~ e \in [{E}], 
    \end{align}
    where $ \varepsilon^{(e)}$ is the noise in environment $e$, the index set $S^*$ contains environment-invariant variables, namely, $ S^* = \{ j\in[p] \mid \beta_j^* \neq 0 \} $, and  the model parameters $ \bbeta ^* $ are invariant across environments. Here,  $\langle \ba,  \bb\rangle:=\sum_{i=1}^p a_i b_i$ represents the inner product of $\ba \in \mathbb{R}^p$ and $\bb\in \mathbb{R}^p$, and $\ba _S\in \mathbb{R}^{|S|}$ denotes a sub-vector obtained by removing  $a_i$ for all $i \notin S$, where $|S|$ is the cardinality of $S$.  The goal is to estimate both $ \bbeta ^* $ and $ S^*$. To achieve this, \citet{fan2024environment}  introduced the environment-invariant linear least squares (EILLS) estimator,  
     \begin{equation}\label{EIGLM-Fan}
   \widehat{\bbeta}_{\text{EILLS}}\in \underset{\bbeta \in\mathbb{R}^p}{\rm argmin}~\frac{1}{E}\sum_{e=1}^E   \left[\widehat{G}^{(e)}(\bbeta )
    +  \gamma   \sum_{j=1}^p \mathbbm{1}\{\beta_j \neq 0\}  \left(  \nabla_j \widehat{G}^{(e)}(\bbeta )\right)^2 \right],
    \end{equation}
where $\gamma>0$, $\mathbbm{1}\{\cdot\}$ denotes the indicator function, and
    $$ \widehat{G}^{(e)}(\bbeta )=  \frac{1}{n_e}\sum_{i=1}^{n_e}\left(\langle \bbeta , \bX_i^{(e)}\rangle - Y_i^{(e)}\right)^2,\qquad\nabla_j \widehat{G}^{(e)}(\bbeta ) := \frac{d \widehat{G}^{(e)}(\bbeta )}{d\beta_j}.$$
EILLS exploits heterogeneity across environments to identify the invariant coefficients. For high-dimensional settings, \citet{fan2024environment} further introduced an $\ell_0$-penalized EILLS estimator by adding $\lambda\|\bbeta\|_0$ to the objective in \eqref{EIGLM-Fan} and established variable selection consistency under suitable conditions. Here, $\lambda>0$ and $\|\bbeta\|_0$ counts the nonzero coefficients. However, the model does not address nonlinear cases such as classification problems, optimization algorithms tailored to high-dimensional settings are not provided, and the resulting procedures may not be computationally efficient in large-scale settings.

 Based on the work of \citet{fan2024environment},  \citet{knight2025fast}  extended the EILM to  the environment-invariant generalized linear model (EIGLM) and introduced the fast invariant generalized linear model (FILM) estimator. For simplicity, we omit the environment-specific intercepts. Whenever the minimum is attained, the FILM estimator is $\widehat{\bbeta}_{\mathrm{FILM}}=\widehat{\ba}\odot\widehat{\bb}$, where
     \begin{equation}\label{EIGLM-Knight}
  (\widehat{\ba},\widehat{\bb})\in \underset{\ba\in\mathbb{B}^p,\,\bb\in\mathbb{R}^p}{\rm argmin} \left\{\frac{1}{E}\sum_{e=1}^E\left[\widehat L^{(e)}(\ba\odot\bb)+\gamma\|\ba\odot\nabla\widehat L^{(e)}(\ba\odot\bb)\|_2^2\right]
  +\lambda\sum_{j=1}^p a_j(1-a_j)\right\}.
    \end{equation}
    Here, $\mathbb{B}^p:= \{\ba\in\mathbb{R}^p\mid 0\leq a_i \leq 1,i\in[p]\}$, $ \ba \odot \bb $  represents the Hadamard  product of two vectors $\ba\in\mathbb{R}^p$ and $\bb\in\mathbb{R}^p$, and
    $$\widehat{L}^{(e)}(\bbeta )= \frac{1}{n_e}\sum_{i=1}^{n_e}\widehat{\ell}\left(\langle \bbeta , \bX_i^{(e)}\rangle, Y_i^{(e)}\right).$$
Here, the loss function $\widehat{\ell}$ is determined by the invertible link function in the generalized linear model, introduced in Section \ref{sec:model}. The FILM formulation relaxes the binary selection variables to the interval $[0,1]$ and introduces a penalty to encourage binary solutions. However, it remains unclear from their analysis whether the continuous relaxation preserves the global minimizers of its binary counterpart. To solve problem \eqref{EIGLM-Knight}, \citet{knight2025fast} proposed an iterative alternating minimization algorithm, in which quadratic surrogates were used to approximate the non-convex objective function to improve computational efficiency. However, the statistical theory for the generalized linear extension remains to be fully developed. Convergence guarantees for the proposed algorithm and optimization algorithms tailored to high-dimensional settings also remain open.
    
 In high-dimensional settings, explicit control over the number of selected predictors is particularly useful when the goal is to identify a parsimonious set of invariant features. Both $\ell_1$ and $\ell_0$ penalties promote sparsity, but they control model size only indirectly through a tuning parameter. An $\ell_1$ penalty also shrinks nonzero coefficients towards zero. We therefore impose an $\ell_0$ constraint that bounds the number of selected predictors without penalizing the magnitudes of their coefficients. 

\subsection{Contributions} 

The main contributions of this paper lie in developing a unified framework
for sparse environment-invariant learning, integrating statistical guarantees
with rigorous optimization theory and efficient algorithms. 
The key contributions are summarized as follows. 

\begin{itemize}[topsep=2pt,leftmargin=22pt]

\item[(a)] \textbf{SEIG with explicit sparsity control.}
We extend the EILM to the EIGLM with an explicit sparsity($\ell_0$) constraint that includes a broad class of GLMs. The extended model is then addressed by a  SEIG estimator through the $\ell_0$-constrained optimization. The proposed formulation simultaneously exploits cross-environment invariance and sparsity, enabling stable feature identification in high-dimensional heterogeneous data.  

\item[(b)] \textbf{Statistical guarantees for SEIG.}
We establish a comprehensive statistical theory for the proposed SEIG estimator. Under suitable regularity conditions, we prove that the population objective uniquely identifies the true invariant parameter. Furthermore, we derive non-asymptotic $\ell_2$ estimation error bounds and establish support recovery guarantees, providing high-probability guarantees for retaining true invariant predictors and excluding
the identified spurious variables.

\item[(c)] \textbf{Optimization theory and convergence analysis.}
We reformulate the original SEIG optimization problem as a sparsity-constrained binary integer program via binary decomposition. By introducing a sharp-peak function, we develop an exact penalty framework that transforms the integer program into a continuous optimization problem. We prove the equivalence between the original sparse estimator, the binary reformulation, and the penalty model at the global optimum. Based on the penalty model, we then characterize first-order optimality conditions through P-stationary points, which enables us to develop an alternating proximal gradient descent (APGD) algorithm with closed-form proximal updates. We prove finite-step binary identification, convergence of the entire sequence, and linear convergence rates under mild assumptions. Moreover, under suitable conditions, we establish that the algorithmic limit point is a global minimizer of the SEIG estimator and satisfies the non-asymptotic estimation error bound of Theorem~\ref{thm:l2-error-bound}.

 \item[(d) ] \textbf{Empirical validation.}
Numerical experiments on synthetic linear and logistic regression
models demonstrate the effectiveness of the proposed method. The results show that
SEIG accurately identifies invariant features, achieves reliable support recovery, and
exhibits favorable estimation performance across multiple heterogeneous environments. Furthermore, experiments on yeast gene knockout data assess predictive performance on held-out intervention samples and evaluate whether the fitted models select the strong-intervention genes.

\end{itemize}

   \begin{table}[!t]
		\renewcommand{\arraystretch}{1.2}\addtolength{\tabcolsep}{0.0pt}
		\centering
		\caption{Notation.}\label{tab:notation}
			\begin{tabular}{ll}
				\hline 
			  	Notation    & Description \\ \hline 
				$[p]$ & $ \{1,2,\cdots,p\}$.  \\ 
				$\overline{S}$  & The complement of $S\subseteq [p]$, i.e., $\overline{S}=[p]\setminus S$.\\
				$|S|$  & The cardinality of $S\subseteq [p]$.\\
				$\Vert \ba \Vert$ & Euclidean norm  of $\ba$.\\
				$\Vert \ba \Vert_0$ & Number of nonzero entries of $\ba$.\\
                $\Vert \bA \Vert_{\mathrm{op}}$ & Operator norm (spectral norm) of $\bA$, i.e., $\Vert \bA \Vert_{\mathrm{op}}=\sup_{\Vert \bx\Vert=1}\Vert \bA\bx\Vert$.\\
				$\Gamma(\ba )$ & $ \{i \in [p] \mid a_i \neq 0\}$, i.e., the support of $\ba$.\\
				$\{0,1\}^p$ & $ \{\ba\in\mathbb{R}^p \mid a_i\in\{0,1\},~i\in[p]\}$.\\
				$\mathbb{B}^p,~ \mathbb{B}$   &$ \{\ba\in\mathbb{R}^p\mid a_i\in[0,1],~i\in[p]\},~ \mathbb{B}=\mathbb{B}^1$.\\

				$\mathbb{S}$ & $ \{\ba \in \mathbb{R}^p \mid \Vert \ba \Vert_0 \leq s\}$.\\
				
				$\mathbb{F}$ & $\mathbb{S} \cap \{0,1\}^p$.\\
				$\mathbb{K}$ & $ \mathbb{S} \cap \mathbb{B}^p$.\\
				%$\mathbbm{1}(a \neq 0)$ & $\mathbbm{1}(a \neq 0)=1$ if $a\neq 0$ and $0$ otherwise \\               
                $\mathbb{U}(T)$ & $\left\{\ba\in\mathbb{R}^p:\|\ba\|=1,\;\Gamma(\ba)\subseteq T \right\}$. \\
                $\mathbb{N}_B $ & $\{\bbeta\in \mathbb R^p:\|\bbeta\|< B\}$,\\
				$ \mathbbm{1}(\ba \neq {\bf 0})$ & ${(\mathbbm{1}(a_1 \neq 0),\ldots,\mathbbm{1}(a_p \neq 0))^\top}$ with ${\mathbbm{1}(t \neq 0)=1}$ if ${t\neq 0}$ and $0$ otherwise.\\
				$ \delta_\Omega(\ba)$ & $\delta_\Omega(\ba)=0$ if $\ba\in\Omega$ and $\infty$ otherwise, i.e., the indicator function.\\
				$ \ba \odot \bb $ & $\ba \odot \bb =(a_1b_1,\ldots,a_pb_p)^\top$, i.e., the Hadamard  product of $\ba$ and $\bb\in\mathbb{R}^p$.\\
%			 	$ \ba^2 $ & $\ba \odot \ba$ \\				
				$ \mathbf{D}(\ba )$ & A diagonal matrix  with diagonal entries formed by $\ba $.\\
				%$\mathbf{D}(\bbeta )$ &$\text{Diag}(\mathbbm{1}(\beta_1\neq0),\mathbbm{1}(\beta_2\neq0),\ldots,,\mathbbm{1}(\beta_p\neq0))\in\mathbb{R}^{p\times p}$\\				
				$\widehat{L}(\bbeta )$ & $(\widehat{L}^{(1)}(\bbeta ),\widehat{L}^{(2)}(\bbeta ),\ldots, \widehat{L}^{(E)}(\bbeta ))^\top\in\mathbb{R}^{{E}}$.\\
				$\nabla \widehat{L}^{(e)}(\bbeta )$ & Gradient of $\widehat{L}^{(e)}(\bx )\in\mathbb{R}^{p}$ at $\bx=\bbeta$.\\
				$\nabla \widehat{L}^{(e)}(\ba\odot  \bb)$ & Gradient of $\widehat{L}^{(e)}(\bx )\in\mathbb{R}^{p}$ at $\bx=\ba\odot  \bb$.\\
				$\nabla \widehat{L}(\bbeta )$ &$(\nabla \widehat{L}^{(1)}(\bbeta ),\nabla \widehat{L}^{(2)}(\bbeta ),\ldots, \nabla \widehat{L}^{(E)}(\bbeta ))\in\mathbb{R}^{p\times {E}}$.\\
				$\nabla_{\ba } H(\ba , \bb )$	 & Partial gradient of $H(\bx , \bb )$ at $\bx=\ba$.\\
				$\nabla_{\bb } H(\ba , \bb )$	 & Partial gradient of $H(\ba , \mathbf{y} )$ at $ \mathbf{y}=\bb$.\\
				$\lambda_{\min}(\bSigma)$ & The smallest eigenvalue of $\bSigma$.\\
					$\lambda_{\max}(\bSigma )$ & The largest eigenvalue of $\bSigma$.\\
					 $\bX_S$ (or $\ba_S$) & The sub-vector ($\in \mathbb{R}^{|S|}$) of $\bX$ (or $\ba$) indexed by $S$.\\
					$\bH_{S,:}$ & The sub-matrix ($\in\mathbb{R}^{|S|\times p}$)  containing the rows of $\bH$ indexed by $S$.\\
				 	 			\hline \end{tabular} 
	\end{table}

\subsection{Organization} 

%The remainder of this paper is organized as follows. Section \ref{sec:Preliminaries} introduces preliminary results on sharp-peak functions and proximal operators. Section \ref{sec:model} presents the proposed EIGLM model and establishes its statistical guarantees, including identifiability, non-asymptotic estimation error bounds, and support recovery consistency. Section \ref{sec:Exact Penalty Theory} reformulates the sparse estimation problem as a binary optimization model and develops an exact penalty framework together with its theoretical properties. Section \ref{sec:algorithm} proposes an alternating proximal gradient descent algorithm and provides comprehensive convergence analysis. Numerical experiments are reported in Section \ref{sec:experiments}. Section \ref{sec:conclusion} concludes the paper. All technical proofs are deferred to Appendix \ref{appendix}.

The remainder of this paper is organized as follows.
Section \ref{sec:model} presents the EIGLM and the SEIG estimator, together with statistical guarantees on identifiability, estimation error, and variable selection.
Section \ref{sec:Exact Penalty Theory} develops the binary reformulation, exact penalty model, and related optimality and equivalence results.
Section \ref{sec:algorithm} proposes an APGD algorithm and establishes its convergence properties.
Section \ref{sec:experiments} reports simulation and real-data experiments.
Finally, Section \ref{sec:conclusion} concludes the paper and discusses future research directions. Technical proofs are provided in Appendix \ref{appendix}.
    
 We end this section by introducing all notation used in this paper. Vectors are written using bold lowercase letters, e.g., $\bbeta , \ba , \bb \in \mathbb{R}^p$, while scalars are written in standard form, e.g., $p, \sigma, a_i$. For  any vector  $\ba \in \mathbb{R}^p$,  $a_i$ denotes its $i$-th component. Other useful notation is summarized in Table \ref{tab:notation}. 
Function $f:\Omega\to\mathbb{R}\cup\{\infty\}$ is said to be $L$-strongly   smooth and $\ell$-strongly convex on $\Omega\subseteq\mathbb{R}^p$ if there is $L> 0$ and $\ell> 0$ such that
 \begin{align*}
    f(\bx) &\leq f(\bw) + \langle \nabla f(\bw), \bx - \bw \rangle + ( {L}/{2})\|\bx - \bw\|^2,\quad \forall\ \bx,\bw \in \Omega,\\
    f(\bx) &\geq f(\bw) + \langle \nabla f(\bw), \bx - \bw \rangle + ( {\ell}/{2})\|\bx - \bw\|^2,\quad ~\forall\ \bx,\bw \in \Omega.
   \end{align*}
For a lower semicontinuous function $f : \mathbb{R}^p \to   \mathbb{R}\cup\{\infty\}$, the definition of the (limiting) subdifferential
    denoted by $\partial f$ can be found in \citet[Definition 8.3]{rockafellar1998variational}. 
  
%   Finally, for notational convenience, let
%\begin{equation}\label{def-L-D}
%\begin{aligned}
%L(\bbeta ) &:= \Big(L^1(\bbeta ),L^2(\bbeta ),\ldots, L^{{E}}(\bbeta )\Big)^\top\in\mathbb{R}^{{E}},\\
%\nabla L(\bbeta ) &:= \Big(\nabla L^1(\bbeta ),\nabla L^2(\bbeta ),\ldots, \nabla L^{{E}}(\bbeta )\Big)\in\mathbb{R}^{p\times {E}},\\\mathbf{D}(\bbeta ) &:= \text{Diag}\Big(\mathbbm{1}(\beta_1\neq0),\mathbbm{1}(\beta_2\neq0),\ldots,,\mathbbm{1}(\beta_p\neq0)\Big)\in\mathbb{R}^{p\times p},
%\end{aligned}
%\end{equation}
%where $ \text{Diag}(\bbeta )$ is a diagonal matrix with diagonal entries formed by $\bbeta $.
%   \subsection{Normal cones}\label{sec:norm-cones}

    \section{Sparse Environment-Invariant GLM}
    \label{sec:model}
   In this section, we describe the EIGLM, formulate the SEIG estimator, and establish its statistical properties under suitable assumptions.
    \subsection{Model Descriptions}
    Given $E$ environments, each environment $e \in [E]$ contains $n_e$ IID  random samples $\{(\bX_i^{(e)}$, $Y_i^{(e)})$ $\}_{i=1}^{n_e}$, which are IID copies of the random pair $(\bX^{(e)},Y^{(e)})$ drawn from an environment-specific distribution. The observed dataset is denoted by $\mathcal{D}^{(e)}:= \{(\bx_i^{(e)}, y_i^{(e)})\}_{i=1}^{n_e}$, where $(\bx_i^{(e)}, y_i^{(e)})$ represents the realization of $(\bX_i^{(e)}, Y_i^{(e)})$. The data are assumed to obey the following  EIGLM,
    \begin{equation}\label{eq:invariant_glm}
    \bbE\left[Y^{(e)}~\Big|~ \bX_{S^*}^{(e)}\right] = \psi \left(\Big\langle  \bbeta_{S^*}^*,   \bX_{S^*}^{(e)}\Big \rangle \right), \qquad \forall~ e \in [E], \tag{EIGLM}
    \end{equation}
    where $\bbeta^* $ is a coefficient vector shared across all
    environments,  $ S^* = \Gamma(\bbeta^*)$ denotes the support of the invariant variables, and $\psi$ is a known invertible mean function (the inverse link). The corresponding residual in \eqref{eq:invariant_glm} is given by
    \begin{equation}\label{Model:ELGLM}
        \varepsilon^{(e)} = Y^{(e)} - \psi \left(\Big\langle   \bbeta_{S^*}^* , \bX_{S^*}^{(e)}\Big \rangle \right) ~~ \text{with} ~~ \bbE\left[\varepsilon^{(e)} ~\Big|~ \bX_{S^*}^{(e)}\right]=0,\qquad \forall~e\in  [{E}].
    \end{equation} 
    Let $\Psi$ denote the primitive function of $\psi$, namely, $\Psi'(t) = \psi(t)$. The population negative log-likelihood loss and its empirical counterpart are defined as
    \begin{equation}\label{def-Le-hat} 
    \begin{aligned}
        L^{(e)}(\bbeta) &:= \bbE\Big[\Psi\left( \langle\bbeta, \bX^{(e)} \rangle\right) - Y^{(e)}  \langle\bbeta, \bX^{(e)} \rangle\Big],\\
        \widehat{L}^{(e)}(\bbeta ) &:= \dfrac{1}{n_e} \sum_{i=1}^{n_e} \Big[\Psi(\langle\bbeta, \bX_i^{(e)}\rangle) - Y_i^{(e)} \langle\bbeta, \bX_i^{(e)}\rangle\Big].
    \end{aligned}  
    \end{equation}
    Based on these losses, we define the population objective function and its empirical version as
%    \begin{equation}\label{eq:def-pop-loss}
%   \begin{aligned}
%    F(\bbeta )&:= \frac{1}{{E}}\sum_{e=1}^E \left[ L^{(e)}(\bbeta )
%    +    \lambda   \sum_{j=1}^p \mathbbm{1}\{\beta_j \neq 0\}   \left(\nabla L^{(e)}(\bbeta )\right)_j^2 \right],\\
%    \widehat{F}(\bbeta )&:= \frac{1}{{E}}\sum_{e=1}^E  \left[  \widehat{L}^{(e)}(\bbeta )
%    +    \lambda  \sum_{j=1}^p \mathbbm{1}\{\beta_j \neq 0\}   \left(\nabla \widehat{L}^{(e)}(\bbeta )\right)_j^2\right],
%     \end{aligned}  
%    \end{equation}
        \begin{equation}\label{eq:def-pop-loss}
   \begin{aligned}
    F(\bbeta )&:= \frac{1}{{E}}\sum_{e=1}^E \left[ L^{(e)}(\bbeta )
    +    \lambda   \Big\| \mathbbm{1}\{\bbeta \neq {\bf 0}\}\odot   \nabla L^{(e)}(\bbeta )\Big\|^2 \right],\\
    \widehat{F}(\bbeta )&:= \frac{1}{{E}}\sum_{e=1}^E  \left[  \widehat{L}^{(e)}(\bbeta )
    +    \lambda  \Big\|  \mathbbm{1}\{\bbeta\neq {\bf 0}\}\odot \nabla \widehat{L}^{(e)}(\bbeta )\Big\|^2\right],
     \end{aligned}  
    \end{equation}
    where ${\lambda>0}$ is the penalty parameter. 
    Our goal is to estimate both $ \bbeta^* $ and $ S^* $ from  the pooled data $ \mathcal{D}^{(1)} \cup\mathcal{D}^{(2)}\cup\ldots\cup\mathcal{D}^{(E)}$.  To achieve this, we propose the sparse environment-invariant GLM
(SEIG) estimator through the following sparsity-constrained optimization, 
        \begin{equation}\label{eq:beta_hat}
\widehat{\bbeta} \in \underset{\bbeta }{\rm argmin}~ \left\{ \widehat{F}(\bbeta ) \mid \bbeta \in\mathbb{S}\right\}, \tag{SEIG} \end{equation}
where $\mathbb S$ is the sparse set defined in Table~\ref{tab:notation}
and ${s\in[1,p]}$ is a pre-specified sparsity. When a global minimizer exists,
let $\betahat$ denote any such a minimizer. The objective $\widehat F$ combines the pooled empirical risk with an invariance penalty that encourages the selected predictors to have small empirical gradients across environments. Parameters $\lambda$ and $s$ separately control the strength of the invariance penalty and the maximum number of selected predictors.

    \subsection{Assumptions}\label{sec:statistical properties}
    Before stating the assumptions used in the sequel,   we define the pooled risk $ R(\bbeta)$ and invariance penalty $J(\bbeta)$ and their empirical counterparts $ \widehat  R(\bbeta)$ and $\widehat J(\bbeta)$ by
    \begin{equation}\label{def-pooled-population-risk}
    \begin{aligned}
    R(\bbeta)&:=\frac{1}{E}\sum_{e=1}^E L^{(e)}(\bbeta),
    &\qquad \widehat R(\bbeta)&:=\frac{1}{E}\sum_{e=1}^E\widehat L^{(e)}(\bbeta),\\
    J(\bbeta)&:=\frac{1}{E}\sum_{e=1}^E
    \bigl\|(\nabla L^{(e)}(\bbeta))_{\Gamma(\bbeta)}\bigr\|^2,
    &\qquad \widehat J(\bbeta)&:=\frac{1}{E}\sum_{e=1}^E
    \bigl\|(\nabla\widehat L^{(e)}(\bbeta))_{\Gamma(\bbeta)}\bigr\|^2.
    \end{aligned}
    \end{equation}
    The objectives in \eqref{eq:def-pop-loss} can then be written as
    \[
    F(\bbeta)=R(\bbeta)+\lambda J(\bbeta),\qquad
    \widehat F(\bbeta)=\widehat R(\bbeta)+\lambda\widehat J(\bbeta).
    \]

    \begin{assumption}[Data independence]\label{ass:data}
    For each $e\in [E]$, $ (\bX_1^{(e)}, Y_1^{(e)}), \dots, (\bX_{n_e}^{(e)}, Y_{n_e}^{(e)}) $ are IID copies of $(\bX^{(e)}, Y^{(e)})$. Data across different environments are independent.
    \end{assumption}
%Assumption~\ref{ass:data} specifies the sampling scheme rather than requiring the environments to have the same distribution. Observations are identically distributed only within each environment, while their distributions may vary across environments. The independence assumptions facilitate concentration bounds for the environment-specific empirical risks and scores, followed by uniform control over the $E$ environments. Such independent-sample concentration arguments are standard in non-asymptotic statistics; see \citet{vershynin2018high,wainwright2019high}.

    \begin{assumption}[Sub-Gaussian covariates]\label{ass:subg_cov}
    For each environment $e\in [E]$, $\bbE[\bX^{(e)}]=0$ and the covariance matrix $\bSigma^{(e)} = \bbE[\bX^{(e)}\bX^{(e)\top}]$ satisfies
    \[
    0 < \kappa_L < \lambda_{\min}(\bSigma^{(e)}) \le \lambda_{\max}(\bSigma^{(e)}) \le \kappa_U < +\infty,
    \]
    for some constants $\kappa_L, \kappa_U > 0$. Moreover, there is a $\sigma_x \ge 1$ such that for all $\boldsymbol{v}\in\bbR^p$,
    \[
    \bbE\left[\exp(\langle\boldsymbol{v}, \bX^{(e)}\rangle)\right] \le \exp\left({(\sigma_x^2/2) \langle\boldsymbol{v}, \bSigma^{(e)} \boldsymbol{v}\rangle}\right).
    \]
    Equivalently, $\langle\boldsymbol{v}, \bX^{(e)}\rangle$ is sub-Gaussian with parameter $\sigma_x \sqrt{\langle\boldsymbol{v}, \bSigma^{(e)} \boldsymbol{v}\rangle}$.
    \end{assumption}
%The sub-Gaussian moment-generating-function bound in Assumption~\ref{ass:subg_cov} controls the tails of every linear projection of the covariates, and the uniform eigenvalue bounds prevent population-level degeneracy and uncontrolled scale variation across environments. In particular, if $\bX^{(e)}\sim N(0,\bSigma^{(e)})$, then the displayed moment bound holds with $\sigma_x=1$. These conditions underlie the concentration of empirical gradients and quadratic forms, see \citet{vershynin2018high,wainwright2019high}. The lower eigenvalue bound concerns the {population} covariance and does not require an invertible sample covariance when $p>n_e$.

    \begin{assumption}[Sub-Gaussian noise]\label{ass:subg_noise}
  Let $S^*$ and $\varepsilon^{(e)} $ be defined in (\ref{eq:invariant_glm}) and (\ref{Model:ELGLM}).  There exists a constant $\sigma_\varepsilon \ge 1$ such that for all $e\in [E]$ and $t\in\bbR$,
    \[
    \bbE[\exp(t\varepsilon^{(e)})] \le \exp\left( {\sigma_\varepsilon^2 t^2 }/{ 2}\right).
    \]
    \end{assumption}

Assumptions~\ref{ass:data}--\ref{ass:subg_noise} jointly specify the sampling scheme and tail behavior. The observations are IID within each environment and independent across environments, while the distributions may differ across environments. The sub-Gaussian conditions control the tails of covariate projections and regression residuals, and the covariance eigenvalue bounds prevent degeneracy and uncontrolled scale variation. Together, these conditions support concentration bounds for the empirical risks and score terms. They are satisfied, for example, by Gaussian covariates and Gaussian additive noise in linear regression. For binary logistic responses, the residual is bounded and hence sub-Gaussian by Hoeffding's lemma. See \citet{vershynin2018high,wainwright2019high} for the relevant concentration tools.

    \begin{assumption}[ {Smoothness and convexity of $\Psi$}]\label{ass:smooth_phi}
     The function $\Psi$ is twice continuously differentiable and strictly convex. There is an $L_\psi >0$ such that $0 < \psi'(t) \le L_\psi, \forall~t\in\bbR$.
  % Function $\psi$ is twice continuously differentiable and strictly convex. There exist constants $0 < C_\psi \le L_\psi < \infty$ such that $C_\psi \le |\psi'(t)| \le L_\psi$ for all $t\in\bbR$.
    \end{assumption}

For the canonical GLM loss in \eqref{def-Le-hat}, $\psi'=\Psi''$ and, whenever differentiation under the expectation is justified,
$\nabla^2L^{(e)}(\bbeta)=\mathbb E[\psi'(\langle\bbeta,\bX^{(e)}\rangle)\bX^{(e)}\bX^{(e)\top}]$.
Thus the positive derivative ensures convexity, while the upper bound gives $\nabla^2L^{(e)}(\bbeta)\preceq L_\psi\bSigma^{(e)}$. The assumption includes linear regression ($\psi'(t)=1$) and logistic regression ($0<\psi'(t)\leq1/4$). Unlike a global lower bound on $\psi'$, strict positivity alone does not provide a dimension-uniform strong-convexity modulus. {The required bound is imposed} in the following Assumption~\ref{ass:population-risk-geometry}. Related GLM arguments appear in \citet[Section~4.4]{negahban2012unified}.

    \begin{assumption}[Local strong convexity and coercivity]
    \label{ass:population-risk-geometry}
    There exist constants $B>\|\betastar\|$, $\kappa_B>0$, and $ \gamma_B >0$
    such that when $ \bbeta \in \mathbb{N}_B :=\{\bbeta\in \mathbb R^p:\|\bbeta\|< B\}$,
    \[
    \langle\bv,\nabla^2R(\bbeta)\bv\rangle\ge\kappa_B\|\bv\|^2
    \qquad \forall~ \bv\in\bbR^p,
    \]
    and when $\bbeta\in \mathbb S\setminus \mathbb{N}_B$,
    \begin{equation}\label{eq:population-coercivity}
    R(\bbeta)\ge \max\{R(0),R(\betastar)\}
    +\frac{2 {\gamma_B}}{B}\|\bbeta\|.
    \end{equation}
    \end{assumption}

Assumption~\ref{ass:population-risk-geometry} combines two requirements. The Hessian lower bound ensures local strong convexity throughout $\mathbb N_B$, while the second inequality requires the population risk to grow at least linearly along $\gfix{\mathbb S}\setminus \mathbb{N}_B$, thereby localizing empirical minimizers. For linear regression, positive definiteness of the pooled covariance (i.e., Assumption \ref{ass:subg_cov}) makes both conditions readily satisfied once $B$ is sufficiently large. For binary logistic regression, the first condition can be satisfied on any fixed bounded ball under Assumptions \ref{ass:subg_cov} and \ref{ass:subg_noise}. The second condition holds under a uniform no-separation condition on sparse directions, for example,
\[
\inf_{\\|\bu\|=1, \|\bu\|_0\le s}
\frac1E\sum_{e=1}^E
\mathbb E\!\left[
\max\!\left\{0,-(2Y^{(e)}-1)
\langle\bu,\bX^{(e)}\rangle\right\}
\right]>0.
\]
This condition rules out a nonzero sparse direction that perfectly separates the two response classes across all environments. It yields linear growth of the logistic population risk along sparse directions, and hence the required coercivity for sufficiently large $B$. Under the present model, the no-separation condition is not automatic and should be imposed or verified separately. Related discussions on these conditions for GLM loss functions and the existence of finite maximum likelihood estimators can be found in \citet[Section~4.4]{negahban2012unified} and \citet{wedderburn1976existence}, respectively.

    \begin{assumption}[Uniform GLM identification]
    \label{ass:ident}
    Define
    \[
    T_E:=\Big\{j\in[p]:\frac1E\sum_{e=1}^E\mathbb E[\varepsilon^{(e)}X_j^{(e)}]\neq0\Big\}.
    \]
    For every support set $S\subseteq[p]$ satisfying $|S|\le s$ and $S\cap T_E\neq\emptyset$, assume that
    \begin{equation}\label{eq:ds}
    d_S:=\inf_{\bbeta\in\mathbb S, \Gamma(\bbeta) = S}\frac1E\sum_{e=1}^E\left\|\mathbb E\left[\left(Y^{(e)}-\psi\bigl(\langle\bbeta,\bX^{(e)}\rangle\bigr)\right)\bX_S^{(e)}\right]\right\|^2>0.
    \end{equation}
    \end{assumption}

    For canonical GLMs, $\nabla_S L^{(e)}(\bbeta)=-\mathbb E [ (Y^{(e)}-\psi (\langle\bbeta,\bX^{(e)}\rangle )
     )\bX_S^{(e)}].$ 
    Therefore, $d_S>0$ implies that no parameter with support $S$ can simultaneously satisfy the population score equations in all environments. So, for such an $S$, whenever the exact-support minimizers exist,
    \[
    \bigcap_{e=1}^E \arg\min_{\bbeta\in\mathbb S, \Gamma(\bbeta)=S} L^{(e)}(\bbeta)= \emptyset.
    \]
Assumption~\ref{ass:ident} extends the heterogeneity-based identification condition in \citet[Condition~4.5]{fan2024environment} to a uniform separation condition on the population scores. More precisely, the set $T_E$ records covariates with nonzero pooled residual correlation at the true parameter. The conditional mean-zero property in \eqref{Model:ELGLM} implies $T_E\cap S^*=\emptyset$. For a candidate support intersecting $T_E$, the requirement $d_S>0$ prevents the environment-specific population score vectors from approaching zero simultaneously, even along sequences of parameters having that exact support. It is therefore a quantitatively stronger requirement than merely ruling out a common zero of the score equations.

 Let $\mathcal F$ be a class of measurable functions and let $Q$ be a probability measure. For measurable functions $f$ and $g$, define the $L_2(Q)$ semimetric by
    \begin{equation*}
    \|f-g\|_{Q,2}:= \sqrt{ \int |f(\bx)-g(\bx)|^2\,dQ(\bx)}.
    \end{equation*}
    For $\delta>0$, the covering number $N\left(\delta,\mathcal F,L_2(Q)\right)$  is the smallest integer $N$ for which there exist $f_1,\ldots,f_N\in\mathcal F$ such that, for every $f\in\mathcal F$, there exists some $j\in[N]$ satisfying
    \[
    \|f-f_j\|_{Q,2}\le\delta.
    \]
    Equivalently, $\{f_1,\ldots,f_N\}$ is a $\delta$-net of $\mathcal F$ under the $L_2(Q)$ semimetric.

    \begin{assumption}[Sparse VC-type entropy condition]
    \label{ass:sparse-vc}
     For $T\subseteq[p]$ and $\bw\in\mathbb U(T)$, define
    \[
    \mathcal F_{T,\bw}:=\left\{f_{\btheta,\bw}:\Gamma(\btheta)\subseteq T\right\},
    \]
    where $f_{\btheta,\bw}(\bx):=\psi'\bigl(\langle\btheta,\bx\rangle\bigr)\langle \bw,\bx\rangle^2.$ For each $\bw\in\mathbb U(T)$, define the envelope
    \[
    F_{\bw}(\bx):=L_\psi\langle \bw,\bx\rangle^2.
    \]
    There exist constants $A\ge \mathrm e$ and $v_0>0$, independent of $(n_e,E,p,T,\bw)$, such that, for every $T\subseteq[p]$ with $|T|\le s+s^*$,
    every $\bw\in\mathbb U(T)$, every probability measure $Q$ with
    $0<\|F_{\bw}\|_{Q,2}<\infty$, and every $\varepsilon\in(0,1]$,
    \[
    \log \Big[N\Big(\varepsilon\|F_{\bw}\|_{Q,2},\mathcal F_{T,\bw},L_2(Q)
   \Big)\Big]\le v_0|T| \log\left(\frac{A}{\varepsilon}\right).
    \]
    \end{assumption}

 Assumption~\ref{ass:sparse-vc} controls the complexity of the weighted Hessian class $\mathcal F_{T,\bw}$. Its entropy bound grows with the support size $|T|$, rather than the ambient dimension $p$, and thus enables uniform concentration over sparse supports. For linear regression, $\psi'$ is constant and $\mathcal F_{T,\bw}$ is a singleton, so the condition is immediate. For logistic regression, $\psi'$ is bounded and has bounded variation. The associated single-index class has VC-type entropy, while the multiplier $\langle\bw,\bx\rangle^2$ is absorbed through the envelope $F_{\bw}$ by a change of measure, see \citet[Lemma~22(ii)]{nolan1987u}. Boundedness of $\psi'$ alone does not guarantee the entropy bound.  See also the covering-number framework in \citet{wainwright2019high}. 

    \begin{remark}[Examples beyond linear and logistic regression]
 The link-related conditions above are not restricted to linear and logistic regression. Other examples include the probit $\psi(t)=\int_{-\infty}^{t}  e^{-u^2/2}/\sqrt{2\pi} \,du$, complementary log-log $\psi(t)=1-\exp(-e^t)$, and Cauchit response functions $\psi(t)=1/2+ \arctan(t)/\pi$. Their derivatives are all strictly positive, bounded, and of bounded variation.  Hence, Assumptions~\ref{ass:smooth_phi} and~\ref{ass:sparse-vc} are satisfied. The local strong-convexity in Assumption~\ref{ass:population-risk-geometry} follows on every fixed $\mathbb{N}_B$ from Assumption \ref{ass:subg_cov}, whereas its coercivity part requires a suitable uniform no-separation condition on sparse directions, similar to binary logistic regression.  Another admissible example in the present convex-risk formulation is $\psi(t)=t+\arctan(t),$ 
    for which $1\leq\psi'(t) \leq2$ and $\psi'$ has bounded variation. Thus, under the covariance condition, Assumption~\ref{ass:population-risk-geometry} holds for sufficiently large $B$, and Assumption~\ref{ass:sparse-vc} follows from the same bounded-variation entropy argument.  
    \gfix{For the noncanonical binary links above, the convex risk based on $\Psi(t)-yt$ with $ {\Psi^{\prime}}=\psi$ is a working loss rather than, in general, the corresponding Bernoulli negative log-likelihood.}
    \end{remark}

    \subsection{Main Statistical Results}
    Before providing the main results, given $s\geq 1$, we define 
    \begin{equation}
    \label{def-SG-beta-V}
    \begin{aligned}
    s^*&:=|S^*|,\quad S^*  = \Gamma(\bbeta^*),\quad S := \Gamma(\bbeta),\\
    \mathbb{T}_s&:=\Big\{S \subseteq [p] \mid S \cap T_{E}\neq \emptyset,~|S|\leq s\Big\},\\
    {N_0}&:= \min_{e \in [E]} n_e,\quad \beta_0^* := \min_{j\in S^*} |\bbeta_j^*|,\\
    V(t)&: =  t+s^*  + s\log( {ep}/{s}),\quad \vartheta(t):=\log(Ee^t).
    \end{aligned}\end{equation}
    Here, $s^*$ is the true sparsity level of true parameter $\bbeta^*$. 
    The following theorem establishes a quadratic-growth property of the population objective around the true parameter $\bbeta^*$, which in turn implies uniqueness of the population minimizer.
    Fix $B$, $ {\gamma_B}$, and $\kappa_B$ as in
    Assumption~\ref{ass:population-risk-geometry} throughout the statistical results.

    \begin{theorem}[Population uniqueness and bounded-region quadratic growth]
    \label{thm:strong_convexity_glm}
    Suppose Assumptions~\ref{ass:subg_cov}--\ref{ass:ident} hold and ${ s^*\in[1, s]}$. Let $\lambda_B^*:=0\ \text{if }\mathbb T_s=\emptyset$ and
    \begin{equation}\label{eq:lambda-B}
        \lambda_B^*:=\sup_{S\in\mathbb T_s}\frac{b_S}{\kappa_Bd_S},
        \qquad  b_S := \left\|
    \frac{1}{E}\sum_{e=1}^{E}
    \bbE\bigl[\varepsilon^{(e)}\bX_S^{(e)}\bigr]
    \right\|^2.
    \end{equation} 
    If $\lambda\ge2\lambda_B^*$, then $\betastar$ is the unique global
    minimizer of $\min_{\bbeta \in\mathbb{S}} {F}(\bbeta )$ and
    \begin{equation}\label{eq:population-growth}
    F(\bbeta)-F(\betastar)\ge
    \frac{\kappa_B}{4}\|\bbeta-\betastar\|^2+\frac{\lambda}{2}J(\bbeta),\qquad\forall~ \bbeta \in \mathbb S \cap\mathbb{N}_B.
    \end{equation}
    \end{theorem}
    The proof is given in Appendix~\ref{proof-thm:strong_convexity_glm}.
    The quantity $b_S$ measures the squared pooled score bias on $S$,
    and $d_S$ measures the separation of the environment-specific scores
    from zero on that support. The condition $\lambda\ge 2\lambda_B^*$
    allows the invariance penalty to absorb the pooled score bias on
    $\mathbb{N}_B$. Outside $\mathbb{N}_B$, the pooled population risk
    already exceeds $R(\betastar)$.

    \begin{theorem}[Non-asymptotic $\ell_2$ error bound]\label{thm:l2-error-bound}
    Suppose Assumptions~\ref{ass:data}--\ref{ass:sparse-vc} hold and ${ s^*\in[1, s]}$. Choose ${\lambda \geq \max\{2\lambda_B^*, \kappa_B, 1\}}$. Let 
    \begin{align*}
    N_1(t)
    :=\frac{\lambda s^*\log(2Es^*e^t)}{ {\gamma_B}},\quad
    N_2(t)
    :=\max\left\{
    \frac{\lambda^2}{\kappa_B^2},\,
    \frac{B^2(1+B)^2}{ \gamma_B^2}
    \right\}V(\vartheta(t)).
    \end{align*}
     There exist ${c_1, C_{\mathrm{err}}>0}$ depending on $(L_\psi,$ $\kappa_U,$ $\sigma_x,$ $\sigma_\varepsilon,$ $A,$ $v_0)$ such that for any ${t > 0}$, if 
    \begin{equation}\label{lower-bd-ne-min}
    N_0\ge c_1\max\{N_1(t),\,N_2(t)\},
    \end{equation}
    then with probability at least $1-9\exp(-t)$, $\widehat F$ attains its
    minimum over $\mathbb S$, and every global minimizer $\betahat$ of
    (\ref{eq:beta_hat}) satisfies
    \begin{equation}
    \|\betahat - \bbeta^*\|
      \leq \Xi(t):= \frac{C_{\mathrm{err}}\lambda}{\kappa_B  }\left[ \sqrt{\frac{V(t)}{{E}{N_0}}} + \sqrt{\frac{V(\vartheta(t))}{ {N_0}}} 
    +  \frac{ \sqrt{s^*}   \log(2E s^*e^t)  }{ {N_0}\beta_0^*}\right] .
    \end{equation}
    \end{theorem}
      The proof is given in Appendix~\ref{proof-thm:l2-error-bound}.
    The sample size condition \eqref{lower-bd-ne-min} ensures that the empirical minimizers lie
    in the ball of radius $B$ and that the empirical deviations can be
    absorbed by the quadratic growth bound. The first two terms in the
    error bound reflect fluctuations in the pooled risk and the
    invariance penalty. The third accounts for potentially omitted true
    variables and depends inversely on the minimum signal $\beta_0^*$.
    The bound also depends on sparsity and dimension through $V$, and
    scales with $\lambda/\kappa_B$.

    The next theorem shows that the selected support contains $S^*$
    and excludes $T_E$ with high probability. It also establishes exact
    support recovery when $s=s^*$.

    \begin{theorem}[Non-asymptotic variable selection property]
    \label{thm:variable-selection}
    Suppose Assumptions~\ref{ass:data}--\ref{ass:sparse-vc} hold and $ {s^*\in[1, s]}$.
    Choose ${\lambda\ge\max\{2\lambda_B^*,\kappa_B,1\}}$. Let $ 1/\inf_{S\in\mathbb T_s}d_S=0$
    when $\mathbb T_s={\emptyset}$ and
        \begin{align*}
    N_3(t)
    &:=V(\vartheta(t))
    \max\left\{
    \frac{\lambda}{\kappa_B(\beta_0^*)^2},\,
    \frac{\lambda}{\kappa_B\inf_{S\in\mathbb T_s}d_S},\,
    \frac{\lambda^2}{(\kappa_B\beta_0^*)^2}
    \right\}.
    \end{align*}  
    There exist ${c_1,c_2>0}$ depending on
    $(L_\psi,\kappa_U,\sigma_x,\sigma_\varepsilon,A,v_0)$ such that
    for any ${t>0}$, if
    \begin{equation}\label{cond-N0-variable-selection}
    N_0\ge \max\{c_1N_1(t),\,c_1N_2(t),\,c_2N_3(t)\},
    \end{equation}
    then the estimator $\betahat$ in (\ref{eq:beta_hat}) satisfies
    \begin{equation}
    \begin{aligned}
    \mathbb P\!\left[S^*\subseteq\Gamma(\betahat)\subseteq \overline{T}_E\right]
    &\ge 1-9\exp(-t), &&\text{when }s^*<s,\\[1ex]
    \mathbb P\!\left[S^*=\Gamma(\betahat)\right]
    &\ge 1-9\exp(-t), &&\text{when }s^*=s.
    \end{aligned}
    \end{equation}
    \end{theorem}
    The proof is given in Appendix~\ref{proof-thm:variable-selection}.
     {The additional sample size requirement $N_3(t)$ depends} on the minimum signal $\beta_0^*=\min_{j\in S^*} |\bbeta_j^*|$ and the separation
    $\inf_{S\in\mathbb T_s}d_S$ (only when
    $\mathbb T_s\ne {\emptyset}$). The minimum signal controls the
    exclusion of supports that omit true variables, and the separation
    controls the exclusion of supports intersecting $T_E$. When
    $s=s^*$, inclusion of all true variables implies exact recovery.
 
 \section{Exact Penalty Method}
    \label{sec:Exact Penalty Theory}
    In this section, similar to the work of \citet{knight2025fast} where  binary variables were introduced, we first reformulate  problem \eqref{eq:beta_hat} as a sparsity constrained binary integer programming (SBIP). However, unlike \citet{knight2025fast}, we exploit the sharp-peak function, namely, $\phi$ in \eqref{spf-phi}, to transfer the SBIP as a sparsity constrained nonlinear programming (SNLP) and show that these two programs are equivalent.
    \subsection{Problem Reformulation}\label{sec:problem-reformulation}
Recall the SEIG estimator problem in \eqref{eq:beta_hat},
    \begin{equation}\label{EIGLM}
  \widehat{\bbeta} \in  \underset{\bbeta \in\mathbb{S}}{\rm argmin}~ \widehat{F}(\bbeta )= \frac{1}{E}\sum_{e=1}^E  \left[   \widehat{L}^{(e)}(\bbeta )
    +    \lambda  \left\|  \mathbbm{1}\{\bbeta \neq {\bf 0}\} \odot  \nabla  \widehat{L}^{(e)}(\bbeta )\right\|^2 \right]. \tag{SEIG}
 \end{equation}
To solve this problem, similar to \eqref{EIGLM-Knight},  we also perform a binary decomposition of $\bbeta $ by $\bbeta  = \ba \odot \bb $ with $\ba \in \{0,1\}^p$ and  $\bb \in \mathbb{R}^p$, thereby resulting in a sparsity-constrained binary integer program (SBIP),
 \begin{equation}\label{EIGLM-BD}
        \begin{aligned}
            \min_{\ba ,\bb} ~&~  H(\ba ,\bb ):=   \frac{1}{E}\sum_{e=1}^E  \left[  \widehat{L}^{(e)}(\ba \odot \bb ) +  \lambda \left\|  \ba \odot \nabla \widehat{L}^{(e)}(\ba \odot \bb )\right\|^2\right]   +  \eta   \|(\mathbf{1}-\ba) \odot\bb \|^2   \\
            \text{s.t.} ~&~  (\ba,\bb)\in\mathbb{F} \times \mathbb{R}^p, 
        \end{aligned}\tag{SBIP}
    \end{equation}   
    where $\mathbb{F}=\mathbb{S} \cap \{0,1\}^p$ is defined in Table \ref{tab:notation} and $\eta>0$ is a penalty parameter. One can observe that model \eqref{EIGLM-BD} includes an additional regularization term, $\|(\mathbf{1}-\ba)\odot\bb\|^2$. For any $\ba\in\{0,1\}^p$, this term does not penalize $b_j$ when $a_j=1$, while penalizing $b_j$ when $a_j=0$. The purpose of introducing this regularization is to ensure that the solution $\widehat{\bb}$ remains bounded. Indeed, without this regularization, $\widehat{b}_j$ may be unbounded, i.e., $|\widehat{b}_j|=\infty$, for any index $j$ such that $a_j=0$.
Nevertheless, the following theorem establishes the equivalence between the above two models  in terms of their minimizers (i.e., optimal solutions).
    \begin{theorem}[Equivalence of \eqref{EIGLM} and \eqref{EIGLM-BD}]\label{thm:equivalence}~
        %Let $\mathcal{A} = \{\ba \in \{0,1\}^p : \|\ba \|_0 \leq s\}$ and $\mathcal{B} = \{\bbeta  \in \mathbb{R}^p : \|\bbeta \|_0 \leq s\}$. Define the mapping $\Phi: \mathcal{A} \times \mathbb{R}^p \to \mathcal{B}$ by $\Phi(\ba ,\bb ) = \ba \odot \bb $. Then:       
        \begin{itemize}[topsep=2pt,leftmargin=22pt,parsep=2pt]
            \item[{\rm(a)}] For any $(\ba ,\bb ) \in \mathbb{F} \times \mathbb{R}^p$, it holds $\widehat{F}(\ba \odot \bb ) \leq H(\ba ,\bb )$.
            \item[{\rm(b)}] If $(\widehat{\ba },\widehat{\bb })$ is a minimizer of (\ref{EIGLM-BD}), then $\widehat{\bbeta} =  \widehat{\ba }\odot\widehat{\bb } $ is  a minimizer of  (\ref{EIGLM}).
            \item[{\rm(c)}] If $\widehat{\bbeta}$ is a minimizer of  (\ref{EIGLM}), then $(\widehat{\ba },\widehat{\bb }) =(\mathbbm{1}(\widehat{\bbeta}\neq{\bf 0}), \widehat{\bbeta} )$ is a minimizer of (\ref{EIGLM-BD}).
       \end{itemize}
    \end{theorem}

The proof  of Theorem \ref{thm:equivalence} is provided in  Appendix \ref{proof-thm:equivalence}. Based on this theorem, every minimizer of  \eqref{EIGLM-BD} induces a minimizer of \eqref{EIGLM}, while every  minimizer of \eqref{EIGLM} admits the canonical optimal lifting, namely,
\begin{equation}\label{one-to-one}
\widehat{\bbeta}= \widehat{\ba }\odot\widehat{\bb },\qquad (\widehat{\ba },~\widehat{\bb })=(\mathbbm{1}(\widehat{\bbeta}\neq{\bf 0}),~  \widehat{\bbeta}).
\end{equation}
%\subsection{SPF constrained model}
However, \eqref{EIGLM-BD} is still difficult to solve since the binary constraint makes the problem NP-hard. An alternative is to reformulate the binary constraint equivalently. To be more specific, 
consider the following piecewise quadratic function
\begin{equation}
\label{spf-phi}
\phi(x)=\frac{\left(6- \left|2x-1\right|\right)^2-25}{20}.
\end{equation}
    This is a typical sharp-peak function (SPF); see \citet{zhou2025sharp} and Definition \ref{def:sharp_peak} in Appendix \ref{app:spf}.   
       This function allows us to represent the binary constraint equivalently as follows,
    \begin{align}
    \ba\in\{0,1\}^p~~&\Longleftrightarrow~~\phi(a_i)=0,~ 0\leq a_i\leq 1, ~\forall~ i\in[p],\nonumber\\
    &\Longleftrightarrow~~\ba \in\mathbb{B}^p,\quad\varphi(\ba ):=\sum_{i=1}^p\phi(a_i)=0.\label{def-variphi}
    \end{align}
 This equivalence further enables the following relationship,
        \begin{align*}
    \ba\in\mathbb{F}= \mathbb{S} \cap \{0,1\}^p~~ 
    &\Longleftrightarrow~~\varphi(\ba )=0,~\ba \in \mathbb{S} \cap\mathbb{B}^p=\mathbb{K}.
    \end{align*}   
 Consequently,  \eqref{EIGLM-BD} can be equivalently rewritten  as 
     \begin{equation}\label{EIGLM-SPF}
        \begin{aligned}
            \min_{\ba ,\bb} ~&~  H(\ba ,\bb ),  \quad    \text{s.t.} ~   \varphi(\ba )=0,~(\ba,\bb) \in\mathbb{K} \times  \mathbb{R}^p. 
        \end{aligned}
    \end{equation}

 \subsection{Exact Penalty Theory}
   Instead of solving  \eqref{EIGLM-BD} or its equivalence \eqref{EIGLM-SPF},  we consider the following sparsity-constrained nonlinear program (SNLP),
       \begin{equation}\label{EIGLM-EPM}
        \begin{aligned}
            \min_{\ba ,\bb } ~&~  Q(\ba ,\bb ;\mu):=H(\ba ,\bb ) + \mu\varphi(\ba ),  \quad    \text{s.t.} ~~ (\ba,\bb) \in\mathbb{K} \times  \mathbb{R}^p,  
        \end{aligned}\tag{SNLP}
    \end{equation}  
    where $\mu>0$.
  Observe that the above model is a penalty formulation of problem \eqref{EIGLM-SPF}. Our exact penalty theorem (Theorem~\ref{thm:exact_penalty}) will show that the minimizers of these two problems coincide when $\mu$ exceeds a threshold. Overall, we have the following equivalence of four models in terms of their  minimizers,\vspace{2mm}
  \begin{equation}\label{relationships}
  \fbox{ \text{$\eqref{EIGLM}~\overset{\text{Thm.}~\ref{thm:equivalence}}{\Longleftrightarrow}~ \eqref{EIGLM-BD}~\Longleftrightarrow~ \eqref{EIGLM-SPF}~\overset{\text{Thm.}~\ref{thm:exact_penalty}}{\Longleftrightarrow}~\eqref{EIGLM-EPM}.$}}
   \end{equation}
Hence, solving  \eqref{EIGLM} reduces to solving \eqref{EIGLM-EPM}. In what follows, we conduct theoretical analysis and develop a numerical algorithm for this reformulated problem.
  \subsubsection{Conditions and Constants}
   To establish the exact penalty theory and convergence properties of the proposed algorithm in the next section,  we impose the following conditions.
    \begin{assumption}\label{ass:hat-L-e}
    \begin{enumerate}[topsep=5pt,parsep=2pt]
    \item[{\rm(P1)}] Each $\widehat L^{(e)}$ is twice continuously
    differentiable, and $\widehat R$ in (\ref{def-pooled-population-risk}) satisfies
    \begin{equation}\label{ass-coercivity}
    \lim_{\bbeta\in\mathbb S,\ \|\bbeta\|\to\infty}\widehat R(\bbeta)=+\infty.
    \end{equation}
    \item[{\rm(P2)}] Each  $\nabla^2\widehat L^{(e)}$
    is locally Lipschitz continuous.
    \end{enumerate}
    \end{assumption}

    \begin{proposition}[High-probability coercivity of the pooled empirical risk]
    \label{prop:high-prob-coercivity}
    Suppose Assumptions~\ref{ass:data}--\ref{ass:smooth_phi},
    \ref{ass:population-risk-geometry}, and~\ref{ass:sparse-vc} hold.
    Let $B$ and $ \gamma_B $ be as in Assumption~\ref{ass:population-risk-geometry}.
    There exists $C>0$, depending only on
    $(L_\psi,\kappa_U,\sigma_x,\sigma_\varepsilon,A,v_0)$, such that for
    any $t>0$, if
    \begin{equation}\label{sample-coercivity}
    N_0\ge C V(\vartheta(t))
    \max\left\{1,\frac{B^2(1+B)^2}{ \gamma_B ^2}\right\},
    \end{equation}
    then with probability at least $1-2e^{-t}$, 
    \[
    \widehat R(\bbeta)-\widehat R(0)\ge\frac{ \gamma_B }{B}\|\bbeta\|,\qquad~\forall~\bbeta\in\mathbb S\setminus \mathbb{N}_B.
    \]
    In particular, (\ref{ass-coercivity}) holds on the same event.
    \end{proposition}
    The proof is given in Appendix~\ref{proof-prop:high-prob-coercivity}. The proposition transfers the population risk gap on the sparse
    sphere to the pooled empirical risk. For linear regression,
    covariance nondegeneracy ensures population coercivity. For logistic
    regression, pooled sparse non-separation is sufficient.

    \begin{lemma}\label{lem:H-coercivity}
        Under Assumption~\ref{ass:hat-L-e} (P1),  $H(\cdot, \cdot)$ is coercive on $\mathbb{K} \times  \mathbb{R}^p$, that is,
        \begin{equation}\label{eq:H-coercive-lim}
            \lim_{\ba \in \mathbb{K},\|\bb\| \to \infty} H(\ba, \bb) = +\infty.
        \end{equation}
        Therefore, level set $\mathcal{L}_\alpha := \{(\ba, \bb) \in \mathbb{K} \times \mathbb{R}^p : H(\ba, \bb) \le \alpha\}$ is compact for any $\alpha \in \mathbb{R}$.
    \end{lemma}
    The proof of the above lemma is provided in Appendix \ref{proof-lem:H-coercivity}. Based on this lemma, for a given point $(\bu, \bv) \in \mathbb{F}\times \mathbb{R}^p$, we can define the following compact level set of $H(\ba, \bb)$:
    \begin{equation}\label{def-Omega-ab}
    \Omega(\bu, \bv) := \left\{(\ba ,\bb ) \in \mathbb{K}  \times \mathbb{R}^p ~|~ H(\ba, \bb) \le H(\bu, \bv) \right\}.
    \end{equation}
As a result, we can further define a critical penalty threshold as follows, 
    \begin{equation}\label{eq:mu_bar}  
    \overline{\mu}(\bu, \bv) := \max_{(\ba ,\bb ) \in\Omega(\bu, \bv) } \; \|\nabla_{\ba } H(\ba,\bb )\|_{\infty} < \infty,
    \end{equation}
Under Assumption~\ref{ass:hat-L-e} (P1), $\nabla_{\ba} H(\ba, \bb)$ is continuous and  $\Omega(\bu, \bv)$ is compact, meaning that $\overline{\mu}(\bu, \bv)$ is well-defined, namely, $\overline{\mu}(\bu, \bv) < \infty$. 
 
    \subsubsection{Optimality Conditions and Exact Penalty Theory}
    
 To establish the optimality conditions, we first introduce the concept of the proximal operator.  
   The proximal operator of  $f: \mathbb{R}^p \to \mathbb{R} \cup \{\infty\}$ with parameter $\tau > 0$ is defined by
    \[
     {\rm Prox}_{\tau f}(\bw) := \underset{\ba \in \mathbb{R}^p}{\rm argmin} ~f(\ba ) + \frac{1}{2\tau} \|\ba - \bw\|^2.
    \]
    In particular, using the definition of the indicator function  $\delta_{\Omega}$ in Table \ref{tab:notation}, we write
  \begin{equation}\label{def-prox-f+indicator}
  \begin{aligned}
     \operatorname{Prox}_{\tau f}^{\Omega}(\bw):= \operatorname{Prox}_{\tau (f + \delta_{\Omega}) }(\bw)&=  \underset{\ba \in \mathbb{R}^p}{\rm argmin}~f(\ba ) + \delta_{\Omega}(\ba ) + \frac{1}{2\tau} \|\ba - \bw\|^2\\
     &=  \underset{\ba \in \Omega}{\rm argmin}~f(\ba ) + \frac{1}{2\tau} \|\ba - \bw\|^2.
  \end{aligned}
  \end{equation}
  The following result shows that the proximal operator of $\phi+\delta_{\mathbb{B}}$ has a closed form, where $\mathbb{B}$ and $\delta_{\mathbb{B}}$ are defined in Table \ref{tab:notation}. The formulas can be found in \citet[Table 2]{zhou2025sharp}.
  \begin{proposition}[Closed-form proximal operator of $\phi+\delta_{\mathbb{B}}$] Let $\phi$ be defined in (\ref{spf-phi}). Then
  \begin{equation}\label{prox-phi-B}
  \begin{aligned}
     \operatorname{Prox}_{\tau \phi}^{\mathbb{B}}(w)=  \underset{ 0\leq a\leq 1 }{\rm argmin} ~\phi(a) + \frac{1}{2\tau} (a- w)^2 
  \end{aligned}
  \end{equation} 
  admits the following closed-form expressions.
  \begin{itemize}[leftmargin=15pt]
             \item If $\tau \in (0, 1/2)$,  letting $w_1:=(5w-5\tau)/(5+2\tau)$ and $w_2:=(5w+7\tau)/(5+2\tau)$, then 
  \begin{equation}
   \operatorname{Prox}_{\tau \phi}^{\mathbb{B}}(w)  = \begin{cases}
            \{\max\{0,w_1\}\}, & w < 1/2, \\
            \{w_1,w_2\}, & w = 1/2, \\
            \{\min\{1,w_2\}\}, & w >1/2.
            \end{cases} \end{equation}             
             \item If $\tau\geq 1/2$, then 
  \begin{equation}
   \operatorname{Prox}_{\tau \phi}^{\mathbb{B}}(w)  = \begin{cases}
            \{0\}, & w < 1/2, \\
            \{0,1\}, & w = 1/2, \\
            \{1\}, & w > 1/2.
            \end{cases}\end{equation}

  \end{itemize}
    \end{proposition}
  The following result shows that the proximal operator of $ \varphi + \delta_{\mathbb{K}}$ also has a closed form, where $\mathbb{K}$ is defined in Table \ref{tab:notation}. Its proof is provided in Appendix \ref{proof-proposition-proximal}.
  
     \begin{proposition}[Closed-form proximal operator of $ \varphi + \delta_{\mathbb{K}}$]\label{thm:proximal_closed_form}
 Let $\mathbb{I}(\bw)$ be the index set corresponding to the $s$ largest components of $\bw$.  Then
  \begin{equation}\label{prox-varphi-F}
  \begin{aligned}
    \ba^*\in \operatorname{Prox}_{\tau \varphi}^{\mathbb{K}}(\bw)  =  \underset{\ba \in \mathbb{K}}{\rm argmin}~\varphi(\ba ) + \frac{1}{2\tau} \|\ba - \bw\|^2,
  \end{aligned}
  \end{equation}
  has the following form. For each $i\in[p]$, 
   \begin{equation}\label{prox-varphi-closed-form}
    	a^*_i \in 
    	\begin{cases} 
    		\operatorname{Prox}_{\tau \phi}^{\mathbb{B}}(w_i), & \text{if } i \in \mathbb{I}(\bw), \\
    		\{0\}, & \text{if } i \notin \mathbb{I}(\bw).
    	\end{cases}
    \end{equation}
   
    \end{proposition}
    
Based on the above result,  we can give the optimality conditions for \eqref{EIGLM-EPM} by defining stationary points for the problem.
       \begin{definition}[P-stationary point]\label{def-P-stationarity}
        A point $ (\ba^P, \bb^P) \in \mathbb{K} \times \mathbb{R}^p$ is called a P-stationary point of (\ref{EIGLM-EPM}) if  there is a constant $\tau > 0$ such that
        \begin{equation}\label{eq:a-proximal-condition}
        \begin{aligned}      
            \ba^P &\in \operatorname{Prox}_{\tau\mu\varphi}^{\mathbb{K}}\big(\ba^P  - \tau\nabla_{\ba } H(\ba^P ,\bb^P )\big),\\
           \mathbf{0} & = \nabla_{\bb } H(\ba^P , \bb^P ).
       \end{aligned}  \end{equation}
    \end{definition}  
       \begin{lemma}\label{thm:P-stationary-binary}
        Let  $(\ba^P ,\bb^P ) \in \mathbb{K} \times \mathbb{R}^p$ be  a $P$-stationary point of (\ref{EIGLM-EPM}). If $(\ba^P ,\bb^P )\in\Omega(\bu,\bv)$ for some  $(\bu, \bv) \in \mathbb{F}\times \mathbb{R}^p$ and $\mu>\overline{\mu}(\bu, \bv)$, then $\ba^P$ is binary, namely, $\ba^P\in\{0,1\}^p$. 
    \end{lemma}
The proof  of Lemma  \ref{thm:P-stationary-binary} is provided in  Appendix  \ref{proof-thm:P-stationary-binary}.  It allows us to obtain the following  necessary optimality conditions, whose proof  is provided in Appendix \ref{proof-first-order-theorem}.
    \begin{theorem}[First-order necessary optimality condition]\label{thm:stationary_properties}  Let  $(\widehat{\ba }, \widehat{\bb })\in\mathbb{K}\times \mathbb{R}^p$ and $(\bu, \bv)\in\mathbb{F}\times \mathbb{R}^p$. The following statements hold for (\ref{EIGLM-EPM}) under Assumption \ref{ass:hat-L-e} (P1).
        \begin{enumerate}[topsep=2pt,leftmargin=22pt,parsep=2pt]
             \item[{\rm(a)}] If $(\widehat{\ba }, \widehat{\bb })$ is a local minimizer, then it is a P-stationary point.      
             \item[{\rm(b)}] If $(\widehat{\ba }, \widehat{\bb })$ is a  minimizer and $\mu > \overline{\mu}(\bu, \bv)$, then $\widehat{\ba }$ is binary, i.e., $\widehat{\ba } \in \{0,1\}^p$.
        \end{enumerate}
    \end{theorem}
%  \subsubsection{Exact penalty theory}
      Using Theorem \ref{thm:stationary_properties},  the following exact penalty theorem shows that problems \eqref{EIGLM-EPM} and \eqref{EIGLM-SPF}  have identical minimizers. Its proof is provided in Appendix \ref{proof-thm:exact_penalty}.

    \begin{theorem}[Exact penalty theorem]\label{thm:exact_penalty} For any given $(\bu, \bv)\in\mathbb{F}\times \mathbb{R}^p$, under Assumption \ref{ass:hat-L-e} (P1), the  minimizers of (\ref{EIGLM-EPM}) with  $\mu > \overline{\mu}(\bu, \bv)$ and  (\ref{EIGLM-SPF}) coincide.
    \end{theorem}

    \section{Algorithm and Convergence}
    \label{sec:algorithm}
    In this section, an algorithm is developed to solve problem \eqref{EIGLM-EPM}. The updates at each iteration of the algorithm follow the form of the P-stationary point in \eqref{eq:a-proximal-condition}.
    
             \begin{algorithm}[th]
        \caption{Alternating proximal gradient descent (APGD) for \eqref{EIGLM-EPM}.}
        \label{alg:apgd}
        \begin{algorithmic}[1]
        \Require Data $ \{ (\bx_1^{(e)}, y_1^{(e)}), \ldots, (\bx_{n_e}^{(e)}, y_{n_e}^{(e)}) \}_{e=1}^E $, penalty parameters $\lambda, \eta$, sparsity level $s$.
     %   \Ensure $\hat{\ba }$, $\hat{\bb }$

        \State Initialize $(\ba^0,\bb^0)\in \mathbb{F}\times\mathbb{R}^p$,  %$c_a, c_b,\sigma,\varrho, \varepsilon, \mu_0, \epsilon > 0$, $\beta_a,\beta_b\in(0,1)$, $\nu \in \left(0, 1/6\right]$, 
        $\mu_0> 0$, and  an integer $K>0$. Set $k=0.$

        \While{$k<K$}
            \State Update $\ba^{k+1}$ by \eqref{armijo-a}.
            \State Update $\bb^{k+1}$ by \eqref{armijo-b}.
            \State Update $\mu_{k+1}$ by \eqref{eq:mu_update}.
            \If{ the stopping criterion  \eqref{stopping-rule} is satisfied }
                \State \Return  $(\ba^{k+1},\bb^{k+1})$. 
            \EndIf
            \State $k\gets k+1$.
        \EndWhile
        \end{algorithmic}
    \end{algorithm}  
    
    \subsection{Algorithmic Design}
   % We aim to solve problem \eqref{EIGLM-EPM} using Alternating Proximal Gradient Descent method. 
For notational simplicity,   hereafter, let
\begin{equation}
\label{def-z-zk-z*}
\begin{aligned}
\bz := (\ba, \bb),\quad\bz^k := (\ba ^k, \bb ^k),\quad\bz^* := (\widehat{\ba }, \widehat{\bb }).
%\psi(\bz)&:=\varphi(\ba).
\end{aligned}
\end{equation}  
    Given current point $(\bz^k, \mu_k)$, according to \eqref{eq:a-proximal-condition}, the next iterate is updated as follows.
\begin{itemize}[topsep=2pt,leftmargin=15pt]
\item {\bf Update $(\ba^{k+1},\tau_k)$:} Find the smallest integer  $s_k\in\{0,1,2,\cdots\}$ such that $\tau_k: = c_a\beta_a^{s_k}$ and 
\begin{equation}\label{armijo-a}
\begin{aligned} 
&\ba^{k+1} \in \text{Prox}_{\tau_k \mu_k \varphi}^{\mathbb{K}} \left( \ba ^k - \tau_k \nabla_{\ba } H(\ba ^k, \bb ^k) \right),\\
&Q(\ba ^{k+1}, \bb ^k;\mu_k)\leq Q(\ba ^{k}, \bb ^k;\mu_k) -  \sigma_a  \|\ba ^{k+1}-\ba ^k\|^2,
\end{aligned}
\end{equation} 
where $c_a>0$, $\beta_a\in(0,1)$, and $\sigma_a>0$. Here,  $\text{Prox}_{\tau_k \mu_k \varphi}^{\mathbb{K}} $ is defined by \eqref{prox-varphi-F} and   has a closed-form solution by Proposition \ref{thm:proximal_closed_form}. 
\item  {\bf Update $(\bb^{k+1},\alpha_k)$:} Find the smallest integer  $t_k\in\{0,1,2,\cdots\}$ such that $\alpha_k:= c_b\beta_b^{t_k}$ and
\begin{equation}\label{armijo-b}
\begin{aligned} 
&\bb^{k+1} = \bb ^k - \alpha_k \nabla_{\bb } H(\ba ^{k+1}, \bb ^k),\\
&Q(\ba ^{k+1}, \bb ^{k+1};\mu_k)\leq Q(\ba ^{k+1}, \bb ^k;\mu_k) -  \sigma_b  \|\bb^{k+1}-\bb^k\|^2.
\end{aligned}
\end{equation} 
where $c_b>0$ and $\beta_b\in(0,1)$, and $\sigma_b>0$.
\item {\bf Update $\mu_{k+1}$:} 
    \begin{equation} \label{eq:mu_update}
        \mu_{k+1} = 
        \begin{cases} 
        \min\left\{ \varrho \mu_{k}, \mu_{k} + \dfrac{\nu\sigma_a\|\ba ^{k+1} - \ba ^{k}\|^2}{2\varphi(\ba ^{k+1}) + \varepsilon} \right\} & \text{if}~~ {\rm mod}(k+1, k_0) = 0 \text{ and } \varphi(\ba ^{k+1}) \neq 0, \\
       \mu_{k} & \text{otherwise},
        \end{cases}    
    \end{equation}
    where $\varrho > 1$, $\nu \in (0, 1]$, $\varepsilon > 0$, $k_0 > 0$ is an integer, and mod$(k,k_0)$ returns the remainder after division of $k$ by $k_0$.
\end{itemize} 
%    Let $L(\bw)$ denote the objective function
%    $
%    L(\bw) = \min_{\ba \in \mathbb{K}} \varphi(\ba ) + \frac{1}{2\tau} \|\ba - \bw\|^2
%    $. Then we derive the closed-form of the proximal operator $ \operatorname{Prox}_{\tau \varphi}^{\mathbb{K}}(\bw) $ and provide its proof. 
    
The stopping criterion is set as 
\begin{equation}\label{stopping-rule}
\max\Big\{\|\ba^{k+1}-\ba^k\|, \|\bb^{k+1}-\bb^k\|\Big\}<\epsilon,
\end{equation}
where $\epsilon>0$ is a given tolerance. Note that if $\epsilon$ is near zero, then by \eqref{armijo-a} and \eqref{armijo-b}, we see that $(\ba^k,\bb^k)$ is approximately a P-stationary point, so it is reasonable to terminate the iterations. Overall, integrating the above steps into the algorithm, we develop an alternating proximal gradient descent method presented in Algorithm \ref{alg:apgd}.

    \subsection{Convergence Analysis}
    To establish the main convergence results, we begin with some useful constants. Given a starting point $(\ba^0,\bb^0)\in \mathbb{F}\times\mathbb{R}^p$ of Algorithm \ref{alg:apgd},  denote
\begin{equation}\label{L-H-0}
\begin{aligned}
\Omega_0&:=\Omega(\ba^0, \bb^0),\qquad\overline{\mu}_0:=\overline{\mu}(\ba ^0, \bb ^0),\\
  \Lambda_1&:= \mathbb{K}\times \left\lbrace \bb\in\mathbb{R}^p~\Big|~ \inf_{\ba\in \mathbb{K}} H(\ba, \bb)\leq H(\ba^0, \bb^0) \right\rbrace,\\
  \delta_0&:= \sup_{(\ba, \bb) \in \Lambda_1} \Big\lbrace \|\bb\| + c_b\| \nabla_{\bb} H(\ba, \bb) \|\Big\rbrace,\\
   \Lambda_2&:= \mathbb{K}\times \left\lbrace \bb\in\mathbb{R}^p~\Big|~\|\bb\|\leq \delta_0 \right\rbrace.
\end{aligned}\end{equation}
The following results show that $\Lambda_1$ is compact, which ensures that $\delta_0$ is well defined, namely, $0\leq\delta_0<\infty$. As a result, $ \Lambda_2$ is compact.
    \begin{lemma}[Locally Lipschitz continuity]\label{lem:lipschitz}
  Suppose Assumption \ref{ass:hat-L-e} holds. Then given $(\ba^0,\bb^0)\in \mathbb{F}\times\mathbb{R}^p$,  both $\Lambda_1$ and $\Lambda_2$ are compact. Moreover,  $\nabla H(\ba ,\bb )$ is  Lipschitz continuous on \[
    \Lambda:=\operatorname{conv}(\Lambda_1\cup\Lambda_2).
\]
where $\operatorname{conv}(\Lambda_1\cup\Lambda_2)$ represents the convex hull of $\Lambda_1$ and $\Lambda_2$. 
    \end{lemma} 
The proof of Lemma  \ref{lem:lipschitz}  is provided in Appendix \ref{proof-lem:lipschitz}.   Based on this result, given $(\ba^0,\bb^0)\in \mathbb{F}\times\mathbb{R}^p$ one can conclude that there is a constant $L_0>0$ such that
\begin{equation}\label{lip-H-uv}
\begin{aligned}
        H(\ba, \bb)
        \le
        H(\ba', \bb')
        + \langle \nabla_{\ba } H(\ba', \bb'), \ba - \ba' \rangle +\frac{L_0}{2} \|\ba - \ba'\|^2 \\
        + \langle \nabla_{\bb } H(\ba', \bb'), \bb - \bb' \rangle +\frac{L_0}{2} \|\bb - \bb'\|^2,
\end{aligned}
\end{equation}
for any $(\ba, \bb),(\ba', \bb')\in \Lambda$. 
%From  definition \eqref{def-Omega-ab} of $\Omega(\bu, \bv)$, if $(\ba, \bb),(\ba', \bb')\in\Omega(\bu, \bv)$ then $(\ba, \bb'), (\ba', \bb)\in\Omega(\bu, \bv)$. Now given a starting point $(\ba^0,\bb^0)\in \mathbb{F}\times\mathbb{R}^p$ of Algorithm \ref{alg:apgd}, hereafter, we denote
%\begin{equation}\label{L-H-0}
%L_0:=L_H(\ba^0,\bb^0)>0,\qquad \Omega_0:=\Omega(\ba^0, \bb^0),\qquad  \overline{\mu}_0:=\overline{\mu}(\ba ^0, \bb ^0).
%\end{equation}
%where $\overline{\mu}(\ba ^0, \bb ^0)$ is defined by \eqref{eq:mu_bar}.  
%Then  from \eqref{lip-H-uv} that, for any $(\ba, \bb),(\ba, \bb'),(\ba', \bb)\in \Omega_0$, 
%\begin{equation}\label{lip-H-ab}
%\begin{aligned}
%        H(\ba, \bb)
%       & \le
%        H(\ba', \bb)
%        + \langle \nabla_{\ba } H(\ba', \bb), \ba - \ba' \rangle +\frac{L_0}{2} \|\ba - \ba'\|^2, \\
%         H(\ba, \bb)
%       & \le
%        H(\ba, \bb')
%        + \langle \nabla_{\bb } H(\ba, \bb'), \bb - \bb' \rangle +\frac{L_0}{2} \|\bb - \bb'\|^2.  
%\end{aligned}
%\end{equation}
 Using these constants, the following results show that the sequence $\{(\ba ^k, \bb ^k)\}$ is bounded in $\Omega_0$ and $\{Q(\ba ^k, \bb ^k; \mu_k)\}$ is non-increasing.
\begin{lemma}[Descent property]\label{thm:descent}
    Let $\{(\ba ^k, \bb ^k)\}$ be the sequence generated by Algorithm \ref{alg:apgd}. Then the following results hold under Assumption \ref{ass:hat-L-e}.
    \begin{itemize}[topsep=2pt,leftmargin=22pt,parsep=2pt]
    \item[{\rm (a)}] $(\ba ^k, \bb ^k) \in \Omega_0$ for all $k \ge 0$.
%    \item[{\rm (b)}] Conditions (\ref{armijo-a}) and (\ref{armijo-b}) are satisfied when
%    \begin{equation}\label{tau-k-alpha-k}
%    \tau_k = c_a\beta_a^{\left\lceil \log_{\beta_a} (\overline{\tau}/c_a) \right\rceil}=:\tau_\infty,\qquad \alpha_k= c_b\beta_b^{ \left\lceil \log_{\beta_b}( \overline{\alpha}/{c_b} )\right\rceil}=:\alpha_\infty,
%    \end{equation}
%    where $\lceil t\rceil$ is the ceiling function, and
%    \begin{equation}
%    \overline{\tau}:= \frac{1}{L_0+2\sigma_a},\quad \overline{\alpha} := \frac{2}{L_0+2\sigma_b}.
%    \end{equation}
    \item[{\rm (b)}] The sequence $\{Q(\ba^k, \bb^k;\mu_k)\}$ satisfies the descent property,
    \begin{equation}\label{eq:descent}
    Q(\ba ^k, \bb ^k; \mu_k)-Q(\ba ^{k+1}, \bb ^{k+1}; \mu_{k+1})  
    \ge \frac{\sigma_a}{2} \|\ba ^{k+1} - \ba ^k \|^2 + \frac{\sigma_b}{2}\|\bb ^{k+1}-\bb ^k\|^2.
    \end{equation} 
    \item[{\rm (c)}] $\lim_{k \to \infty} \|(\ba ^{k+1}, \bb ^{k+1}) - (\ba ^k, \bb ^k)\|=0$ and $\lim_{k \to \infty} \mu_k = {\mu}_\infty$.
    \end{itemize}
\end{lemma}
The proof of Lemma  \ref{thm:descent}  is provided in Appendix \ref{proof-thm:descent}.  The lemma leads to the following theorem on subsequential convergence of Algorithm \ref{alg:apgd}, showing that any accumulation point is a $P$-stationary point of penalized problem \eqref{EIGLM-EPM} with $\mu=\mu_{\infty}$.

    \begin{theorem}[Subsequence convergence]\label{thm:subsequence_convergence} Let $\{(\ba ^k, \bb ^k)\}$ be the sequence generated by Algorithm \ref{alg:apgd}. Under Assumption  \ref{ass:hat-L-e}, any accumulation point $(\ba ^{\infty}, \bb ^{\infty})$  of the sequence is a $P$-stationary point of (\ref{EIGLM-EPM}) with $\mu=\mu_{\infty}$, namely,
\begin{equation}\label{EIGLM-EPM-infty}
        \begin{aligned}
            \min_{\ba ,\bb } ~&~  H(\ba ,\bb ) + \mu_{\infty}\varphi(\ba ),  \quad    \text{\rm s.t.} ~~ (\ba,\bb) \in\mathbb{K} \times  \mathbb{R}^p. 
        \end{aligned} 
    \end{equation}  
 Moreover, it holds $\ba^{\infty}\in\{0,1\}^p$ if $\mu_{\infty} > \overline{\mu}_0.$ 
        \end{theorem}
The proof of Theorem \ref{thm:subsequence_convergence}  is provided in Appendix \ref{proof-thm:subsequence_convergence}. The following result shows that $\ba ^k$ in the sequence $\{(\ba ^k, \bb ^k)\}$ becomes binary when $k$ is sufficiently large due to the non-decreasing property of penalty parameter $\mu_k$, as outlined in \eqref{eq:mu_update}.    
   \begin{theorem}[Binary identification within finite steps]\label{lem:finite_binary} Let  $\{(\ba ^k, \bb ^k)\}$ be the sequence generated by Algorithm \ref{alg:apgd}. If Assumption  \ref{ass:hat-L-e}  and $\mu_{\infty} > \overline{\mu}_0$ hold, then there is a ${k_0\geq0}$ such that 
   \begin{equation}\label{ak1-ak-ainfty}
    \ba ^{k+1}\equiv\ba ^{k} \equiv\ba ^{\infty}  \in \{0,1\}^p,\qquad \forall~k \geq k_0.
   \end{equation}
    \end{theorem}
    The proof of Theorem  \ref{lem:finite_binary}  is provided in Appendix \ref{proof-lem:finite_binary}. Theorem \ref{thm:subsequence_convergence} established the subsequence convergence. To further achieve convergence of the entire sequence, we need the local strong convexity assumption on the accumulation point $(\ba ^{\infty}, \bb ^{\infty})$. To this end, when $\ba ^{\infty}  \in \{0,1\}^p$ from \eqref{ak1-ak-ainfty}, one can verify that
 \begin{equation}\label{cal-hassian-H-b}
   \nabla^2_{\bb\bb} {H}(\ba^{\infty},\bb) = \left[
    \begin{array}{ll}
     \Big( \nabla^2_{\bb\bb}  \widehat{G}(\ba^{\infty}\odot\bb)\Big)_{S^{\infty},S^{\infty}} & {\bf0}\\
     {\bf0}& 2\eta {\bf I}\\
    \end{array}
    \right],
    \end{equation} 
    where ${\bf I}$ is an identity matrix and 
       \begin{equation}
\label{def-hat-G-ab} 
     \widehat{G}(\ba^{\infty}\odot\bb):=  \frac{1}{E}\sum_{e=1}^E  \left[  \widehat{L}^{(e)}(\ba^{\infty} \odot \bb ) +  \lambda \left\|  \ba^{\infty} \odot \nabla \widehat{L}^{(e)}(\ba^{\infty} \odot \bb )\right\|^2\right].\end{equation}
    \begin{assumption}[Local strong convexity]\label{locally-strong-convexity} Let $(\ba ^{\infty}, \bb ^{\infty})$ be an accumulation point of the sequence $\{(\ba ^k, \bb ^k)\}$.  
    Assume that there is a ${\gamma  > 0}$ and a neighborhood $\mathcal{N}^\infty$ of $\bb^\infty$ such that
    \begin{equation}
    \Big( \nabla^2_{\bb\bb}  \widehat{G}(\ba^{\infty}\odot\bb)\Big)_{S^{\infty}S^{\infty}} \succeq \gamma  \mathbf{I} , \quad \forall \bb \in \mathcal{N}^\infty,
    \end{equation}
    where $\mathbf{A} \succeq \mathbf{B}$ means that matrix $\mathbf{A}-\mathbf{B}$ is positive semi-definite and $S^{\infty}:=\Gamma(\ba^{\infty})$.
    \end{assumption}
 
 For linear regression, if the pooled design matrix restricted to $S^\infty$ has full column rank, the empirical risk $\widehat R$ is strongly convex on this support. The squared-gradient penalty is convex in this case, so Assumption~\ref{locally-strong-convexity} holds. For logistic regression, the required local structure may also hold near the accumulation point.

    \begin{theorem}[Sequence convergence]
    \label{thm:sequence_convergence}
        Let  $\{(\ba ^k, \bb ^k)\}$ be the sequence generated by Algorithm \ref{alg:apgd}. If Assumptions \ref{ass:hat-L-e} and \ref{locally-strong-convexity} hold and $\mu_{\infty} > \overline{\mu}_0$, then the whole sequence converges to $(\ba^\infty ,\bb^\infty ) $.   
    \end{theorem}
    The proof of Theorem  \ref{thm:sequence_convergence}  is provided in Appendix \ref{proof-thm:sequence_convergence}. Note that the condition $\mu_{\infty} > \overline{\mu}_0$  is sufficient but not necessary, and it is easy to satisfy. For example, one can initialize $\mu_0$ to be sufficiently large so that $\mu_{\infty} > \overline{\mu}_0$  holds. \gfix{The update in \eqref{eq:mu_update} is nondecreasing, but monotonicity alone does not guarantee that $\mu_k$ crosses $\overline{\mu}_0$ in finitely many iterations.}

    \subsection{Convergence Rate}
    
    We now establish the convergence rate of Algorithm \ref{alg:apgd} under mild conditions. The key insight is that after a finite number of iterations, the $\ba$-component becomes binary and fixed, while the $\bb$-subproblem becomes strongly convex on a neighborhood $\mathcal{N}^\infty$ of $\bb^\infty$ from Assumption \ref{locally-strong-convexity}.
        \begin{theorem}[Linear convergence rate]
\label{thm:linear_convergence}
 Let  $\{(\ba ^k, \bb ^k)\}$ be the sequence generated by Algorithm \ref{alg:apgd}. 
Suppose that Assumptions \ref{ass:hat-L-e} and \ref{locally-strong-convexity}  hold and $ \mu_\infty > \overline{\mu}_0$.
Then there exist $k_0>0$ and $\rho\in(0,1)$ such that
\[
    \|(\ba^k,\bb^k)-(\ba^\infty,\bb^\infty)\|
    = O(\rho^{\,k-k_0}),
    \qquad \forall k\ge k_0.
\]
In particular, the whole sequence converges to
$(\ba^\infty,\bb^\infty)$ at least R-linearly.
\end{theorem}

The proof of Theorem  \ref{thm:linear_convergence}  is provided in Appendix \ref{proof-thm:linear_convergence}. Theorem  \ref{thm:linear_convergence} states that the sequence $\{(\ba ^k, \bb ^k)\}$ converges to $(\ba^\infty ,\bb^\infty ) $ at least at a linear rate as it approaches  $(\ba^\infty ,\bb^\infty ) $.

\subsection[Statistical Guarantees and Global Optimality]{ Statistical Guarantees and Global Optimality} 
\label{sec:statistical-global}

We next bound the estimation error of the limit of the sequence generated by  Algorithm~\ref{alg:apgd}.
We also give a sufficient condition for global optimality in terms of the objective value at a finite iteration. 
Let $\mathbbm{1}_{S^*}\in\mathbb{R}^p$ denote the indicator vector of $S^*$, namely, ${(\mathbbm{1}(1 \in S^*),\ldots,\mathbbm{1}(p \in S^*))^\top}$.

\begin{theorem}[Algorithmic estimation bound and conditional global convergence]
\label{thm:algorithmic-statistical-global}
Suppose Assumptions~\ref{ass:data}--
\ref{locally-strong-convexity} hold, $s^*\in[1,s]$, and
$\lambda\ge\max\{2\lambda_B^*,\kappa_B,1\}$.
Let $\{(\ba^k,\bb^k)\}$ be generated by Algorithm~\ref{alg:apgd} 
with
$\mu_\infty>\overline\mu_0$, which thus converges to $(\ba^\infty,\bb^\infty)$ by
Theorem~\ref{thm:sequence_convergence}.
\begin{enumerate}[topsep=2pt,leftmargin=22pt,parsep=2pt]
\item[\rm(a)] Under 
(\ref{lower-bd-ne-min}), on an event of probability at least
$1-9e^{-t}$, for every $\delta\in[0,\gamma_B)$ such that
\begin{equation}\label{eq:algorithmic-reference-gap}
\widehat F(\bbeta^\infty)\le\widehat F(\betastar)+\delta,
\end{equation}
where $\bbeta^\infty:=\ba^\infty\odot\bb^\infty$, it holds
\begin{equation}\label{eq:algorithmic-statistical-bound}
\|\bbeta^\infty-\betastar\|
\le \Xi(t)
+\sqrt{\frac{8\delta}{\kappa_B}}.
\end{equation}

\item[\rm(b)] Suppose that $s=s^*$ and  (\ref{cond-N0-variable-selection}) holds,  and $\bb\mapsto H(\mathbbm{1}_{S^*},\bb)$ is convex on
$\mathbb R^p$.  If for some finite iteration $k\geq 0$, 
\begin{equation}\label{eq:global-basin-condition}
Q(\ba^k,\bb^k;\mu_k)<\widehat F(\betastar)+\min\left\{ \gamma_B,\frac{\kappa_B(\beta_0^*)^2}{24}\right\},
\end{equation}
 then  on an event of probability at least $1-9e^{-t}$,
\[
\Gamma(\bbeta^\infty)=\Gamma(\ba^\infty)=S^*,
\]
point $(\ba^\infty,\bb^\infty)$ is a global minimizer of
(\ref{EIGLM-EPM}) with $\mu=\mu_\infty$, and
$\bbeta^\infty$ is a global minimizer of (\ref{eq:beta_hat}).
In particular,
\begin{equation}\label{eq:global-statistical-bound}
\|\bbeta^\infty-\betastar\|
\le \Xi(t).
\end{equation}
\end{enumerate}
\end{theorem}

The proof of Theorem \ref{thm:algorithmic-statistical-global} is provided in Appendix \ref{proof-thm:algorithmic-statistical-global}. Some comments can be given for additional sufficient conditions. 
\begin{remark} 
One sufficient condition  for (\ref{eq:algorithmic-reference-gap}) is $$H(\ba^0,\bb^0)\le\widehat F(\betastar)+\delta,$$ because of
${\widehat F(\boldsymbol\beta^\infty)
\leq Q(\mathbf a^\infty,\mathbf b^\infty;\mu_\infty)
\leq Q(\mathbf a^0,\mathbf b^0;\mu_0)
=H(\mathbf a^0,\mathbf b^0).}$ 
This is an initialization-dependent condition, indicating that a good initialization enables the good achievement of the limit $\bbeta^\infty$. Another sufficient condition for (\ref{eq:algorithmic-reference-gap})  is
$$ Q(\ba^\infty,\bb^\infty;\mu_\infty)-\min_{\ba\in\mathbb K,\bb\in\mathbb R^p}Q(\ba,\bb;\mu_\infty)\le\delta,$$
 due to  ${\min_{\mathbf a\in\mathbb K,\mathbf b\in\mathbb R^p}
Q(\mathbf a,\mathbf b;\mu_\infty)
=
\min_{\boldsymbol\beta\in\mathbb S}
\widehat F(\boldsymbol\beta) \leq \widehat F(\boldsymbol\beta^*)}$.  
This condition means that
$\bbeta^\infty$ need not be a global minimizer of (\ref{EIGLM-EPM}), but its
objective value is $\delta$-optimal for (\ref{EIGLM-EPM}). 

 For part (b), a sufficient initialization condition is 
\begin{equation*} 
H(\ba^0,\bb^0)<\widehat F(\betastar)
+\min\left\{ \gamma_B,\frac{\kappa_B(\beta_0^*)^2}{24}\right\}.
\end{equation*}
which is (\ref{eq:global-basin-condition}) with $k=0$ since $\ba^0\in\mathbb F$. The above condition is also initialization-dependent, not a consequence of P-stationarity alone.
For linear regression, the fixed-support function
$H(\mathbbm{1}_{S^*},\cdot)$ is convex because the loss is quadratic,
its gradient is affine, and the squared-gradient penalty is convex.
For logistic regression, the squared-gradient penalty need not be
convex; Assumption~\ref{locally-strong-convexity} only provides
local, not global, curvature, so global convexity or another
sufficient fixed-support optimality certificate must be imposed.
 \end{remark}
  
\section{Numerical Experiments}
    \label{sec:experiments}
    In this section, we evaluate the performance of Algorithm \ref{alg:apgd} against several existing methods on synthetic linear and logistic regression datasets and yeast gene knockout data. Since Algorithm \ref{alg:apgd} is designed to solve  problem \eqref{EIGLM-EPM}, an equivalent formulation of   \eqref{EIGLM} as established in \eqref{relationships}, we  refer to the proposed algorithm as SEIG in the experiments. 
    
    Before presenting the detailed results, we first introduce the benchmark methods included in the sequel. They are IRMv1~\citep{arjovsky2019invariant}, CoCo~\citep{yin2024optimization}, EILLS~\citep{fan2024environment}, FILM~\citep{knight2025fast} and pooled Lasso (PLasso) or pooled logistic regression (PLogistic). PLasso and PLogistic are obtained by solving an $\ell_1$-penalized linear or logistic regression problem on the pooled dataset formed by aggregating samples from multiple environments. Since IRMv1, CoCo, and FILM cannot directly handle high-dimensional settings, we incorporate an $\ell_1$ penalty into the loss functions of IRMv1 and CoCo, while imposing an $\ell_0$ sparsity constraint on FILM. We denote these modified methods by IRMv1-$\ell_1$, CoCo-$\ell_1$, and FILM-$\ell_0$, respectively. For IRMv1-$\ell_1$ and CoCo-$\ell_1$, we use proximal gradient descent with backtracking line search. Each iteration takes a gradient step on the smooth empirical risk and invariance penalty, followed by soft thresholding of the regression coefficients to handle the $\ell_1$ penalty. FILM-$\ell_1$ penalizes the $\ell_1$ norm of the effective coefficient vector $\ba\odot\bb$. For FILM-$\ell_0$, we impose the cardinality constraint $\|\bbeta\|_0\le s$, which directly limits the number of selected predictors. For the logistic regression experiments, we use a logistic extension of EILLS that replaces the squared loss with the binary logistic loss and computes the invariance penalty using logistic residuals.  When an intercept is fitted, it is excluded from both the $\ell_1$ penalty and the $\ell_0$ constraint.
      
      In the sequel,  to evaluate the performance of different methods, we compare coefficient estimation accuracy, support recovery, and computational efficiency, as well as classification accuracy in logistic regression. For yeast gene knockout data, we also evaluate predictive performance and gene selection.

    \subsection{Synthetic Datasets}
   We first evaluate coefficient estimation, support recovery, and computational efficiency on synthetic datasets under two experimental settings:  (i) fixed feature dimension with different sample sizes, and (ii) fixed sample size with different dimensions. For the first setting, we generate synthetic data with a fixed feature dimension $p = 500$ and equal sample sizes across all environments, where the per-environment sample size is set to $n_e = 50, 150, 300, 500$. For the second setting, we fix the per-environment sample size $n_e = 150$ and generate synthetic datasets with varying feature dimensions $p = 50, 200, 500, 1000, 10000$.

 Data are generated as follows.   For each environment $e \in \{1, \dots, E\}$ with $E=3$, the feature vector is partitioned as $\bX^{(e)} = [({\bX_{S^*}^{(e)}})^{\top}, ({\bX_{Q}^{(e)}})^{\top}, (\bZ^{(e)})^{\top}]^{\top} \in \mathbb{R}^p$. First, invariant features are drawn from $\bX_{S^*}^{(e)} \sim \mathcal{N}(\boldsymbol{0}, \boldsymbol{I}_{s^*})$. The response $Y^{(e)}$ is generated as 
  \begin{align*}
  Y^{(e)} 
 &= \langle \bX_{S^*}^{(e)}, \bbeta_{S^*} \rangle + \varepsilon^{(e)}, && \text{for linear regression},\\
  Y^{(e)}  & \sim \text{Bernoulli}\left(\gfix{\left(1+\exp\!\left(-\langle \bX_{S^*}^{(e)}, \bbeta_{S^*} \rangle\right)\right)^{-1}}\right), && \text{for logistic regression},
\end{align*}    
where $\varepsilon^{(e)} \sim \mathcal{N}(0, 1)$. Next, spurious covariates are synthesized via $\bX_{Q}^{(e)} = \gamma^{(e)} Y^{(e)} \mathbf{1}_q + \boldsymbol{\varepsilon}_{Q}^{(e)}$ with $\boldsymbol{\varepsilon}_{Q}^{(e)} \sim \mathcal{N}(\boldsymbol{0}, \boldsymbol{I}_q)$, where $\gamma^{(e)}$ controls the environment-dependent shift. Finally, ambient noise features are appended as $\bZ^{(e)} \sim \mathcal{N}(\boldsymbol{0}, \boldsymbol{I}_{p - s^* - q})$. In numerical evaluations, we set $s^* = 3$, $q = 1$, and $p$ to represent the total feature dimensionality. The ground-truth coefficient vector is fixed as $\bbeta_{S^*} = (3, 4, 5)^{\top}$, and the spurious coupling parameters for the three environments are set to $(\gamma^{(1)},\gamma^{(2)}, \gamma^{(3)}) = (2,3,5)$.

For logistic regression, an independent test set of $500$ observations is generated using the same invariant response mechanism and covariate distributions as in training. To introduce a distribution shift, the spurious coupling coefficient is changed to $\gamma^{\mathrm{test}}=-2$, so that $X_Q^{\mathrm{test}}=-2Y^{\mathrm{test}}+\varepsilon_Q^{\mathrm{test}}$, with $\varepsilon_Q^{\mathrm{test}}\sim\mathcal{N}(0,1)$.

    \subsubsection{Hyperparameter Tuning for SEIG}
    In this subsection, we investigate the effects of the hyperparameters $\lambda$, $\eta$, and $s$ on the $\ell_2$ estimation error $\|\betahat - \bbeta^*\|$ produced by SEIG. In both linear and logistic regression, we set $n_e=150$ and $p=500$ and vary one parameter at a time. Each point represents the smallest $\ell_2$ estimation error across ten initializations.

    \begin{figure}[!t]
        \color{black}
        \centering
        \includegraphics[width=\textwidth]{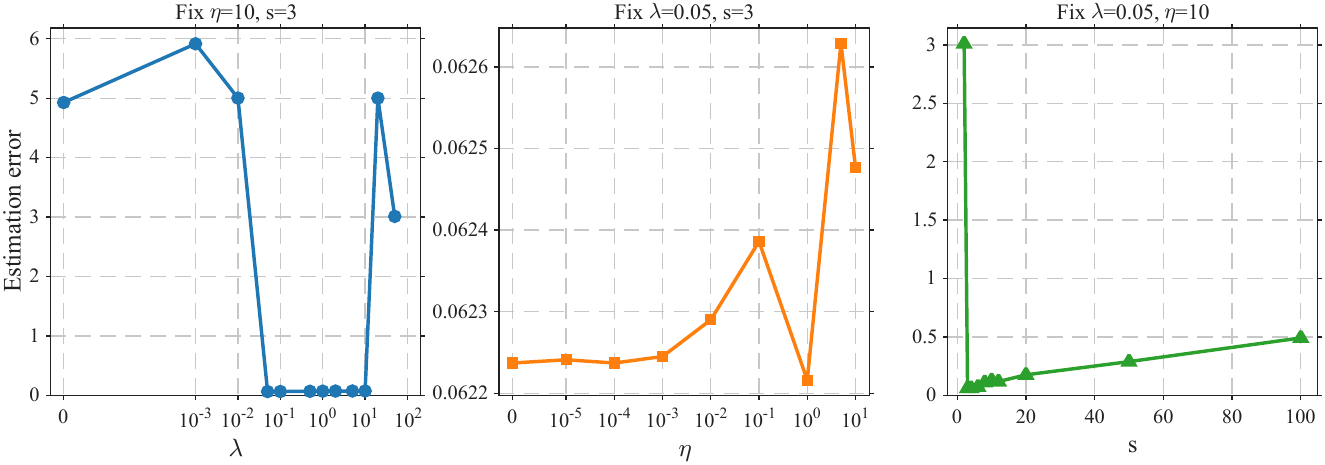}
        \caption{Hyperparameter tuning on linear regression: estimation error vs. $\lambda$,  $\eta$, and $s$.}
        \label{fig:Linear_Hyperparameter}
    \end{figure}
    \begin{figure}[!t]
        \color{black}
        \centering
        \includegraphics[width=\textwidth]{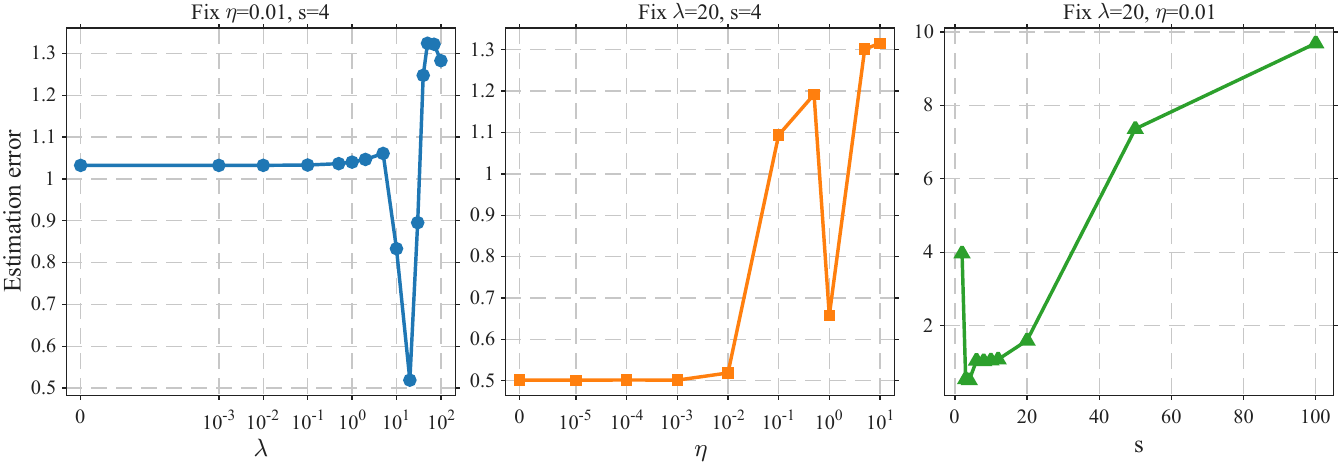}
        \caption{Hyperparameter tuning on logistic regression: estimation error vs. $\lambda$,  $\eta$, and $s$.}
        \label{fig:Logistic_Hyperparameter}
    \end{figure}

Figure~\ref{fig:Linear_Hyperparameter} shows that the linear estimation error is relatively insensitive to $\eta$ and remains small across a broad range of $\lambda$ and at sparsity budgets close to $s^*=3$. We use $\lambda=0.05$, $\eta=10$, and $s=3$ as baseline values. The error increases at both ends of the $\lambda$ grid and when $s=2$, where the budget cannot accommodate all three active predictors.

Figure~\ref{fig:Logistic_Hyperparameter} shows that logistic estimation is more sensitive to $\eta$ and to large sparsity $s$. We use $\lambda=20$, $\eta=0.01$, and $s=4$ as baseline. The error is lowest at $\lambda=20$ in the left panel and remains stable for small values of $\eta$. Allowing enough predictors to accommodate the true support sharply reduces the error, which rises again as the sparsity budget increases further.

    \subsubsection{Comparison with Other Methods}

We compare SEIG with pooled regression, IRMv1, CoCo, EILLS, and FILM. To examine the effect of explicit sparsity control in high-dimensional settings, we additionally consider $\ell_1$-penalized versions of IRMv1, CoCo, and FILM, denoted by IRMv1-$\ell_1$, CoCo-$\ell_1$, and FILM-$\ell_1$, respectively. We also consider FILM with an $\ell_0$ constraint, denoted by FILM-$\ell_0$. These variants address the large estimation errors observed for several of the original methods when the number of predictors is large relative to the sample size. An oracle model fitted using the true invariant predictors provides a reference benchmark. The regularization parameters of PLasso and PLogistic are selected by cross-validation. Methods fitted from multiple initializations use the same number of starts (ten) in each setting, except at $p=10000$, where FILM-$\ell_1$ in both models and FILM in linear regression use five. We evaluate the estimate with the smallest objective value and average running time over all starts for each method.

For support recovery, let $\widehat S=\Gamma(\widehat\bbeta)$. We consider the true positive rate (TPR) and support recovery precision (SRP), defined by
\[
\mathrm{TPR}=\frac{|\widehat S\cap S^*|}{|S^*|},\qquad
\mathrm{SRP}=\frac{|\widehat S\cap S^*|}{\max\{|\widehat S|,1\}}.
\]
TPR measures the proportion of true predictors retained. For the minimum-objective estimates in the reported method-comparison experiments, TPR equals one for all methods and settings and is therefore not tabulated. We report SRP to compare additional variable selections. Higher SRP values indicate fewer false selections, and SRP$=1$ implies exact support recovery when all true predictors are retained.
\begin{figure}[!t]
\centering
\includegraphics[width=\textwidth]{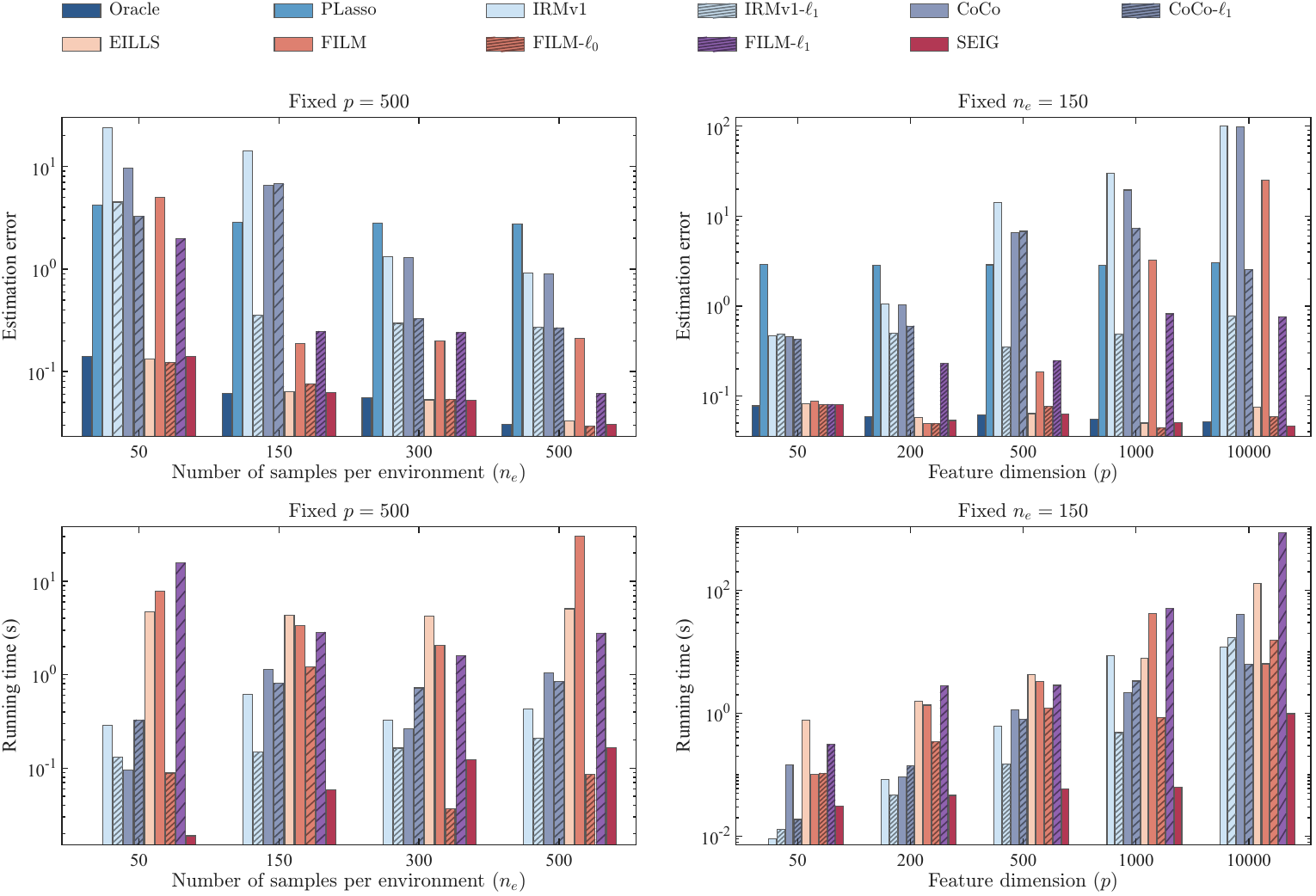}
\caption{Method comparison for linear regression: estimation error vs. $n_e$ (top-left) and $p$ (top-right), and running time vs. $n_e$ (bottom-left) and $p$ (bottom-right).}
\label{fig:linear_comparison}
\end{figure}

In the linear regression setting, Figure~\ref{fig:linear_comparison} shows that SEIG yields estimation errors close to those of the oracle and consistently smaller than those of PLasso, IRMv1, IRMv1-$\ell_1$, CoCo, CoCo-$\ell_1$, and FILM-$\ell_1$. Its errors are generally comparable to those of EILLS and FILM-$\ell_0$, with an advantage over both at $(n_e,p)=(150, 10000)$. FILM and FILM-$\ell_0$ achieve slightly smaller errors at $(n_e,p)=(150, 200)$.

Each iteration of SEIG alternates between updating the selection variables and the regression coefficients. These two updates can make SEIG slower than IRMv1 and CoCo, which optimize a single coefficient vector. Nevertheless, at $p=500$ with $n_e=300$ or $500$, SEIG is faster than both IRMv1-$\ell_1$ and CoCo-$\ell_1$. SEIG also takes less time than EILLS and FILM in every setting and generally outperforms FILM-$\ell_0$ in terms of running time, except in these two large-sample settings.

Table~\ref{tab:linear_support} shows that SEIG and FILM-$\ell_0$ recover the true support in every setting. Both achieve an SRP of one, and all other methods reported in the table select additional predictors.

\begin{table}[!t]
\centering
\caption{Support recovery precision (SRP) for linear regression.}
\label{tab:linear_support}
\renewcommand{\arraystretch}{1.25}\setlength{\tabcolsep}{1.5pt}
 
\begin{tabular}{lccccccccccc}
\toprule
$n_e$ & $p$ & PLasso & IRMv1 & IRMv1-$\ell_1$ & CoCo & CoCo-$\ell_1$ & EILLS & FILM & FILM-$\ell_1$ & FILM-$\ell_0$ & SEIG \\
\midrule
50 & 500 & 0.0698 & 0.0060 & 0.0732 & 0.0060 & 0.0361 & 0.0060 & 0.0211 & 0.0366 & \textbf{1.0000} & \textbf{1.0000} \\
150 & 500 & 0.5000 & 0.0060 & 0.4286 & 0.0060 & 0.0113 & 0.0060 & 0.2727 & 0.2727 & \textbf{1.0000} & \textbf{1.0000} \\
300 & 500 & 0.7500 & 0.0060 & 0.7500 & 0.0060 & 0.0380 & 0.0060 & 0.1364 & 0.0682 & \textbf{1.0000} & \textbf{1.0000} \\
500 & 500 & 0.7500 & 0.0060 & 0.7500 & 0.0060 & 0.0226 & 0.0060 & 0.0492 & 0.7500 & \textbf{1.0000} & \textbf{1.0000} \\
\midrule
150 & 50 & 0.6000 & 0.0600 & 0.6000 & 0.0600 & 0.1000 & 0.0600 & 0.7500 & 0.6000 & \textbf{1.0000} & \textbf{1.0000} \\
150 & 200 & 0.6000 & 0.0150 & 0.7500 & 0.0150 & 0.0441 & 0.0150 & 0.6000 & 0.1765 & \textbf{1.0000} & \textbf{1.0000} \\
150 & 500 & 0.5000 & 0.0060 & 0.4286 & 0.0060 & 0.0113 & 0.0060 & 0.2727 & 0.2727 & \textbf{1.0000} & \textbf{1.0000} \\
150 & 1000 & 0.2500 & 0.0030 & 0.3333 & 0.0030 & 0.0069 & 0.0030 & 0.0050 & 0.0184 & \textbf{1.0000} & \textbf{1.0000} \\
150 & 10000 & 0.1111 & 0.0003 & 0.3333 & 0.0003 & 0.0211 & 0.0003 & 0.0004 & 0.0071 & \textbf{1.0000} & \textbf{1.0000} \\
\bottomrule
\end{tabular} 
\end{table}

\begin{figure}[!t] 
        \centering
        \includegraphics[width=1\textwidth]{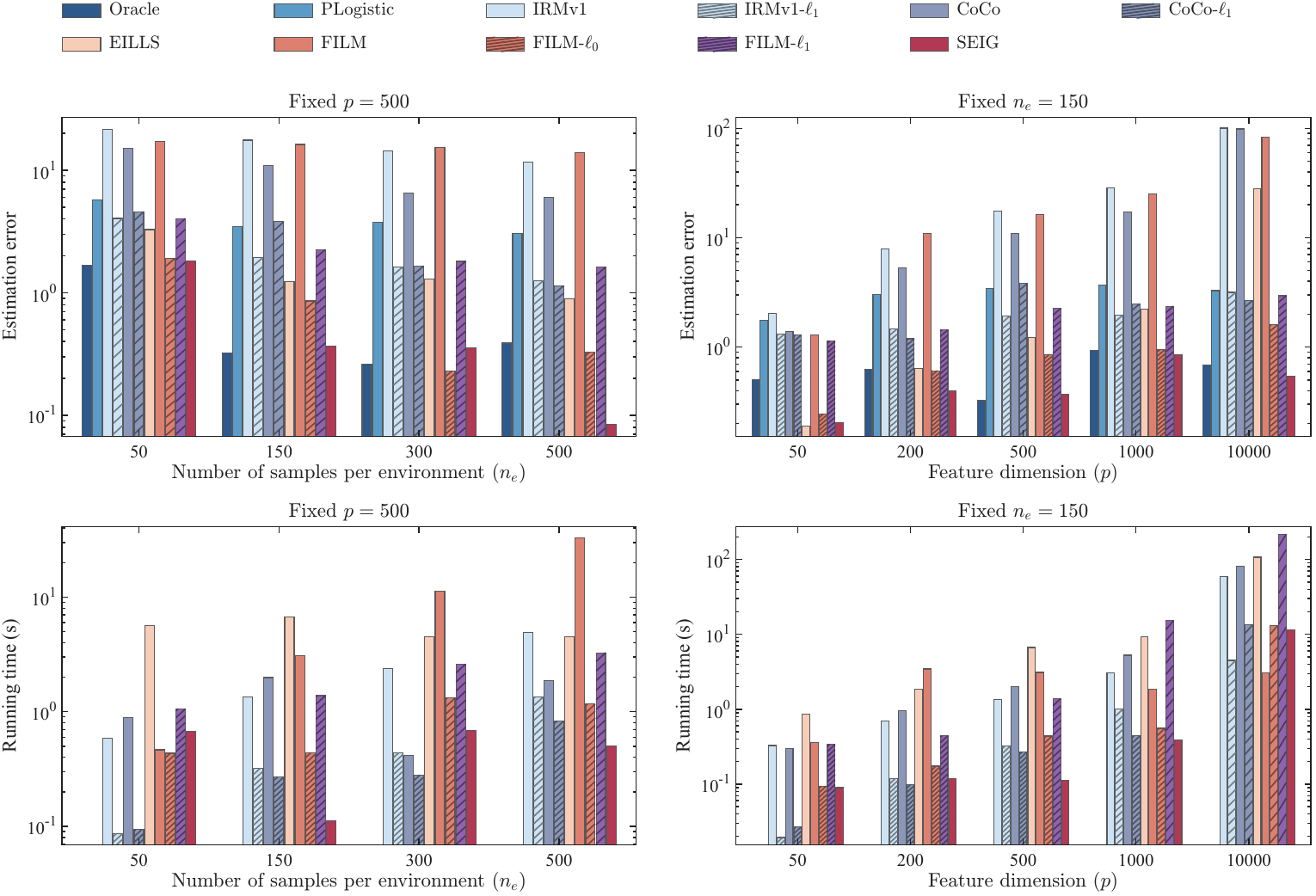} 
        \caption{Method comparison for logistic regression.
         estimation error vs. $n_e$ (top-left) and $p$ (top-right), running time vs. $n_e$ (bottom-left)  and  $p$ (bottom-right).}\vspace{2mm}
        \label{fig:logistic_comparison}
    \end{figure}
    
\begin{figure}[!t]
        \centering
        \includegraphics[width=1\textwidth]{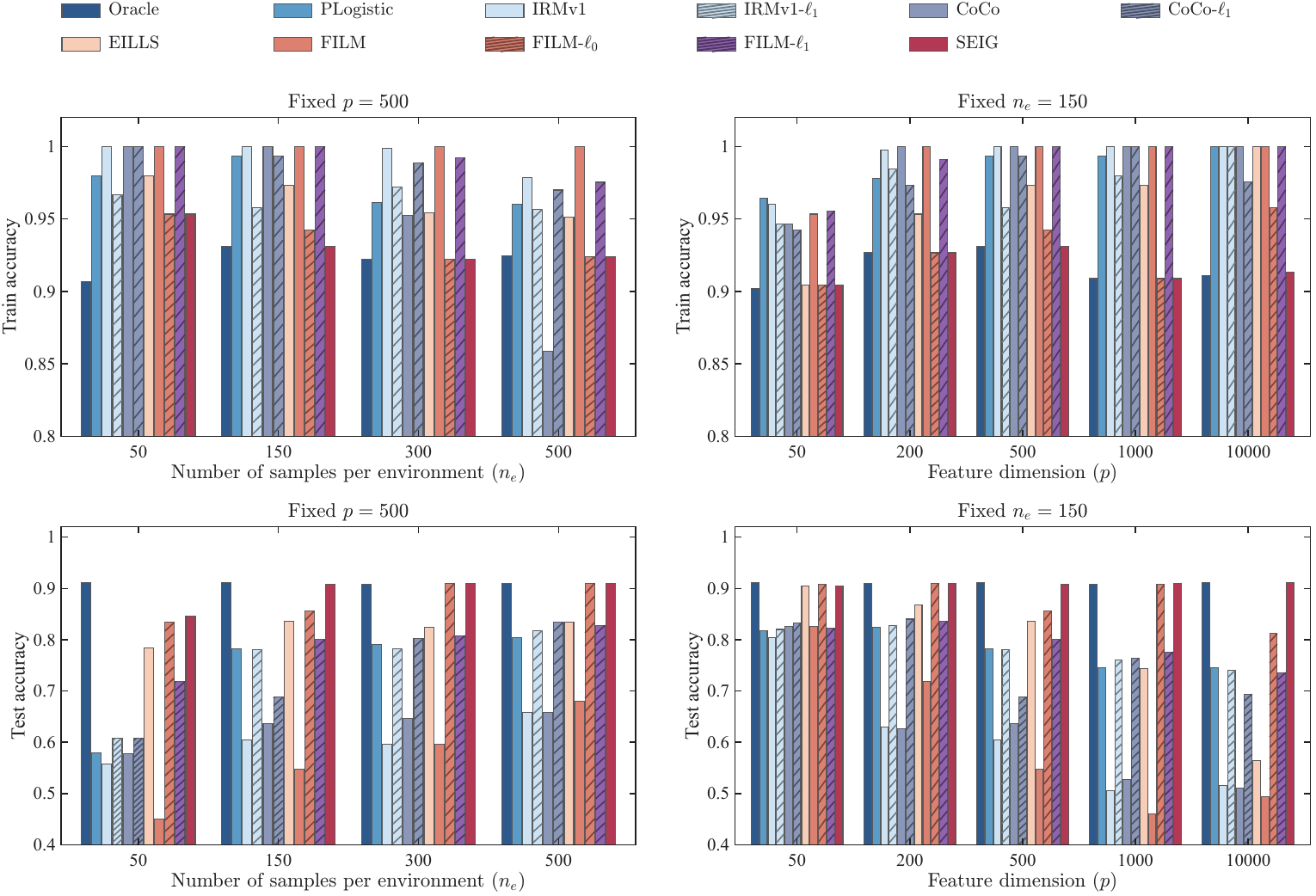}
        \caption{Training and test accuracy for logistic regression.  Train accuracy vs. $n_e$ (top-left) and $p$ (top-right), test accuracy vs. $n_e$ (bottom-left)  and  $p$ (bottom-right).}
        \label{fig:logistic_accuracy}
    \end{figure}
    
In the logistic regression setting, Figure~\ref{fig:logistic_comparison} shows that SEIG yields smaller estimation errors than PLogistic, IRMv1, IRMv1-$\ell_1$, CoCo, CoCo-$\ell_1$, FILM, and FILM-$\ell_1$. SEIG also generally improves on EILLS and FILM-$\ell_0$. EILLS has a slight advantage at $(n_e,p)=(150, 50)$, and FILM-$\ell_0$ has a smaller error at $(n_e,p)=(300, 500)$. SEIG runs faster than EILLS and FILM-$\ell_1$ and is usually faster than FILM-$\ell_0$. The latter has a timing advantage at $(n_e,p)=(50, 500)$. At $(n_e,p)=(150, 10000)$, SEIG runs faster than CoCo-$\ell_1$ and takes longer than IRMv1-$\ell_1$.

Figure~\ref{fig:logistic_accuracy} shows that although SEIG generally achieves lower training accuracy than most competing methods, its test accuracy remains close to that of the oracle except when $(n_e,p)=(50, 500)$. The contrast is particularly pronounced at $(n_e,p)=(150, 10000)$. IRMv1, CoCo, and FILM classify every training observation correctly, yet their test accuracy falls to near chance, whereas SEIG matches the oracle on the test set. This pattern is consistent with the ability of SEIG to generalize to a new environment by selecting predictors whose relationship with the response remains stable across environments. SEIG also matches or exceeds the test accuracy of EILLS and generally performs comparably to FILM-$\ell_0$, with a clear advantage at $(n_e,p)=(150, 10000)$. FILM-$\ell_0$ performs slightly better at $(n_e,p)=(150, 50)$.

Table~\ref{tab:logistic_support} shows that SEIG achieves the highest SRP in all eight settings, sharing the highest value with FILM-$\ell_0$ in four. SEIG exactly recovers the true support in seven settings, compared with four for FILM-$\ell_0$. The only setting in which SEIG selects additional variables is $(n_e,p)=(50, 500)$, where its SRP of $0.60$ is still the highest among the methods compared.

\begin{table}[!t]
\centering
\caption{Support recovery precision (SRP) for logistic regression.}
\label{tab:logistic_support}
\renewcommand{\arraystretch}{1.25}\setlength{\tabcolsep}{1pt}
\begin{tabular}{lccccccccccc}
\toprule
$n_e$ & $p$ & PLogistic & IRMv1 & IRMv1-$\ell_1$ & CoCo & CoCo-$\ell_1$ & EILLS & FILM & FILM-$\ell_1$ & FILM-$\ell_0$ & SEIG \\
\midrule
50 & 500 & 0.1500 & 0.0060 & 0.0811 & 0.0060 & 0.0306 & 0.0060 & 0.0125 & 0.0545 & 0.5000 & \textbf{0.6000} \\
150 & 500 & 0.0638 & 0.0060 & 0.1429 & 0.0060 & 0.0101 & 0.0060 & 0.0109 & 0.0526 & 0.7500 & \textbf{1.0000} \\
300 & 500 & 0.1579 & 0.0060 & 0.0698 & 0.0060 & 0.0203 & 0.0060 & 0.0118 & 0.0390 & \textbf{1.0000} & \textbf{1.0000} \\
500 & 500 & 0.0714 & 0.0060 & 0.0769 & 0.0060 & 0.0168 & 0.0060 & 0.0087 & 0.0375 & \textbf{1.0000} & \textbf{1.0000} \\
\midrule
150 & 50 & 0.1000 & 0.0600 & 0.1200 & 0.0600 & 0.0750 & 0.0600 & 0.5000 & 0.3000 & 0.7500 & \textbf{1.0000} \\
150 & 200 & 0.0714 & 0.0150 & 0.0612 & 0.0150 & 0.0297 & 0.0150 & 0.0205 & 0.0667 & \textbf{1.0000} & \textbf{1.0000} \\
150 & 500 & 0.0638 & 0.0060 & 0.1429 & 0.0060 & 0.0101 & 0.0060 & 0.0109 & 0.0526 & 0.7500 & \textbf{1.0000} \\
150 & 1000 & 0.0353 & 0.0030 & 0.0337 & 0.0030 & 0.0165 & 0.0030 & 0.0047 & 0.0219 & \textbf{1.0000} & \textbf{1.0000} \\
150 & 10000 & 0.0221 & 0.0003 & 0.0211 & 0.0003 & 0.0054 & 0.0003 & 0.0005 & 0.0163 & 0.7500 & \textbf{1.0000} \\
\bottomrule
\end{tabular} 
\end{table}

\subsection{Gene Knockout Experiments}

We use the yeast expression data of \citet{kemmeren2014large} to examine whether a model fitted to one set of gene deletions can predict expression under other deletions. The data comprise $755$ wild-type (WT) and $1324$ single-gene knockout (KO) samples, with expression measurements for $6169$ genes. For each target, we use the other $6168$ genes as candidate predictors. Following \citet{meinshausen2016methods}, we pair the targets \texttt{YMR103C}, \texttt{YMR321C}, \texttt{YCL042W}, and \texttt{YLL020C} with the strong-intervention reference genes \texttt{YMR104C}, \texttt{YPL273W}, \texttt{YCL040W}, and \texttt{YLL019C}, respectively.
After excluding deletions of the target gene, we divide the KO samples into five folds by the identity of the deleted gene. In each round, all WT samples form one training environment and four KO folds form the other. The remaining fold contains only deletions absent from the training data. We standardize each predictor using its training mean and standard deviation, retain the original response scale, and fit a common unpenalized intercept across the two environments. Within each fold, we initialize all iterative methods once using the same pooled Lasso fit.

\begin{table}[!t]
\caption{Comparison of different algorithms using gene knockout data.}
\label{tab:yeast}
\renewcommand{\arraystretch}{1.13}\setlength{\tabcolsep}{2pt}
\begin{tabular}{llccccc}
\toprule
Target gene & Method & Train MSE & Test MSE & \makecell{Reference gene\\selected} & \makecell{Mean no. of\\selected genes} & \makecell{Running\\time (s)} \\
\midrule
\texttt{YMR103C} & PLasso & 0.0084 & 0.0121 & 5/5 & 7.4 & \textemdash \\
 & IRMv1-$\ell_1$ & 0.0076 & 0.0106 & 5/5 & 5.4 & \textbf{0.38} \\
 & CoCo-$\ell_1$ & 0.0124 & 0.0186 & 5/5 & 5.2 & 0.49 \\
 & FILM-$\ell_1$ & \textbf{0.0050} & \textbf{0.0063} & 5/5 & \textbf{4.8} & 1.30 \\
 & FILM-$\ell_0$ & 0.0051 & \textbf{0.0063} & 5/5 & \textbf{4.8} & 2.24 \\
 & SEIG & 0.0051 & \textbf{0.0063} & 5/5 & \textbf{4.8} & 1.42 \\
\midrule
\texttt{YMR321C} & PLasso & 0.0133 & 0.0209 & 5/5 & \textbf{2.2} & \textemdash \\
 & IRMv1-$\ell_1$ & 0.0118 & 0.0192 & 5/5 & 2.6 & \textbf{0.19} \\
 & CoCo-$\ell_1$ & 0.0117 & 0.0189 & 5/5 & 3.2 & 0.24 \\
 & FILM-$\ell_1$ & \textbf{0.0094} & \textbf{0.0138} & 5/5 & \textbf{2.2} & 0.32 \\
 & FILM-$\ell_0$ & \textbf{0.0094} & \textbf{0.0138} & 5/5 & \textbf{2.2} & 0.31 \\
 & SEIG & \textbf{0.0094} & \textbf{0.0138} & 5/5 & \textbf{2.2} & 0.34 \\
\midrule
\texttt{YCL042W} & PLasso & 0.0177 & 0.0204 & 5/5 & 16.4 & \textemdash \\
 & IRMv1-$\ell_1$ & 0.0220 & 0.0227 & 5/5 & 5.2 & 3.16 \\
 & CoCo-$\ell_1$ & 0.0313 & 0.0358 & 5/5 & 5.6 & \textbf{0.82} \\
 & FILM-$\ell_1$ & \textbf{0.0164} & \textbf{0.0181} & 5/5 & \textbf{5.0} & 3.86 \\
 & FILM-$\ell_0$ & \textbf{0.0164} & 0.0182 & 5/5 & \textbf{5.0} & 3.72 \\
 & SEIG & \textbf{0.0164} & 0.0182 & 5/5 & \textbf{5.0} & 2.10 \\
\midrule
\texttt{YLL020C} & PLasso & 0.0108 & 0.0132 & 5/5 & 7.0 & \textemdash \\
 & IRMv1-$\ell_1$ & 0.0189 & 0.0244 & 5/5 & 2.8 & \textbf{0.30} \\
 & CoCo-$\ell_1$ & 0.0204 & 0.0267 & 5/5 & 3.0 & \textbf{0.30} \\
 & FILM-$\ell_1$ & \textbf{0.0094} & \textbf{0.0112} & 5/5 & \textbf{2.0} & 0.61 \\
 & FILM-$\ell_0$ & \textbf{0.0094} & \textbf{0.0112} & 5/5 & \textbf{2.0} & 0.63 \\
 & SEIG & \textbf{0.0094} & \textbf{0.0112} & 5/5 & \textbf{2.0} & 0.54 \\
\bottomrule
\end{tabular}
\end{table}

Table~\ref{tab:yeast} reports fold averages of the training and test MSEs, the number of predictors with nonzero coefficients, and the running time per fit, including initialization for the iterative methods. The fifth column counts the folds in which the reference gene is selected. Bold entries indicate column minima for each target at the precision shown, with timing comparisons restricted to the iterative methods listed. \rev{We omit EILLS and the original versions of IRMv1, CoCo, and FILM from the table because all four methods select all $6168$ candidate genes, precluding a meaningful comparison of their ability to identify a sparse subset of predictors.} SEIG and both FILM variants achieve similar test MSEs and outperform PLasso, IRMv1-$\ell_1$, and CoCo-$\ell_1$ for all four targets. All six methods select the reference gene in every fold. SEIG and the two FILM variants select the same set of genes within each fold. SEIG is faster than FILM-$\ell_0$ for three of the four targets.

    \section{Conclusion}
    \label{sec:conclusion}
   % In this work, we propose an efficient and accurate framework for generalized linear models in the identification of environment-invariant features. The proposed framework relaxes the original discrete variables into a continuous formulation and employs a sharp-peak penalty function to achieve an exact penalty treatment, ensuring that the original problem and the penalized problem are equivalent at the global optimum. Moreover, we establish subsequence convergence and global convergence guarantees for the proposed alternating minimization algorithm. Compared with existing methods, our approach provides rigorous theoretical guarantees on algorithmic convergence. In addition, we incorporate the $\ell_0$ norm to address high-dimensional environment-invariant feature identification, which distinguishes our method from existing approaches. Empirical results on simulated datasets demonstrate that our algorithm achieves the highest computational efficiency, and attains better prediction performance in terms of coefficient estimation loss for both linear and logistic regression models. A promising direction for future work is to extend the proposed  framework to more general high-dimensional nonlinear invariant representations.

This paper develops a unified statistical and optimization framework for sparse environment-invariant learning in generalized linear models. The proposed SEIG estimator is supported by population identifiability, non-asymptotic estimation error bounds, and support recovery guarantees. Through binary decomposition and a sharp-peak penalty, we construct an exact continuous penalty formulation that preserves the global minimizers of the original sparse estimator. Based on its closed-form proximal updates, the proposed APGD algorithm enjoys finite-step binary identification, whole-sequence convergence, and a local linear convergence rate. Under suitable conditions, the limit point of APGD is a global minimizer of the SEIG estimator and satisfies the non-asymptotic estimation error bound.  Experiments on synthetic and yeast data demonstrate that SEIG achieves accurate estimation, reliable variable selection, competitive computational efficiency, and strong predictive performance.  Future work may investigate verifiable initialization strategies, weaker conditions for global optimality, data-driven parameter selection, and extensions to more general nonlinear or structured environment-invariant learning models.

    \bibliography{references}
    
    \newpage
    \appendix
\section{Appendix: Proofs of Theorems}\label{appendix}

 \subsection{Proof of Proposition \ref{thm:proximal_closed_form}} \label{proof-proposition-proximal}
    
  \begin{proof} First, by letting 
  $$a^*:=\operatorname{Prox}_{\tau \phi}^{\mathbb{B}}(w)\in[0,1]$$
  it follows from \eqref{prox-phi-B} that 
     \begin{equation}\label{def-w-r}
  \begin{aligned}h(w):= ~ &\underset{ 0\leq a\leq 1 }{\rm min} ~\left\lbrace r(a,w):=\phi(a) + \frac{1}{2\tau} (a- w)^2\right\rbrace\\
   = ~&r\left( a^*,w\right).
  \end{aligned}\end{equation} 
Moreover, one can check that
       \begin{equation*} 
  \begin{aligned}
  h(w) - \frac{w^2}{2\tau}&=\phi(a^*) + \frac{(a^*- w)^2}{2\tau} - \frac{w^2}{2\tau}\\
  & = \phi(a^*) + \frac{(a^*)^2}{2\tau} - \frac{a^* w}{\tau}
  \end{aligned}
  \end{equation*} 
  is non-increasing in $w$. Therefore,   it has
       \begin{equation} \label{property-decreasing}
  h(w_i) -   h(w_j) \geq     \frac{w^2_i}{2\tau} - \frac{w^2_j}{2\tau}  \quad  ~\text{if}~~ w_i \leq w_j.
  \end{equation} 
Additionally, observe that  
    \begin{equation}\label{decompose-S-RJ}
    \mathbb{S}=\{\ba \in \mathbb{R}^p \mid \Vert \ba \Vert_0 \leq s\} = \bigcup_{J\in \mathbb{J}} \{\ba \in \mathbb{R}^p \mid  a_i=0,\forall i\notin J\} =:\bigcup_{J\in \mathbb{J}} \mathbb{R}_J^p, 
    \end{equation}
    where $\mathbb{J}:=\{J\subset[p]~|~|J|=s\}.$ These observations give
  \begin{align}\label{min-varphhi-F}
     &    \underset{\ba  }{\rm min}\left\lbrace \varphi(\ba ) + \frac{1}{2\tau} \|\ba - \bw\|^2~\Big|~\ba \in \mathbb{K}=\mathbb{S} \cap \mathbb{B}^p\right\rbrace \nonumber\\  
      = ~ &\underset{\ba }{\rm min}\left\{\varphi(\ba ) + \frac{1}{2\tau} \|\ba - \bw\|^2~\Big|~0\leq a_i \leq 1,~\forall~ i\in[p],~ \gfix{\ba\in\mathbb{R}_J^p\text{ for some }J\in\mathbb{J}} \right\}\nonumber\\ 
   %   = ~ &\min_{J\in \mathbb{J}}\underset{\ba }{\rm min}\left\{\varphi(\ba ) + \frac{1}{2\tau} \|\ba - \bw\|^2~\Big|~0\leq a_i \leq 1,~\forall~ i\in[p],~ \ba\in  \mathbb{R}_J^p \right\}\nonumber\\
      = ~ &\min_{J\in \mathbb{J}}\underset{\ba }{\rm min}\left\{\sum_{i=1}^p r(a_i,w_i)~\Big|~0\leq a_i \leq 1,~\forall~ i\in[p],~ a_j=0,~\forall  j\notin J \right\}\nonumber\\ 
        = ~ &\min_{J\in \mathbb{J}} \left\{ \sum_{i\in J}  \underset{a_i}{\rm min} \left\{  r(a_i,w_i)~\Big|~0\leq a_i \leq 1 \right\} +  \sum_{i\notin J} \underset{a_i}{\rm min} \left\{ r(a_i,w_i)~\Big|~a_i=0 \right\}  \right\}\nonumber\\ 
        = ~ &\min_{J\in \mathbb{J}} \left\{  \sum_{i\in J}  h(w_i)   +  \sum_{i\notin J} \frac{w_i^2}{2\tau}  \right\},
      \end{align}
 where the first equality follows from \eqref{decompose-S-RJ}, the second and last equalities follow from the definitions of $r$ and $h$ in \eqref{def-w-r}.  As $\mathbb{I}(\bw)$ is any index set corresponding to \(s\) largest components of $\bw$, we have $|J|=|T|=s$ for \gfix{$T:=\mathbb{I}(\bw)$} and $J\in\mathbb{J}$,  thereby $|J\setminus T|=|T\setminus J|$. This yields
\begin{align*}
      &  \sum_{i\in J}  h(w_i)   +  \sum_{i\notin J} \frac{w_i^2}{2\tau} -  \sum_{i\in T}  h(w_i)   -  \sum_{i\notin T} \frac{w_i^2}{2\tau} \\
   % =~ &   \sum_{i\in J\setminus T }  h(w_i)   +  \sum_{i\notin J} \frac{w_i^2}{2\tau} -  \sum_{i\in T \setminus J}  h(w_i)   -  \sum_{i\notin T} \frac{w_i^2}{2\tau} \\
     = ~ &  \gfix{\sum_{i\in J\setminus T}\left(h(w_i)-\frac{w_i^2}{2\tau}\right)
       -\sum_{i\in T\setminus J}\left(h(w_i)-\frac{w_i^2}{2\tau}\right)} \\
     \geq ~ & \gfix{0},
\end{align*} 
      \gfix{where the inequality follows from \eqref{property-decreasing}: $h(w)-w^2/(2\tau)$ is non-increasing in $w$, and $T$ contains the indices of the $s$ largest components of $\bw$.} This shows that $T$ minimizes the objective function in the last  equation in \eqref{min-varphhi-F}, which together with \eqref{def-w-r} results in \eqref{prox-varphi-closed-form}. 
    \end{proof} 
   \subsection{Sharp Peak Functions}\label{app:spf}
\begin{definition}[Sharp-Peak Functions \citep{zhou2025sharp}]\label{def:sharp_peak}
        A proper function $ \phi : \mathbb{R} \to \mathbb{R} \cup \{\infty\} $ is called a sharp-peak function if it satisfies the following conditions:
        \begin{enumerate}[topsep=2pt,parsep=2pt]
            \item[(c1)] $ \phi(x) \geq 0, \forall x \in [0,1] $ and $ \phi(x) = 0 $ if and only if $ x \in \{0,1\} $.
            \item[(c2)] $ \phi $ is lower semicontinuous on $ \mathbb{B} $ and there exists a $ c > 0 $ such that
            \begin{equation}\label{eq:sharp_peak_subgradient_bound}
                |\nu| \geq c, \quad \forall \nu \in \partial \phi(x), \ \forall x \in \mathbb{B}.
            \end{equation}
            \item[(c3)] $ \partial (\phi(x) + \delta_{\mathbb{B}}(x)) = \partial \phi(x) + \widehat{N}_{\mathbb{B}}(x) $ for any $ x \in \{0,1\} $.
        \end{enumerate}
    \end{definition}
    In (c3), $\widehat{N}_{\mathbb{B}}(x)$ stands for the regular normal cone \citep{rockafellar1998variational}, which is given by 
   \begin{equation*} 
    \widehat{N}_{\mathbb{B}}(x){=}
    \begin{cases}
    (-\infty, 0], & \text{if } x = 0, \\
    \{0\}, & \text{if } x \in (0, 1), \\
    [0, +\infty), & \text{if } x = 1.
    \end{cases}
 \end{equation*}
A typical sharp-peak function used in this paper is defined as follows:
\begin{equation}
\label{spf-phi-1}
\phi(x)=\frac{\left(6- \left|2x- 1\right|\right)^2-25}{20}.
\end{equation}
    We choose \eqref{spf-phi-1} since it enables the proposed algorithm to perform very well \citep{zhou2025sharp}. 
    It is easy to verify that $c$ defined in \eqref{eq:sharp_peak_subgradient_bound} for $\phi$ in \eqref{spf-phi-1} is $c=1$, namely    \begin{equation}\label{eq:sharp_peak_subgradient_bound-phi}
                |\nu| \geq 1, \quad \forall \nu \in \partial \phi(x), \ \forall x \in \mathbb{B}. \end{equation}

\subsection{Proofs of Theorems in Section \ref{sec:model}}
\label{sec:proofs-statistical-properties}
For simplicity, we introduce some notation. For any $\bbeta \in \mathbb{S}$, let $$\bDelta := \bbeta - \bbeta^*.$$ For each environment $e\in[{E}]$, denote
\begin{equation}\label{def-4-H}
\begin{aligned}
\widehat{\bH}^{(e)}(\bbeta) &:= \int_0^1 \bH^{(e)}(\bbeta^*+r\bDelta)\,dr,\quad&\bH^{(e)}(\bbeta) &:
= \bbE\bigl[\psi'(\langle \bbeta, \bX^{(e)} \rangle) \bX^{(e)} \bX^{(e)\top}\bigr],\\
\widehat{\bG}^{(e)}(\bbeta) &:= \int_0^1  {\bG}^{(e)}(\bbeta^*+r\bDelta)\,dr,\quad& {\bG}^{(e)}(\bbeta) &:= \frac{1}{n_{e}}\sum_{i=1}^{n_{e}} \psi'(\langle \bbeta, \bX_i^{(e)} \rangle) \bX_i^{(e)} \bX_i^{(e)\top}.
\end{aligned}
\end{equation}
For $S\subseteq[p]$, $\nabla_S L^{(e)}(\bbeta)$ denotes the
restriction of $\nabla L^{(e)}(\bbeta)$ to $S$, and the same notation
applies to empirical gradients.
In addition, one can verify from \eqref{Model:ELGLM} and \eqref{def-Le-hat}  that
\begin{align}\label{cal-gradients}
 \nabla L^{(e)}(\bbeta )&= \bbE\left[ \left( \psi(\langle \bbeta, \bX^{(e) }\rangle )-Y^{(e)}  \right) \bX^{(e)} \right],  \nonumber\\ 
  \nabla \widehat{L}^{(e)}(\bbeta ) & =  \dfrac{1}{n_e} \sum_{i=1}^{n_e} \Big[\left(\psi(\langle\bbeta, \bX_i^{(e)}\rangle) - Y_i^{(e)}  \right)\bX_i^{(e)}\Big],\nonumber\\ 
 \nabla L^{(e)}(\bbeta^*) &= -\bbE[\varepsilon^{(e)}\bX^{(e)}],\\
\nabla \widehat{L}^{(e)}(\bbeta^*) &= \dfrac{1}{n_e} \sum_{i=1}^{n_e} \Big[\left(\psi(\langle\bbeta^*, \bX_i^{(e)}\rangle) - Y_i^{(e)}  \right)\bX_i^{(e)}\Big]\nonumber\\ 
&  = -\dfrac{1}{n_e} \sum_{i=1}^{n_e} \varepsilon_i^{(e)}\bX_i^{(e)}.\nonumber 
\end{align}
For each $e\in[E]$, let $P^{(e)}$ denote the distribution of
$\bX^{(e)}$ and define
\[
P_{n_e}^{(e)}f:=\frac1{n_e}\sum_{i=1}^{n_e}f(\bX_i^{(e)}), \qquad P^{(e)}f:=\mathbb E[f(\bX^{(e)})].
\]
We also define the following sample-dependent quantities,
\begin{equation}\label{eq:sample-def}
\begin{aligned}
&{N_0} := \min_{e\in [E]}  n_e, \quad
N_1  := \left( \sum_{e=1}^E  \frac{1}{n_e E} \right)^{-1}, \quad
 N_2  :=  \left( \sum_{e=1}^E  \frac{1}{n_e^{3/2} E} \right)^{-1},  \\
&V(t): =  t+s^* + s\log\left(  \frac{ep}{s}\right) , \quad~~ W(t) := \sqrt{\frac{V(t)}{E N_1}} +  \frac{V(t)}{E{N_0} },\\
&W^{(e)}(t) := \sqrt{\frac{V(t)}{n_e}} +  \frac{V(t)}{n_e}, \qquad W_E(t) := \frac{1}{E}\sum_{e=1}^{E} W^{(e)}(\log(Ee^t)), \\
& \overline{W}_E(t) := (\sigma_x +1) W_E(t) + \sigma_x^2 \sqrt{ s^* +\vartheta(t) }\left(\frac{\sqrt{V(\vartheta(t))}}{{N_1}}    + \frac{V(\vartheta(t)) }{N_2}
\right), 
%&\Theta(C,t_1,t_2,t_3,t_4):=C L_\psi^{t_1} \kappa_U^{t_2} \sigma_x^{t_3} \sigma_\varepsilon^{t_4} \\
\end{aligned}
\end{equation}
where $\vartheta(t)=\log(Ee^t)$ is defined in \eqref{def-SG-beta-V}. Let
\begin{equation}\label{eq:def-Theta}
\Theta(C,t_1,t_2,t_3,t_4):=C L_\psi^{t_1} \kappa_U^{t_2} \sigma_x^{t_3} \sigma_\varepsilon^{t_4}.
\end{equation}
For instance, $\Theta(C,1,1/2,1,1)=C L_\psi  \kappa_U^{1/2} \sigma_x \sigma_\varepsilon$ and $\Theta(4,1,3,1,0)=4 L_\psi  \kappa_U^{3} \sigma_x$.
Finally, denote
\begin{equation}\label{def-varpi-S}
\begin{aligned}
&\bmu^{(e)}(S):=\bbE\bigl[\varepsilon^{(e)}\bX_S^{(e)}\bigr],\qquad \mu_S:=\sqrt{\frac{1}{E } \sum_{e=1}^{E} \|\bmu^{(e)}(S) \|^2}.
\end{aligned}
\end{equation}

\subsubsection{Preliminaries}
\begin{definition}[Sub-Gaussian random variables {\citep[Definition~2.5.6]{vershynin2018high}}]
\label{def:subgaussian}
The sub-Gaussian norm of a random variable $X$ is defined by
\begin{equation*}
\|X\|_{\psi_2}:=\inf\left\{c>0:\mathbb E\exp\left(\frac{|X|^2}{c^2}\right)\le 2\right\}.
\end{equation*}
A random variable $X$ is called sub-Gaussian if
$\|X\|_{\psi_2}<\infty$. If  $\mathbb E X=0$, then this definition is equivalent, up to universal constants, to the moment-generating function condition
\begin{equation*}
\mathbb E\exp(\lambda X)\le\exp\left(C\lambda^2\|X\|_{\psi_2}^2\right),\qquad \forall \lambda\in\mathbb R.
\end{equation*}
\end{definition}

\begin{definition}[Sub-exponential random variables {\citep[Definition~2.7.5]{vershynin2018high}}]
\label{def:subexponential}
The sub-exponential norm of a random variable $X$ is defined by
\begin{equation*}
\|X\|_{\psi_1}:=\inf\left\{c>0:\mathbb E\exp\left(\frac{|X|}{c}\right)\le 2\right\}.
\end{equation*}
A random variable $X$ is called sub-exponential if
$\|X\|_{\psi_1}<\infty$.
If $\mathbb E X=0$, then this definition is
equivalent, up to universal constants, to the
moment-generating-function condition
\begin{equation*}
\mathbb E\exp(\lambda X)\le\exp\left(C\lambda^2\|X\|_{\psi_1}^2\right),\qquad|\lambda|\le\frac{c}{\|X\|_{\psi_1}},
\end{equation*}
where $c,C>0$ are universal constants.
\end{definition}

\begin{lemma}[Product of sub-Gaussian random variables
{\citep[Lemma~2.7.7]{vershynin2018high}}]
\label{lem:subgau-exp}
If $X_1$ and $X_2$ are sub-Gaussian random variables, then
$X_1X_2$ is sub-exponential and
\begin{equation*}
\|X_1X_2\|_{\psi_1}\le C \|X_1\|_{\psi_2}\|X_2\|_{\psi_2},
\end{equation*}
where $C>0$ is a universal constant.
\end{lemma}

\begin{lemma}[Bernstein inequality for sums of independent
sub-exponential random variables
{\citep[Theorem~2.8.1]{vershynin2018high}}]
\label{lem:subexp-concentration}
Let $X_1,\ldots,X_N$ be independent sub-exponential random
variables. Then there exists a universal constant $C>0$ such that,
for every $t>0$,
\begin{equation*}
\mathbb P\left(\left|\sum_{i=1}^N \bigl(X_i-\mathbb EX_i\bigr)
\right| > C\left[\sqrt{t\sum_{i=1}^N\|X_i\|_{\psi_1}^2}+t\max_{i\in[N]}\|X_i\|_{\psi_1}\right]\right)\le 2\exp(-t).
\end{equation*}
\end{lemma}

\begin{lemma}[Covering and net bounds]
\label{lem:covering}
Let $T\subseteq[p]$, for every $\varepsilon\in(0,1)$, there exists an $\varepsilon$-net $\{\bw_k\}_{k=1}^{M_T}\subseteq\mathbb U(T)$ with respect to the Euclidean norm such that
\[
M_T:=N\left(\varepsilon,\mathbb U(T),\|\cdot\|\right)\le
\left(1+ {2}/{\varepsilon}\right)^{|T|}.
\]
If $\bb\in\mathbb R^p$ satisfies $\Gamma(\bb)\subseteq T$, then
\begin{equation}\label{eq:covering-vector}
\|\bb\| \le \frac{1}{1-\varepsilon} \max_{k\in[M_T]}|\langle\bw_k,\bb\rangle|.
\end{equation}
If $\bA\in\mathbb R^{p\times p}$ is symmetric and supported on $T\times T$, meaning $A_{jk}=0$ whenever $j \notin T\text{ or }k\notin T$.
Then, for every $\varepsilon\in(0,1/2)$,
\begin{equation}\label{eq:covering-symmetric}
\|\bA\|_{\mathrm{op}}\le\frac{1}{1-2\varepsilon}
\max_{k\in[M_T]}|\bw_k^\top\bA\bw_k|.
\end{equation}
\end{lemma}

\begin{proof}
Since $\mathbb U(T)$ is isometric to the Euclidean unit sphere
in $\mathbb R^{|T|}$, the covering bound follows from
Corollary~4.2.11 of \citet{vershynin2018high}.
\[
M_T=N\left(\varepsilon,\mathbb U(T),\|\cdot\|\right)
\le \left(1+ {2}/{\varepsilon}\right)^{|T|}.
\]
We first prove \eqref{eq:covering-vector}. If $\bb=0$, the result is immediate. Otherwise, set $\bw:=\frac{\bb}{\|\bb\|}\in\mathbb U(T)$. By the covering property, there exists $k_0\in[M_T]$ such that
$ \|\bw-\bw_{k_0}\|\le\varepsilon.$ 
The triangle and Cauchy--Schwarz inequalities yield
\begin{equation*}
    \|\bb\|=|\langle\bw,\bb\rangle| \le |\langle\bw_{k_0},\bb\rangle|+|\langle\bw-\bw_{k_0},\bb\rangle| \le \max_{k\in[M_T]}|\langle\bw_k,\bb\rangle| + \varepsilon\|\bb\|.
\end{equation*}
Therefore,
\begin{equation*}
   \|\bb\| \le \frac{1}{1-\varepsilon} \max_{k\in[M_T]}|\langle\bw_k,\bb\rangle| 
\end{equation*}
which proves \eqref{eq:covering-vector}. We next prove \eqref{eq:covering-symmetric}. Since $\bA$ is symmetric
and supported on $T\times T$,
\[
\|\bA\|_{\mathrm{op}}=\sup_{\bw\in\mathbb U(T)}|\langle\bw,\bA\bw\rangle|.
\]
Choose $\bw\in\mathbb U(T)$ attaining the supremum. By the covering property, there is $k_0\in[M_T]$ such that $
\|\bw-\bw_{k_0}\|\le\varepsilon. $
Using this and the following condition
\[
\langle\bw,\bA\bw\rangle-\langle\bw_{k_0},\bA\bw_{k_0}\rangle=\langle(\bw-\bw_{k_0}),\bA\bw\rangle+\langle\bw_{k_0},\bA(\bw-\bw_{k_0})\rangle,
\]
we obtain
\[
\begin{aligned}
    \|\bA\|_{\mathrm{op}}&\le|\langle\bw_{k_0},\bA\bw_{k_0}\rangle|+2\|\bw-\bw_{k_0}\|\|\bA\|_{\mathrm{op}}\|\bw\|\\[1ex]
    &\le \max_{k\in[M_T]}|\langle\bw_k,\bA\bw_k\rangle|+2\varepsilon\|\bA\|_{\mathrm{op}}.
\end{aligned}
\]
Thus
\[
\|\bA\|_{\mathrm{op}}\le\frac{1}{1-2\varepsilon}
\max_{k\in[M_T]}|\langle\bw_k,\bA\bw_k\rangle|.
\]
which proves \eqref{eq:covering-symmetric}.
\end{proof}

\begin{lemma}\label{lem:cross_moment_bound}
Under Assumptions \ref{ass:subg_cov} and \ref{ass:subg_noise}, for any $e \in [E]$, it holds
\[
\left\| \bbE[\varepsilon^{(e)} \bX^{(e)}] \right\| \leq \sigma_\varepsilon \sqrt{\kappa_U}.
\]
\end{lemma}

\begin{proof}
Let $\boldsymbol{z} = ((\bX^{(e)})^\top, \varepsilon^{(e)})^\top$ be a $(p+1)$-dimensional random vector. Define
\[
\bA := \bbE[\boldsymbol{z} \boldsymbol{z}^\top]=
\begin{bmatrix}
\bSigma^{(e)} & \bbE[\varepsilon^{(e)} \bX^{(e)}] \\
(\bbE[\varepsilon^{(e)} \bX^{(e)}])^\top & \bbE[|\varepsilon^{(e)}|^2]
\end{bmatrix}.
\]
This matrix is positive semidefinite. The invertibility of $\bSigma^{(e)}$  implies that 
\[
\bbE[|\varepsilon^{(e)}|^2] - \left\langle \bbE[\varepsilon^{(e)} \bX^{(e)}], \left( \bSigma^{(e)} \right)^{-1} \bbE[\varepsilon^{(e)} \bX^{(e)}] \right\rangle \geq 0.
\]
Hence we have
\begin{align*}
\left\| \bbE[\varepsilon^{(e)} \bX^{(e)}] \right\|^2 \kappa_U^{-1}
%&\leq \left\| \bbE[\varepsilon^{(e)} \bX^{(e)}] \right\|^2 \lambda_{\min}\left( (\bSigma^{(e)})^{-1} \right) \\
\leq \left\langle \bbE[\varepsilon^{(e)} \bX^{(e)}], \left( \bSigma^{(e)} \right)^{-1}  \bbE[\varepsilon^{(e)} \bX^{(e)}] \right\rangle\leq \bbE[|\varepsilon^{(e)}|^2] \leq \sigma_\varepsilon^2,
\end{align*}
where the first inequality follows from Assumption \ref{ass:subg_cov} and the last inequality follows from Assumption \ref{ass:subg_noise}. This completes the proof.
\end{proof}

\begin{lemma}\label{lem:expectation_bound}
Under Assumptions~\ref{ass:subg_cov} and~\ref{ass:smooth_phi},
\begin{equation*}
\frac{1}{E } \sum_{e=1}^{E}  \left\| \bmu^{(e)}(S) \right\|^2
\leq 2J(\bbeta) + 2L_\psi^2\kappa_U^2 \|\bDelta\|^2.
\end{equation*}
\end{lemma}

\begin{proof} 
A direct calculation gives
\begin{align*}
  \left\| \bmu^{(e)}(S)  \right\|^2
&=   \left\| \bbE\Big[ \Big(Y^{(e)} - \psi(\langle\bbeta^{*}, \bX^{(e)} \rangle)\Big) \bX_S^{(e)} \Big] \right\|^2 \\
&=  \left\| \bbE\Big[ \Big( Y^{(e)} - \psi(\langle\bbeta, \bX^{(e)} \rangle)  +  \psi(\langle\bbeta, \bX^{(e)} \rangle) - \psi(\langle\bbeta^{*}, \bX^{(e)} \rangle)  \Big) \bX_S^{(e)} \Big] \right\|^2 \\
&\leq 2 \left\| \bbE\Big[ (Y^{(e)} - \psi(\langle\bbeta, \bX^{(e)} \rangle)) \bX_S^{(e)} \Big] \right\|^2 \\
&+2  \left\| \bbE\Big[ \Big(\psi(\langle\bbeta, \bX^{(e)} \rangle) - \psi(\langle\bbeta^{*}, \bX^{(e)} \rangle)\Big) \bX_S^{(e)} \Big] \right\|^2 \\
&= 2 \left\| \bbE\Big[ (Y^{(e)} - \psi(\langle\bbeta, \bX^{(e)} \rangle)) \bX_S^{(e)} \Big] \right\|^2 + 2  \left\| \widehat{\bH}_{S,:}^{(e)} \bDelta \right\|^2,
\end{align*}
which by the definition of $J(\bbeta)$ in \eqref{def-pooled-population-risk} yields
\begin{equation*}
\begin{aligned}
\frac{1}{E } \sum_{e=1}^{E}  \left\| \bmu^{(e)}(S)  \right\|^2
& \leq  2J(\bbeta) + \frac{2}{E} \sum_{e=1}^{E}  \left\| \widehat{\bH}_{S,:}^{(e)} \bDelta \right\|^2 \\
&\leq 2J(\bbeta) + 2L_\psi^2 \kappa_U^2 \|\bDelta\|^2,
\end{aligned}
\end{equation*}
as desired. 
\end{proof}

\begin{lemma}[Dudley's entropy integral{\citep[Theorem 8.1.3 and Remark 8.1.5]{vershynin2018high}}]
\label{lem:dudley-entropy}
Let $(\mathcal T,d)$ be a totally bounded semimetric space, and let
$\{X_t:t\in\mathcal T\}$ be a separable stochastic process satisfying
the sub-Gaussian increment condition
\[
\mathbb E\exp\left\{\lambda(X_t-X_s)\right\}\le\exp\left\{\frac{\lambda^2d(t,s)^2}{2}\right\}
\]
for every $s,t\in\mathcal T$ and $\lambda\in\mathbb R$.
Then, for every fixed $t_0\in\mathcal T$,
\[
\mathbb E\sup_{t\in\mathcal T}|X_t-X_{t_0}|\le C\int_0^{\operatorname{diam}(\mathcal T,d)}\sqrt{\log N(\varepsilon,\mathcal T,d)}\,d\varepsilon,
\]
provided that the entropy integral on the right-hand side is finite.
Here
\[
\operatorname{diam}(\mathcal T,d):=\sup_{s,t\in\mathcal T}d(s,t),
\]
and $C>0$ is a universal constant.
\end{lemma}

\begin{lemma}[Bernstein concentration under sub-exponential coordinate differences]
\label{lem:subexp-coordinate-concentration}
Let $X_1,\ldots,X_n$ be independent random variables, and let
$Z:=h(X_1,\ldots,X_n)$ be a measurable function. Suppose that, for every $i\in[n]$, there exists a nonnegative measurable function $B_i$ such that
\[
\left|h(x_1,\ldots,x_i,\ldots,x_n)-h(x_1,\ldots,x_i',\ldots,x_n)\right|\le B_i(x_i)+B_i(x_i')
\]
for all admissible $x_1,\ldots,x_n$ and $x_i'$. Suppose further that
\[
\max_{i\in[n]}\|B_i(X_i)\|_{\psi_1}\le K.
\]
Then there exists a universal constant $C>0$ such that, for every
$u>0$,
\begin{equation}\label{eq:subexp-coordinate-concentration}
    \mathbb P\left(|Z-\mathbb EZ|\le CK\bigl(\sqrt{nu}+u\bigr)\right)\ge 1-2\exp(-u).
\end{equation}
\end{lemma}

\begin{proof}
Let
\[
\mathcal A_i:=\sigma(X_1,\ldots,X_i),\qquad i=0,\ldots,n,
\]
where $\mathcal A_0$ is the trivial $\sigma$-field, and define the Doob martingale differences
\[
D_i:=\mathbb E[Z\mid\mathcal A_i]-\mathbb E[Z\mid\mathcal A_{i-1}], \qquad i\in[n].
\]
Then
\[
Z-\mathbb EZ=\sum_{i=1}^nD_i,\qquad\mathbb E[D_i\mid\mathcal A_{i-1}]=0.
\]
For each $i\in[n]$, let $X_i'$ be an independent copy of $X_i$,
independent of $X_1,\ldots,X_n$. Conditionally on
$\mathcal A_i$, the martingale difference $D_i$ can be represented as a conditional expectation of the difference obtained by replacing $X_i$ with $X_i'$. More precisely,
\[
D_i=\mathbb E\Big[h(X_1,\ldots,X_i,\ldots,X_n)-h(X_1,\ldots,X_i',\ldots,X_n)\ \Big|\ \mathcal A_i \Big],
\]
Therefore, by the coordinate-difference condition and conditional Jensen's inequality,
\[
|D_i|\le\mathbb E\left[B_i(X_i)+B_i(X_i')\mid\mathcal A_i\right]
=B_i(X_i)+\mathbb EB_i(X_i).
\]
The assumption $\left\|B_i(X_i)\right\|_{\psi_1}\le K$ implies the moment bound
\[
\left(\mathbb E B_i(X_i)^m\right)^{1/m}\le CmK,\qquad m\ge1.
\]
In particular, $\mathbb EB_i(X_i)\le CK$. Since $X_i$ is independent of $\mathcal A_{i-1}$, the preceding pointwise bound on $D_i$ gives, for every integer $m\ge2$,
\[
\begin{aligned}
\mathbb E\left[|D_i|^m\mid\mathcal A_{i-1}\right]
&\le\mathbb E\left[\left(B_i(X_i)+\mathbb EB_i(X_i)\right)^m \mid\mathcal A_{i-1}\right]\\
&\le(CmK)^m \le m!(C_1K)^m
\end{aligned}
\]
for a universal  $C_1>0$.
Using $\mathbb E[D_i\mid\mathcal A_{i-1}]=0$ and expanding the exponential series yield
\[
\begin{aligned}
\mathbb E\left[\exp(\lambda D_i)\mid\mathcal A_{i-1}\right]
&=1+\sum_{m=2}^{\infty}\frac{\lambda^m}{m!}\mathbb E\left[D_i^m \mid\mathcal A_{i-1}\right]\\
& \le 1+\sum_{m=2}^{\infty}\left(C_1K|\lambda|\right)^m.
\end{aligned}
\]
Consequently, there exist universal constants $c,C_2>0$ such that
\begin{equation}
\label{eq:conditional-mgf-Di}
\mathbb E\left[\exp(\lambda D_i)\mid\mathcal A_{i-1}\right]\le \exp\left(C_2\lambda^2K^2\right),\qquad |\lambda|\le\frac{c}{K}.
\end{equation}

Let $S_k:=\sum_{i=1}^kD_i$. Applying
\eqref{eq:conditional-mgf-Di} recursively gives
\[
\begin{aligned}
\mathbb E\exp(\lambda S_n)&=\mathbb E\left[\exp(\lambda S_{n-1})\mathbb E\{\exp(\lambda D_n)\mid\mathcal A_{n-1}\}
\right] \\[1ex]
&\le\exp(C\lambda^2K^2)\,\mathbb E\exp(\lambda S_{n-1})\le\exp(Cn\lambda^2K^2)
\end{aligned}
\]
for every $|\lambda|\le c/K$. Therefore, the exponential
Markov inequality yields
\[
\mathbb P(S_n>t)\le\inf_{0<\lambda\le c/K}\exp\left(-\lambda t+C_2n\lambda^2K^2\right).
\]
Choosing
\[
\lambda:=\min\left\{\frac{t}{2C_2nK^2},\frac{c}{2K}\right\},
\]
gives
\[
\mathbb P\left(S_n>t\right)\le\exp\left[-c_1
\min\left\{\frac{t^2}{nK^2},\frac{t}{K}\right\}\right].
\]
The same argument applied to $-S_n$ gives
\[
\mathbb P\left(|S_n|>t\right)\le2\exp\left[-c_1\min\left\{\frac{t^2}{nK^2},\frac{t}{K}\right\}\right].
\]
Finally, taking $t=CK(\sqrt{nu}+u)$ and using
$S_n=Z-\mathbb EZ$ proves \eqref{eq:subexp-coordinate-concentration}.
\end{proof}

\begin{lemma}[Environmentwise concentration for a fixed sparse direction]
\label{lem:fixed-environment-vc-hessian}
Under Assumptions~\ref{ass:data}, \ref{ass:subg_cov}, \ref{ass:smooth_phi}, and \ref{ass:sparse-vc}, let
$T\subseteq[p]$ satisfy $|T|\le m:=s+s^*$ and $\bw\in\mathbb{U}(T)$. Define
\begin{equation*}
\mathcal F_{T,\bw}:=\left\{f_{\btheta,\bw}:\Gamma(\btheta)\subseteq T\right\},
\end{equation*}
where
\begin{equation*}
f_{\btheta,\bw}(\bx):=\psi'\bigl(\langle\btheta,\bx\rangle\bigr)\langle \bw,\bx\rangle^2.
\end{equation*}
For every $u>0$, with probability at least $1-2\exp(-u)$,
\begin{equation*}
\sup_{\Gamma(\btheta)\subseteq T}\left|\bigl(P_{n_e}^{(e)}-P^{(e)}\bigr)f_{\btheta,\bw}\right|\le C L_\psi\kappa_U\sigma_x^2
\Gamma(T,u),\qquad \Gamma(T,u):=\sqrt{\frac{|T|+u}{n_e}}+\frac{|T|+u}{n_e}.
\end{equation*}
The constant $C>0$ depends only on the constants appearing in
Assumption~\ref{ass:subg_cov} and
\ref{ass:sparse-vc}.
\end{lemma}
\begin{proof}
Continuity of $\psi'$ implies that every $f_{\btheta,\bw}$ is a
pointwise limit of functions indexed by rational vectors supported on $T$.
Thus $\mathcal F_{T,\bw}$ is pointwise measurable.
By Assumption~\ref{ass:smooth_phi}, $0<\psi'(t)\le L_\psi$.
Consequently, for every $f_{\btheta,\bw}\in\mathcal F_{T,\bw}$,
\begin{equation*}
|f_{\btheta,\bw}(\bx)|=\psi'\bigl(\langle\btheta,\bx\rangle\bigr)|\langle\bw,\bx\rangle|^2 \le L_\psi|\langle\bw,\bx\rangle|^2.
\end{equation*}
Therefore, $F_{\bw}(\bx):=L_\psi|\langle\bw,\bx\rangle|^2$ is an envelope of $\mathcal F_{T,\bw}$.
Since $\bw\in\mathbb U(T)$, we have $\|\bw\|=1$. By Assumption~\ref{ass:subg_cov}, $\langle\bw,\bX^{(e)}\rangle$ is a centered sub-Gaussian random variable satisfying
\begin{equation*}
    \|\langle \bw,\bX^{(e)}\rangle\|_{\psi_2} \le C\sigma_x\sqrt{\kappa_U}.
\end{equation*}
Since the square of a sub-Gaussian random variable is
sub-exponential,
\begin{equation}\label{eq:env-envelope}
    \begin{aligned}
    \|F_{\bw}(\bX^{(e)})\|_{\psi_1} &=L_\psi\bigl\||\langle \bw,\bX^{(e)}\rangle|^2\bigr\|_{\psi_1} \\
    &\le C L_\psi\|\langle \bw,\bX^{(e)}\rangle\|_{\psi_2}^2\\
    &\le \Theta(C,1,1,2,0)
    \end{aligned}
\end{equation}
Introduce
$\mathcal F_{T,\bw}^{0}:=\mathcal F_{T,\bw}\cup\{0\}$
so that zero can be used as the reference point in Dudley's
entropy integral. Since adjoining one function increases the
covering number by at most one, Assumption~\ref{ass:sparse-vc}
gives, for every $\varepsilon\in(0,1]$ and probability measure $Q$
with $0<\|F_{\bw}\|_{Q,2}<\infty$,
\begin{equation}\label{eq:env-entropy}
\log N\left(\varepsilon\|F_{\bw}\|_{Q,2},\mathcal F_{T,\bw}^{0},L_2(Q)\right)\le\log 2+v_0|T|\log\left( {A}/{\varepsilon}\right).
\end{equation}
By the symmetrization inequality for empirical processes \citep[Exercise 8.3.24]{vershynin2018high},
\begin{equation}\label{eq:env-sym}
    \mathbb E \sup_{f\in\mathcal F_{T,\bw}} \left| \bigl(P_{n_e}^{(e)}-P^{(e)}\bigr)f\right| \le 2\mathbb E \sup_{f\in\mathcal F_{T,\bw}^{0}}\left|\frac1{n_e}\sum_{i=1}^{n_e}\xi_i f(\bX_i^{(e)})\right|,
\end{equation}
where $\xi_1,\ldots,\xi_{n_e}$ are independent Rademacher
random variables independent of the observations.
Conditionally on
$\bX_1^{(e)},\ldots,\bX_{n_e}^{(e)}$, define the Rademacher process
\begin{equation*}
R_e(f):=\frac1{n_e}\sum_{i=1}^{n_e}\xi_i f(\bX_i^{(e)}),\qquad f\in\mathcal F_{T,\bw}^{0}.
\end{equation*}
Conditionally on the observations, Hoeffding's inequality for Rademacher sums \citep[Theorem 2.2.5]{vershynin2018high} shows that $\{R_e(f):
f\in\mathcal F_{T,\bw}^{0}\}$ is a centered sub-Gaussian process with respect to the semimetric
\begin{equation}\label{eq:env-rademacher-metric}
\begin{aligned}
d_{n_e}(f,g)&:=\left[\frac1{n_e^2}\sum_{i=1}^{n_e}\left\{f(\bX_i^{(e)})-g(\bX_i^{(e)})\right\}^2\right]^{1/2} =\frac1{\sqrt{n_e}}\|f-g\|_{P_{n_e}^{(e)},2}.
\end{aligned}
\end{equation}
That is, for every $f,g\in\mathcal F_{T,\bw}^{0}$ and $\lambda\in\mathbb R$,
\begin{equation}\label{eq:env-rademacher-increments}
\mathbb E_\xi \exp\left\{\lambda\bigl(R_e(f)-R_e(g)\bigr)\right\}
\le\exp\left\{\frac{\lambda^2d_{n_e}(f,g)^2}{2}\right\}.
\end{equation}
Next, for every $f,g\in\mathcal F_{T,\bw}^{0}$, the nonnegativity of $\psi'$ and the envelope property imply
\begin{equation*}
|f(\bx)-g(\bx)|\le F_{\bw}(\bx).
\end{equation*}
Consequently,
\begin{equation*}
\operatorname{diam}\left(\mathcal F_{T,\bw}^{0},d_{n_e}\right)\le\frac1{\sqrt{n_e}}\|F_{\bw}\|_{P_{n_e}^{(e)},2}.
\end{equation*}
Applying Lemma~\ref{lem:dudley-entropy} conditionally on the
observations, with the zero function as the reference point, yields
\begin{equation*}
\begin{aligned}
\mathbb E_\xi \sup_{f\in\mathcal F_{T,\bw}^{0}}|R_e(f)|&\le C\int_0^{\operatorname{diam}(\mathcal F_{T,\bw}^{0},d_{n_e})}
\sqrt{\log N(\delta,\mathcal F_{T,\bw}^{0},d_{n_e})}\,d\delta.
\end{aligned}
\end{equation*}
By \eqref{eq:env-rademacher-metric},
\begin{equation*}
N\left(\delta,\mathcal F_{T,\bw}^{0},d_{n_e}\right)=N\left(\sqrt{n_e}\delta,\mathcal F_{T,\bw}^{0},L_2(P_{n_e}^{(e)})\right).
\end{equation*}
Making the change of variables $\epsilon=\sqrt{n_e}\delta$ yields
\begin{align}
\label{eq:env-dudley}
~&\mathbb E_\xi\sup_{f\in\mathcal F_{T,\bw}^{0}}\left|\frac1{n_e}
\sum_{i=1}^{n_e}\xi_i f(\bX_i^{(e)})\right|\nonumber\\[1ex]
\le~&\frac{C}{\sqrt{n_e}}\int_0^{\|F_{\bw}\|_{P_{n_e}^{(e)},2}}\sqrt{\log N\left(\epsilon,\mathcal F_{T,\bw}^{0},L_2(P_{n_e}^{(e)})\right)}\,d\epsilon.
\end{align}
Set $R_{n_e}:=\|F_{\bw}\|_{P_{n_e}^{(e)},2}$, which is finite because
$P_{n_e}^{(e)}$ has finite support and $F_{\bw}$ is finite-valued.
If $R_{n_e}=0$, the envelope vanishes at every observation, so the
Rademacher process is identically zero. Otherwise, in
\eqref{eq:env-dudley}, make the change of variables
\[
\epsilon=zR_{n_e}, \qquad z\in[0,1].
\]
Using \eqref{eq:env-entropy} with $Q=P_{n_e}^{(e)}$, we obtain
\begin{align*}
&\int_0^{R_{n_e}}\sqrt{\log N\left(\epsilon,\mathcal F_{T,\bw}^{0},L_2(P_{n_e}^{(e)})\right)}\,d\epsilon\\
=&R_{n_e}\int_0^1\sqrt{\log N\left(zR_{n_e},\mathcal F_{T,\bw}^{0},L_2(P_{n_e}^{(e)})\right)}\,dz\\
\le& R_{n_e}\int_0^1\sqrt{\log 2+v_0|T|\log\left(\frac Az\right)}\,dz.
\end{align*}
Because $\bw$ is a unit vector supported on $T$, the set $T$ is
nonempty. Hence $|T|\ge1$, and
\begin{equation*}
\int_0^1\sqrt{\log 2+v_0|T|\log\left(\frac Az\right)}\,dz
\le C\sqrt{|T|}\int_0^1\sqrt{\log\left(\frac Az\right)}\,dz\le C\sqrt{|T|},
\end{equation*}
where the last integral is finite and depends only on $A$ and
$v_0$. Therefore, \eqref{eq:env-dudley} implies
\begin{equation}\label{eq:env-dudley-final}
\mathbb E_\xi \sup_{f\in\mathcal F_{T,\bw}^{0}}|R_e(f)|
\le C \sqrt{\frac{|T|}{n_e}} \|F_{\bw}\|_{P_{n_e}^{(e)},2}.
\end{equation}
By Jensen's inequality,
\begin{align}
\mathbb E\|F_{\bw}\|_{P_{n_e}^{(e)},2}
&=\mathbb E \sqrt{\frac1{n_e}\sum_{i=1}^{n_e}F_{\bw}(\bX_i^{(e)})^2}  \le \sqrt{\frac1{n_e}\sum_{i=1}^{n_e}\mathbb EF_{\bw}(\bX_i^{(e)})^2 }\nonumber\\
&=\sqrt{\mathbb EF_{\bw}(\bX^{(e)})^2 } =L_\psi\sqrt{\mathbb E \langle\bw,\bX^{(e)}\rangle^4 }.\label{eq:env-envelope-l2}
\end{align}

Because
\begin{equation*}
\sqrt{\mathbb E \langle\bw,\bX^{(e)}\rangle^4 } \le C\left\|\langle\bw,\bX^{(e)}\rangle\right\|_{\psi_2}^2 \le C\kappa_U\sigma_x^2,
\end{equation*}
we have
\begin{equation}\label{eq:env-envelope-l2-final}
\mathbb E \|F_{\bw}\|_{P_{n_e}^{(e)},2} \le \Theta(C,1,1,2,0)
\end{equation}

Combining \eqref{eq:env-sym}, \eqref{eq:env-dudley-final}, and \eqref{eq:env-envelope-l2-final}, we obtain
\begin{equation}\label{eq:env-mean}
\mathbb E \sup_{f\in\mathcal F_{T,\bw}}\left|\bigl(P_{n_e}^{(e)}-P^{(e)}\bigr)f\right| \le \Theta(C,1,1,2,0)\sqrt{\frac{|T|}{n_e}}.
\end{equation}

Define the unnormalized empirical-process supremum
\begin{equation*}
Z_e:=\sup_{f\in\mathcal F_{T,\bw}}\left|\sum_{i=1}^{n_e}\left\{
f(\bX_i^{(e)})-P^{(e)}f\right\}\right|.
\end{equation*}
Since
\begin{equation*}
\frac{Z_e}{n_e}=\sup_{f\in\mathcal F_{T,\bw}}\left|\bigl(P_{n_e}^{(e)}-P^{(e)}\bigr)f\right|,
\end{equation*}
inequality \eqref{eq:env-mean} implies
\begin{equation}\label{eq:env-Z-mean}
\mathbb EZ_e \le \Theta(C,1,1,2,0) \sqrt{n_e|T|}.
\end{equation}

If the $i$th observation is replaced by an independent copy
$\bX_i^{(e)\prime}$, then
\begin{equation}\label{eq:env-coordinate-difference}
\begin{aligned}
&\left|Z_e(\bX_1^{(e)},\ldots,\bX_i^{(e)},\ldots,\bX_{n_e}^{(e)})-Z_e(\bX_1^{(e)},\ldots,\bX_i^{(e)\prime},\ldots,\bX_{n_e}^{(e)})\right|\\
\le~&\sup_{f\in\mathcal F_{T,\bw}}\left|f(\bX_i^{(e)})-f(\bX_i^{(e)\prime})\right|
\le F_{\bw}(\bX_i^{(e)})+F_{\bw}(\bX_i^{(e)\prime}).
\end{aligned}
\end{equation}
Moreover, by \eqref{eq:env-envelope},
\begin{equation*}
\left\|F_{\bw}(\bX_i^{(e)})\right\|_{\psi_1}\le\Theta(C,1,1,2,0).
\end{equation*}
Therefore, Lemma~\ref{lem:subexp-coordinate-concentration} gives,
for every $u>0$,
\begin{equation}\label{eq:env-Z-concentration}
\mathbb P\left(|Z_e-\mathbb EZ_e|\le\Theta(C,1,1,2,0)\bigl(\sqrt{n_eu}+u\bigr)\right)\ge 1-2\exp(-u).
\end{equation}

Combining \eqref{eq:env-Z-mean} and
\eqref{eq:env-Z-concentration}, with probability at least
$1-2\exp(-u)$,
\begin{align*}
&\sup_{f\in\mathcal F_{T,\bw}}\left|\bigl(P_{n_e}^{(e)}-P^{(e)}\bigr)f\right|
=\frac{Z_e}{n_e}\\
 &\le\Theta(C,1,1,2,0)\left(\sqrt{\frac{|T|}{n_e}}+\sqrt{\frac{u}{n_e}}+\frac{u}{n_e}\right)\\
&\le\Theta(C,1,1,2,0)\Gamma(T,u).
\end{align*}
This proves the result.
\end{proof}

\begin{lemma}\label{lem:uniform-hessian}
Under Assumptions~\ref{ass:data}, \ref{ass:subg_cov}, \ref{ass:smooth_phi}, and \ref{ass:sparse-vc}, for each $e\in[E]$, define
\begin{equation}\label{eq:He-def}
    \mathcal H_e:=\sup_{\substack{S\subseteq[p],\,|S|\le s\\T=S\cup S^*}}\sup_{\Gamma(\btheta)\subseteq T}\left\|\left[G^{(e)}(\btheta)-H^{(e)}(\btheta)\right]_{TT}\right\|_{\mathrm{op}}.
\end{equation}

Then there exists a constant $C>0$, depending only on the constants in Assumptions~\ref{ass:subg_cov} and
\ref{ass:sparse-vc}, such that the following statements hold.

For every fixed $e\in[E]$ and every $v>0$,
\begin{equation}\label{eq:He-fixed-environment}
\mathbb P\left(\mathcal H_e\le\Theta(C,1,1,2,0)\,W^{(e)}(v)
\right)\ge 1-\exp(-v).
\end{equation}
For any $t>0$,
\begin{equation}\label{eq:sum-He-bound}
\mathbb P\left(\frac1E\sum_{e=1}^E\mathcal H_e\le\Theta(C,1,1,2,0)\,W_E(t)\right)\ge 1-\exp(-t).
\end{equation}
\end{lemma}

\begin{proof}
For a fixed environment $e$, a fixed set $T$, and a fixed
$\btheta$ supported on $T$, define the symmetric matrix
\begin{equation*}
    M^{(e)}(\btheta):=G^{(e)}(\btheta)-H^{(e)}(\btheta).
\end{equation*}
By Lemma~\ref{lem:covering} with $\varepsilon=1/4$, there exists a $1/4$-net $\left\{\bw_k^{(T)}\right\}_{k=1}^{M_T} \subseteq \mathbb U(T)$, where
\begin{equation}\label{eq:hessian-net-cardinality}
M_T:=N\left(\frac14,\mathbb U(T),\|\cdot\|\right)
\le\left(1+\frac{2}{1/4}\right)^{|T|}=9^{|T|}.
\end{equation}
By the symmetric-matrix bound in Lemma~\ref{lem:covering},
\begin{equation}\label{eq:hessian-net-reduction}
\begin{aligned}
\left\|M^{(e)}_{TT}(\btheta)\right\|_{\mathrm{op}}&=\sup_{\bw\in\mathbb U(T)}\left|\left\langle\bw,M^{(e)}(\btheta)\bw\right\rangle\right|\\[1ex]
&\le2\sup_{k\in[M_T]}\left|\left\langle\bw_k^{(T)},M^{(e)}(\btheta)\bw_k^{(T)}\right\rangle\right|.
\end{aligned}
\end{equation}
Taking the supremum over $\btheta$ satisfying $\Gamma(\btheta)\subseteq T$, we obtain
\begin{equation}\label{eq:hessian-process-reduction}
\begin{aligned}
\sup_{\Gamma(\btheta)\subseteq T}\left\|M^{(e)}_{TT}(\btheta)\right\|_{\mathrm{op}} &\le 2\sup_{k\in[M_T]}\sup_{\Gamma(\btheta)\subseteq T}\left|\left\langle\bw_k^{(T)},M^{(e)}(\btheta)\bw_k^{(T)}\right\rangle\right|\\[1ex]
&=2\sup_{k\in[M_T]}\sup_{\Gamma(\btheta)\subseteq T}\left|\bigl(P_{n_e}^{(e)}-P^{(e)}\bigr)f_{\btheta,\bw_k^{(T)}}\right|,
\end{aligned}
\end{equation}
where $f_{\btheta,\bw_k^{(T)}}(\bx):=\psi'\bigl(\langle\btheta,\bx\rangle\bigr) \langle\bw_k^{(T)},\bx \rangle^2$.
The number of possible support--net pairs is bounded by
\begin{equation*}
M_s:=\sum_{S\subseteq[p],|S|\le s}M_{S\cup S^*} \le 9^{s+s^*} \sum_{k=0}^s\binom pk \le 9^{s+s^*} \left(\frac{ep}{s}\right)^s.
\end{equation*}

Let $C_H>0$ denote the constant appearing in Lemma~\ref{lem:fixed-environment-vc-hessian}. For every fixed triple $(e,T,k)$ with $k\in[M_T]$ and every $u>0$,
\begin{equation*}
\mathbb P\left(\sup_{\Gamma(\btheta)\subseteq T}
\left|\bigl(P_{n_e}^{(e)}-P^{(e)}\bigr)f_{\btheta,\bw_k^{(T)}}\right|
\le \Theta(C_H,1,1,2,0) \Gamma(T,u)\right)\ge 1- 2{\rm exp}(-u).
\end{equation*}

Set $u = v + \log(2M_s) \le 4V(v)$. Since $|T|\le s+s^*$,  $|T|+u
\le 5V(v)$, yielding  $\Gamma(T,u)\le\sqrt{5V(v)/n_e}+5V(v)/n_e\le5W^{(e)}(v)$. Denoting $D'(v):=({s + s^* + \log(2 M_s e^{v})})/{n_e}$, applying the union bound over all support--net pairs,   and using \eqref{eq:hessian-process-reduction},  we obtain
    \begin{align*}
        &\mathbb P\left(\mathcal H_e
        \le \Theta(10C_H,1,1,2,0) W^{(e)}(v) \right)\\
        \ge~ &\mathbb P\left(\mathcal H_e
        \le \Theta(2C_H,1,1,2,0) \left(\sqrt{D'(v)}+D'(v)\right)\right) \\
        \ge~ & 1 - 2 M_s {\rm exp}(-\log(2 M_s e^{v})) = 1- {\rm exp}(-v).
    \end{align*}
Now set $v =\vartheta(t)= \log(Ee^t)$. For fixed $e \in [E]$, define the event 
\begin{equation}
    \mathcal C^{(e)}(v):= \left\{ \mathcal H_e \le \Theta(10C_H,1,1,2,0) W^{(e)}(v)\right\}.
\end{equation}
Under the event
$\bigcap_{e=1}^E\mathcal C^{(e)}(\vartheta(t))$,
\[
\frac1E\sum_{e=1}^E\mathcal H_e \le \Theta(10C_H,1,1,2,0)W_E(t).
\]
Therefore, the above facts enable
    \begin{align*}
    &\mathbb P\left(\frac1E\sum_{e=1}^E\mathcal H_e \le \Theta(10C_H,1,1,2,0) W_E(t)\right) \\
    \ge~& \mathbb P\left(\bigcap_{e=1}^{E} \mathcal C^{(e)}(\vartheta(t))\right)  \ge 1 - E {\rm exp}(-\vartheta(t)) 
    \ge  1- {\rm exp}(-t). 
    \end{align*}
Let $C = 10C_H$. This completes the proof.
\end{proof}

\begin{lemma}\label{lem:two_sided_R}
Suppose Assumptions~\ref{ass:data}--\ref{ass:smooth_phi}
and~\ref{ass:sparse-vc} hold. For each $t>0$, define the event
\begin{equation}\label{eq:A1t}
\begin{aligned}
\mathcal{A}_{1,t} = \Big\{ \forall \bbeta \in \mathbb{S}, ~
 |\triangle R(\bbeta,\bbeta^*)| \leq   
&~\Theta(C_R,1,1,2,0)   W_E(t) \|\bDelta\|^2 \\
+&~\Theta(C_R,0,1/2,1,1)  W(t) \|\bDelta\| \Big\},
\end{aligned}
\end{equation}
with some universal constant $C_R>0$, where $ \triangle R(\bbeta,\bbeta^*)$ is defined by 
\begin{equation}\label{def-T-R-beta}
\begin{aligned}
\triangle R(\bbeta,\bbeta^*):= R(\bbeta) - R(\bbeta^*) - \left( \widehat{R}(\bbeta) - \widehat{R}(\bbeta^*) \right). 
\end{aligned}
\end{equation}
Then for any $t > 0$,
\begin{equation*}
    \mathbb{P}\left[ \mathcal{A}_{1,t} \right] \geq 1 - 2 {\rm exp}(-t).
\end{equation*}
\end{lemma}

\begin{proof} By \eqref{def-pooled-population-risk} and the second-order Taylor formula with integral remainder,
    \begin{align}\label{eq:TR}
    \triangle R(\bbeta,\bbeta^*)
    = ~&\frac{1}{E } \sum_{e=1}^{E}  \left( L^{(e)}(\bbeta) - L^{(e)}(\bbeta^*) - \left( \widehat{L}^{(e)}(\bbeta) - \widehat{L}^{(e)}(\bbeta^*) \right) \right) \nonumber\\[1ex]
    = ~&\frac{1}{E } \sum_{e=1}^{E}   
        \Big\langle \bDelta, \nabla L^{(e)}(\bbeta^*) - \nabla \widehat{L}^{(e)}(\bbeta^*) \Big \rangle \nonumber\\[1ex]
    + ~& \frac{1}{E } \sum_{e=1}^{E} \left\langle \bDelta,  \int_0^1 (1-r) \Big(\bH^{(e)}(\bbeta^*+r\bDelta)- {\bG}^{(e)}(\bbeta^*+r\bDelta)\Big)    \bDelta \right\rangle \nonumber\\[1ex]
    = ~&\left\langle \bDelta, \bA(\bbeta) \bDelta \right\rangle + \left\langle \bDelta, \bb \right\rangle,
    \end{align}
 where $\bH^{(e)}(\bbeta)$ and $ {\bG}^{(e)}(\bbeta)$ are defined as in \eqref{def-4-H}, and $\bA(\bbeta)$ and $\bb$ are defined by
    \begin{align*}
  \bA(\bbeta) :=~&\frac{1}{E} \sum_{e=1}^{E} \int_0^1 (1-r) \Big(\bH^{(e)}(\bbeta^*+r\bDelta)-{\bG}^{(e)}(\bbeta^*+r\bDelta)\Big)dr,\\
   \bb  := ~&\frac{1}{E } \sum_{e=1}^{E} \left(\nabla L^{(e)}(\bbeta^*) - \nabla \widehat{L}^{(e)}(\bbeta^*) \right)=\frac{1}{E } \sum_{e=1}^{E} \left( \dfrac{1}{n_e} \sum_{i=1}^{n_e} \varepsilon_i^{(e)}\bX_i^{(e)} - \bbE[\varepsilon^{(e)}\bX^{(e)}] \right).
    \end{align*}
    Here the second equation in deriving $\bb$  is from \eqref{cal-gradients}.

If $\bbeta = \bbeta^*$, then $\triangle R(\bbeta, \bbeta^*) = 0$, and the event \eqref{eq:A1t} holds trivially. In the following, we assume $\bbeta \neq \bbeta^*$, and define
\begin{equation*}
    T:=\Gamma(\bbeta)\cup S^*,
    \qquad
    \bw_{\bbeta}:=\frac{\bDelta}{\|\bDelta\|},
    \qquad
    \btheta_{\bbeta,r}:=\bbeta^*+r\bDelta.
\end{equation*}
Then $|T|\le s+s^*$, $\bw_{\bbeta}\in\mathbb U(T)$, and
$\Gamma(\btheta_{\bbeta,r})\subseteq T$ for every $r\in[0,1]$.

\underline{\color{blue} Upper bound for $\left\langle \bDelta, \bA(\bbeta) \bDelta \right\rangle$.} Since $\bDelta$ is $(s+s^*)$-sparse, it has
    \begin{align}\label{eq:TR1-expansion}
~&    \sup_{\bbeta\in\mathbb S, \bbeta \neq \bbeta^*} \frac{|\langle\bDelta,A(\bbeta)\bDelta\rangle|}{\|\bDelta\|^2}\nonumber\\  =~&\sup_{\bbeta\in\mathbb S, \bbeta \neq \bbeta^*} |\langle\bw_{\bbeta},A(\bbeta)\bw_{\bbeta}\rangle|\nonumber\\ 
    \le ~&\sup_{\bbeta\in\mathbb S, \bbeta \neq \bbeta^*} \frac1E\sum_{e=1}^E\int_0^1(1-r) \left|\left\langle \bw_{\bbeta}, \bigl[
    \bH^{(e)}(\btheta_{\bbeta,r}) -\bG^{(e)}(\btheta_{\bbeta,r})\bigr] \bw_{\bbeta} \right\rangle \right|dr\nonumber\\ 
    \le ~&\frac1E\sum_{e=1}^E\int_0^1(1-r)\mathcal H_e\,dr =\frac1{2E}\sum_{e=1}^E\mathcal H_e.
    \end{align}
where $\mathcal H_e$ is the single-environment uniform Hessian-deviation bound defined by \eqref{eq:He-def}.

By Lemma~\ref{lem:uniform-hessian}, combining \eqref{eq:sum-He-bound} and \eqref{eq:TR1-expansion}, there is $C_1>0$ such that for any $t>0$,
    \begin{align}\label{eq:TR1-bound}
    &\mathbb P\left(\forall\,\bbeta\in\mathbb S,\ \left| \left\langle \bDelta,A(\bbeta)\bDelta \right\rangle \right|
    \le \Theta(C_1/2,1,1,2,0) W_E(t)\|\bDelta\|^2\right)\nonumber\\[2ex]
    =~& \mathbb P\left(\sup_{\bbeta\in\mathbb S, \bbeta \neq \bbeta^*} \frac{\left|\left\langle \bDelta,A(\bbeta)\bDelta\right\rangle \right|}{\|\bDelta\|^2}
    \le \Theta(C_1/2,1,1,2,0)W_E(t) \right)\nonumber\\ 
    \ge~& \mathbb P\left(\frac1{2E}\sum_{e=1}^E\mathcal H_e \le \Theta\left(C_1/2,1,1,2,0\right)W_E(t) \right) \nonumber\\[1ex]
    \ge~& 1-\exp(-t),
    \end{align}

\underline{\color{blue} Upper bound for $\left\langle \bDelta, \bb\right\rangle$.}
Since $\bDelta$ is $(s+s^*)$-sparse, it has 
\begin{equation}\label{eq:TR2-expansion}
 \sup_{\bbeta\in\mathbb S, \bbeta \neq \bbeta^*} \frac{|\langle \bDelta, \bb \rangle|}{\|\bDelta\|}  \leq  \sup_{|S| \le s, \bw \in \mathbb{U}(T)} |\langle \bw, \bb \rangle| \leq 2 \sup_{|S| \le s, k \in [M_T]} |\langle \bw_k^{(T)}, \bb \rangle|. 
\end{equation}
where by Lemma~\ref{lem:covering} $\{\bw_k^{(T)}\}_{k=1}^{M_T}$ be the $1/4$-covering of $\mathbb{U}(T)$ and $M_T \leq 9^{|T|}$.
Additionally,
\begin{equation*}
\langle \bw_k^{(T)}, \bb \rangle = \frac{1}{E } \sum_{e=1}^{E} \frac{1}{n_{e}} \sum_{i=1}^{n_{e}}  \Big(Z_{i}^{(e)}(k, S) - \bbE[Z_{i}^{(e)}(k, S)] \Big),
\end{equation*}
where ${Z_{i}^{(e)}(k, S): = \varepsilon_i^{(e)} \langle\bw_k^{(T)}, \bX_i^{(e)}\rangle}$. By Assumptions~\ref{ass:subg_cov} and \ref{ass:subg_noise}, ${\|\langle\bw_k^{(T)},\bX_i^{(e)}\rangle\|_{\psi_2}\le c_2\sigma_x\sqrt{\kappa_U}}$ and ${\|\varepsilon_i^{(e)}\|_{\psi_2} \le c_1\sigma_\varepsilon}$.
Lemma~\ref{lem:subgau-exp} gives
\begin{equation*}
\left\|Z_i^{(e)}(k,S)\right\|_{\psi_1} \le C_Z\sigma_\varepsilon\sigma_x\sqrt{\kappa_U}.
\end{equation*}
% Since $\varepsilon_i^{(e)}$ is zero-mean sub-Gaussian random variable with parameter $\sigma_\varepsilon$ and $\langle\bw_k^{(T)}, \bX_i^{(e)}\rangle$ is zero-mean sub-Gaussian random variable with parameter $  \sigma_x\sqrt{\kappa_U}$, Lemma~\ref{lem:subgau-exp}, $Z_{i}^{(e)}(k, S)$ is sub-exponential with parameter $(\Theta(c_3,0,1/2,1,1), \Theta(c_4,0,1/2,1,1) )$ where $c_3,c_4 > 0$.
By Lemma~\ref{lem:subexp-concentration}, there
exists a universal constant $C_2>0$ such that for any $u>0$ and fixed $k$ and $S$, 
\begin{equation*}
\mathbb{P}\Big( |\langle \bw_k^{(T)}, \bb\rangle| \le D_2(u) \Big) \ge 1-2{\rm exp}(-u),
\end{equation*}
where $D_2(u)$ is given by
\begin{equation*}
D_2(u):= \Theta(C_2,0,1/2,1,1)    \left( \sqrt{\frac{u}{E{N_1}}} + \frac{u}{E{N_0}} \right).
\end{equation*}
Direct verification yields
\begin{align*}
M_1 = \sum_{|S| \le s} M_T 
&\leq \sum_{|S| \le s} 9^{|T|}
\leq \sum_{i=0}^s 9^{i + s^*} \binom{p}{i} \\
&\leq 9^{s^*}  \left( \frac{9p}{s} \right)^s \sum_{i=0}^s \left( \frac{s}{p} \right)^i \binom{p}{i}
\leq 9^{s^*}  \left( \frac{9p}{s} \right)^s \sum_{i=0}^p \left( \frac{s}{p} \right)^i \binom{p}{i} \\[1ex]
&\leq 9^{s^*} \left( \frac{9p}{s} \right)^s \left( 1 + \frac{s}{p} \right)^p
\leq 9^{s^*} \left( \frac{9 e p}{s} \right)^s.
\end{align*}
Taking
\begin{equation*}
\begin{aligned}
u =  \log(2M_1e^t)  \le 4\left( t + s^* + s \log\left( \frac{ e p}{s}\right) \right) = 4V(t)
\end{aligned}
\end{equation*} 
and applying the union bound yields
\begin{align}\label{eq:TR2-concentration}
&\mathbb{P}\Bigg( \sup_{|S| \le s, k \in [M_T]} |\langle \bw_k^{(T)}, \bb\rangle| \le D_2(4V(t)) \Bigg) \nonumber\\ 
\ge ~&\mathbb{P}\Bigg( \sup_{|S| \le s, k \in [M_T]} |\langle \bw_k^{(T)}, \bb\rangle| \le D_2(\log(2M_1e^t)) \Bigg) \nonumber\\[1ex]
\ge~&1-2M_1 {\rm exp}(-\log(2M_1e^t))\nonumber\\[1ex]
= ~& 1-{\rm exp}(-t).
\end{align}
We note that
\begin{equation*}
\begin{aligned}
D_2(4V(t)) \leq  \Theta(4C_2,0,1/2,1,1)  W(t)=:U_2(t).
\end{aligned}
\end{equation*} 
Combining \eqref{eq:TR2-expansion} and \eqref{eq:TR2-concentration}, we obtain
    \begin{align}\label{eq:TR2-bound}
        &\mathbb{P}\Big(\forall \bbeta \in \mathbb{S}, |\langle \bDelta, \bb \rangle|  \le 2U_2(t) \|\bDelta\| \Big)\nonumber \\[1ex]
        =~& \mathbb{P}\left( \sup_{\bbeta\in\mathbb S, \bbeta \neq \bbeta^*} \frac{|\langle \bDelta, \bb \rangle|}{\|\bDelta\|}  \le 2U_2(t)  \right)  \nonumber\\
        \geq~& \mathbb{P}\left( \sup_{|S| \le s, k \in [M_T]} |\langle \bw_k^{(T)}, \bb\rangle| \le U_2(t) \right)\nonumber \\
        \geq~& 1-{\rm exp}(-t).
    \end{align}
Finally, combining \eqref{eq:TR}, \eqref{eq:TR1-bound}, and
\eqref{eq:TR2-bound}, setting $C_R:=\max\{C_1/2,8C_2\}$, and applying the union bound to the two resulting events, we obtain
$\mathbb P(\mathcal A_{1,t})\ge 1-2\exp(-t)$.
\end{proof}

\begin{lemma} \label{lem:one_sided_J}
Suppose Assumptions~\ref{ass:data}, \ref{ass:subg_cov},
\ref{ass:smooth_phi}, \ref{ass:subg_noise}, and \ref{ass:sparse-vc} hold.
For each $t>0$, define the event
\begin{equation}\label{eq:A2t}
\begin{aligned}
\mathcal{A}_{2,t} = \Bigg\{ \forall \bbeta \in \mathbb{S}, \  \triangle J(\bbeta,\bbeta^*) & \leq  \Theta(C_J,0,1/2,1,1 ) \mu_S\sqrt{\frac{V(t)}{E{N_0}}}  + \Theta(C_J,0,1,1,2)  \frac{V(t)}{E{N_0}}   \\[1ex]
& +  \Theta(C_J,1,3/2,1,1 )  
\overline{W}_E(t) \|\bDelta\| +  \Theta(C_J,2,2,2,0 ) W_E(t)\|\bDelta\|^2 \\[2ex] 
& + \Theta(C_J,0,1,2,2)  
\frac{ |S^*\setminus S| \log(2s^*E e^t )}{{N_1}}  \Bigg\},
\end{aligned}
\end{equation}
for a universal constant $C_J>0$, where $ \triangle J(\bbeta,\bbeta^*)$ is defined by 
\begin{equation}\label{def-T-J-beta}
\begin{aligned}
\triangle J(\bbeta,\bbeta^*):= J(\bbeta) - J(\bbeta^*) - \left( \widehat{J}(\bbeta) - \widehat{J}(\bbeta^*) \right). 
\end{aligned}
\end{equation}
 Then for any $t \in (0, {N_0}- \log(E)- s^*]$, 
\begin{equation*}
\mathbb{P}[\mathcal{A}_{2,t}] \geq 1 - 7 {\rm exp}({-t}).
\end{equation*} 
\end{lemma}

\begin{proof} By \eqref{def-pooled-population-risk} and \eqref{cal-gradients}, one can check that
\begin{equation}\label{def-R-J-*}
\begin{aligned} 
 J(\bbeta^*) & =  \frac{1}{{E}}\sum_{e=1}^E   \left\|  \mathbbm{1}\{\bbeta^*  \neq {\bf 0}\} \odot \nabla  L^{(e)}(\bbeta^* )\right\|^2 \\ 
 & =  \frac{1}{{E}}\sum_{e=1}^E   \left\|  \mathbbm{1}\{\bbeta^*  \neq {\bf 0}\} \odot \bbE[\varepsilon^{(e)}\bX^{(e)} ]\right\|^2 \\ 
 & =  \frac{1}{{E}}\sum_{e=1}^E      
 \left\|\bbE[\varepsilon^{(e)}\bX^{(e)}_{S^*}]\right\|^2   = 0,
\end{aligned}\end{equation}
where the last equation is from \eqref{Model:ELGLM}.  Now we denote
\begin{equation}\label{def-T-I-K-M}
T := S \cup S^*,\qquad I:= S \cap S^*,\qquad  K:= S^* \setminus S.
\end{equation} 
A direct expansion gives
\begin{align*}  
&~\left\| \nabla_S L^{(e)}(\bbeta) \right\|^2
-  
\left\| \nabla_S \widehat{L}^{(e)}(\bbeta) \right\|^2 \\[1ex]
=&~\left\| \nabla_S L^{(e)}(\bbeta) \right\|^2
- \left\|
\nabla_S \widehat{L}^{(e)}(\bbeta)
- \nabla_S L^{(e)}(\bbeta)
+ \nabla_S L^{(e)}(\bbeta)
\right\|^2\\[1ex]
= &~ 2\Delta_S^{(e)}
- \left\|
\nabla_{S} \widehat{L}^{(e)}(\bbeta)
- \nabla_{S} L^{(e)}(\bbeta)
\right\|^2,
\end{align*}
where 
$$\Delta_S^{(e)}:=\left\langle \nabla_S L^{(e)}(\bbeta), 
\nabla_S L^{(e)}(\bbeta) -\nabla_S \widehat{L}^{(e)}(\bbeta)
\right\rangle.$$
The above facts, \eqref{def-T-J-beta}, \eqref{def-R-J-*} and \eqref{def-pooled-population-risk} lead to 
\begin{align}\label{upp-bd-J-beta-beta*}
\triangle J(\bbeta,\bbeta^*)
&=   J(\bbeta) - \left(\widehat{J}(\bbeta) - \widehat{J}(\bbeta^*)\right)\nonumber\\[1ex]
&= \frac{1}{E } \sum_{e=1}^{E} \left[
\left\| \nabla_S L^{(e)}(\bbeta) \right\|^2
- 
\left\| \nabla_S \widehat{L}^{(e)}(\bbeta) \right\|^2
+ \left\| \nabla_{S^*} \widehat{L}^{(e)}(\bbeta^*) \right\|^2
\right]\nonumber\\[1ex]
&=\frac{1}{E } \sum_{e=1}^{E} \biggl[ 2  \Delta_S^{(e)} - \left\|
\nabla_{S} \widehat{L}^{(e)}(\bbeta)
- \nabla_{S} L^{(e)}(\bbeta)
\right\|^2 + \left\| \nabla_{S^*} \widehat{L}^{(e)}(\bbeta^*) \right\|^2 \biggr]\\[1ex]
&\leq\frac{1}{E } \sum_{e=1}^{E} \biggl[ 2  \Delta_S^{(e)} - \left\|
\nabla_{I} \widehat{L}^{(e)}(\bbeta)
- \nabla_{I} L^{(e)}(\bbeta)
\right\|^2 + \left\| \nabla_{S^*} \widehat{L}^{(e)}(\bbeta^*) \right\|^2 \biggr]\nonumber\\[1ex]
&= \frac{1}{E } \sum_{e=1}^{E} \biggl[ 2 \Delta_S^{(e)}   +\Delta_I^{(e)} + \left\| \nabla_{K} \widehat{L}^{(e)}(\bbeta^*) \right\|^2 \biggr],\nonumber
\end{align}
where
$$\Delta_I^{(e)}:=\left\| \nabla_I \widehat{L}^{(e)}(\bbeta^*) \right\|^2  - \left\|
\nabla_I \widehat{L}^{(e)}(\bbeta)
- \nabla_I L^{(e)}(\bbeta)
\right\|^2. $$
Direct verification allows us to derive that
\begin{align}\label{grad-S-beta-hatL}
\nabla_S \widehat{L}^{(e)}(\bbeta)
&=  \dfrac{1}{n_e} \sum_{i=1}^{n_e} \Big[\left(\psi(\langle\bbeta, \bX_i^{(e)}\rangle) - Y_i^{(e)}  \right)\bX_{i,S}^{(e)}\Big]\nonumber\\ 
&  =  \dfrac{1}{n_e} \sum_{i=1}^{n_e} \Big[\left(\psi(\langle\bbeta, \bX_i^{(e)}\rangle)-\psi(\langle\bbeta^*, \bX_i^{(e)}\rangle)+\psi(\langle\bbeta^*, \bX_i^{(e)}\rangle) - Y_i^{(e)}  \right)\bX_{i,S}^{(e)}\Big]\nonumber\\ 
&= \dfrac{1}{n_e} \sum_{i=1}^{n_e} \Big[\left(\psi(\langle\bbeta, \bX_i^{(e)}\rangle)-\psi(\langle\bbeta^*, \bX_i^{(e)}\rangle)  \right)\bX_{i,S}^{(e)}\Big] -\dfrac{1}{n_e} \sum_{i=1}^{n_e} \varepsilon_i^{(e)}\bX_{i,S}^{(e)}\\ 
&= \left[\int_0^1  {\bG}_{S,:}^{(e)}(\bbeta^*+r\bDelta) dr \right]\bDelta  -\dfrac{1}{n_e} \sum_{i=1}^{n_e} \varepsilon_i^{(e)}\bX_{i,S}^{(e)}\nonumber\\ 
&= \widehat{\bG}^{(e)}_{S,:}(\bbeta) \bDelta  -\dfrac{1}{n_e} \sum_{i=1}^{n_e} \varepsilon_i^{(e)}\bX_{i,S}^{(e)}, \nonumber
\end{align} 
where the first and third equations are from \eqref{cal-gradients}, the fourth  equation is from \eqref{def-4-H} and the Mean Value Theorem, $\bX_{i,S}^{(e)}:=(\bX_{i}^{(e)})_{S}$, ${\bG}_{S,:}^{(e)}(\bbeta):=({\bG}^{(e)}(\bbeta))_{S,:} $ and $\widehat{\bG}^{(e)}_{S,:}(\bbeta):=(\widehat{\bG}^{(e)}(\bbeta))_{S,:}$ with ${\bG}^{(e)}(\bbeta) $ and $\widehat{\bG}^{(e)}(\bbeta)$ being defined by  \eqref{def-4-H}. Here, definitions of $\bX_S$ and $\bG_{S,:}$ can be found in Table \ref{tab:notation}. Similarly, from  \eqref{cal-gradients}, we obtain
\begin{align}\label{grad-S-beta-L}
\nabla_S L^{(e)}(\bbeta)
&= \bbE\left[ \left( \psi(\langle \bbeta, \bX^{(e)} \rangle) -Y^{(e)}  \right) \bX_S^{(e)} \right] \nonumber\\ 
&= \left[\int_0^1 \bH_{S,:}^{(e)}(\bbeta^*+r\bDelta) dr\right] \bDelta - \bbE\left[ \varepsilon^{(e)} \bX_S^{(e)} \right]  \\ 
&=\widehat{\bH}^{(e)}_{S,:}(\bbeta) \bDelta- \bmu^{(e)}(S) ,\nonumber
\end{align}
where $\widehat{\bH}^{(e)}(\bbeta)$ and $\bmu^{(e)}(S)$ are defined by  \eqref{def-4-H} and \eqref{def-varpi-S}. Now we denote four terms,
\begin{equation}\label{def-T1234}
\begin{aligned}
T_1^{(e)}(\bbeta)&:=  \Big\langle  \bmu^{(e)}(S), ~ \bmu^{(e)}(S) -\dfrac{1}{n_e} \sum_{i=1}^{n_e} \varepsilon_i^{(e)}\bX_{i,S}^{(e)}     \Big\rangle, \\
T_2^{(e)}(\bbeta)&:=   \Big\langle \bmu^{(e)}(S), ~\widehat{\bG}^{(e)}_{S,:}(\bbeta) \bDelta -\widehat{\bH}^{(e)}_{S,:}(\bbeta) \bDelta  \Big\rangle, \\
T_3^{(e)}(\bbeta)&:=    \Big\langle \widehat{\bH}^{(e)}_{S,:}(\bbeta) \bDelta, ~ \dfrac{1}{n_e} \sum_{i=1}^{n_e} \varepsilon_i^{(e)}\bX_{i,S}^{(e)}  -\bmu^{(e)}(S) \Big\rangle,\\
T_4^{(e)}(\bbeta)&:=  \Big\langle \widehat{\bH}^{(e)}_{S,:}(\bbeta) \bDelta,~ \widehat{\bH}^{(e)}_{S,:}(\bbeta) \bDelta -\widehat{\bG}^{(e)}_{S,:}(\bbeta) \bDelta   \Big\rangle,
\end{aligned}
\end{equation}
which expand $\Delta_S^{(e)}$  as follows, 
\begin{equation*}
\begin{aligned}
\Delta_S^{(e)}  &=\Big\langle \widehat{\bH}^{(e)}_{S,:}(\bbeta) \bDelta- \bmu^{(e)}(S),~ 
\widehat{\bH}^{(e)}_{S,:}(\bbeta) \bDelta-\widehat{\bG}^{(e)}_{S,:}(\bbeta) \bDelta + \dfrac{1}{n_e} \sum_{i=1}^{n_e} \varepsilon_i^{(e)}\bX_{i,S}^{(e)}- \bmu^{(e)}(S) \Big\rangle\\
&=T_1^{(e)}(\bbeta) + T_2^{(e)}(\bbeta) + T_3^{(e)}(\bbeta) + T_4^{(e)}(\bbeta).
\end{aligned}
\end{equation*}
It follows from \eqref{cal-gradients}, \eqref{def-T-I-K-M}, and \eqref{grad-S-beta-hatL} that
\begin{align*}
\nabla_I \widehat{L}^{(e)}(\bbeta^*)-\nabla_I \widehat{L}^{(e)}(\bbeta)
=~&- \dfrac{1}{n_e} \sum_{i=1}^{n_e} \varepsilon_i^{(e)}\bX_{i,I}^{(e)}-\widehat{\bG}^{(e)}_{I,:}(\bbeta) \bDelta   + \dfrac{1}{n_e} \sum_{i=1}^{n_e} \varepsilon_i^{(e)}\bX_{i,I}^{(e)}\\[1ex]
 =~ &-\widehat{\bG}^{(e)}_{I,:}(\bbeta) \bDelta,
\end{align*}
and 
\begin{equation*} 
\begin{aligned}
~&\nabla_I \widehat{L}^{(e)}(\bbeta^*)+\nabla_I \widehat{L}^{(e)}(\bbeta)\\[1ex]
=~ & - \dfrac{1}{n_e} \sum_{i=1}^{n_e} \varepsilon_i^{(e)}\bX_{i,I}^{(e)}+\widehat{\bG}^{(e)}_{I,:}(\bbeta) \bDelta -\dfrac{1}{n_e} \sum_{i=1}^{n_e} \varepsilon_i^{(e)}\bX_{i,I}^{(e)}  \\
 =~ &- \dfrac{2}{n_e} \sum_{i=1}^{n_e} \varepsilon_i^{(e)}\bX_{i,I}^{(e)}+\widehat{\bG}^{(e)}_{I,:}(\bbeta) \bDelta   .
\end{aligned}
\end{equation*}
Moreover, since $I= S \cap S^*$ and $\bbE[\varepsilon^{(e)}\bX^{(e)}_{S^*}]=0$, equation \eqref{grad-S-beta-L} indicates
\begin{equation} 
\nabla_I {L}^{(e)}(\bbeta) = \widehat{\bH}^{(e)}_{I,:}(\bbeta) \bDelta- \bbE\left[ \varepsilon^{(e)} \bX_I^{(e)} \right] = \widehat{\bH}^{(e)}_{I,:}(\bbeta) \bDelta.
\end{equation}
Using these facts, for $\Delta_I^{(e)}$, we have
\begin{align*} 
 \Delta_I^{(e)}=~& \Big\langle  \nabla_I \widehat{L}^{(e)}(\bbeta^*) - \nabla_I \widehat{L}^{(e)}(\bbeta) + \nabla_I L^{(e)}(\bbeta),~
\nabla_I \widehat{L}^{(e)}(\bbeta^*) + \nabla_I \widehat{L}^{(e)}(\bbeta) - \nabla_I L^{(e)}(\bbeta) \Big\rangle  \nonumber\\[1ex]
=~& \Big\langle \widehat{\bH}^{(e)}_{I,:}(\bbeta) \bDelta- \widehat{\bG}^{(e)}_{I,:}(\bbeta) \bDelta,~
\widehat{\bG}^{(e)}_{I,:}(\bbeta) \bDelta  -\dfrac{2}{n_e} \sum_{i=1}^{n_e} \varepsilon_i^{(e)}\bX_{i,I}^{(e)}  - \widehat{\bH}^{(e)}_{I,:}(\bbeta) \bDelta \Big\rangle \\
\leq~& 2 T_5^{(e)}(\bbeta),
\end{align*}
where $T_5^{(e)}(\bbeta)$ is defined by
\begin{align}\label{def-T5-e}
T_5^{(e)}(\bbeta) := \Big\langle \widehat{\bG}^{(e)}_{I,:}(\bbeta) \bDelta-\widehat{\bH}^{(e)}_{I,:}(\bbeta) \bDelta, ~\dfrac{1}{n_e} \sum_{i=1}^{n_e} \varepsilon_i^{(e)}\bX_{i,I}^{(e)} \Big\rangle .
\end{align}
Finally, denote
\begin{equation}\label{def-T6-e}
T_6^{(e)}(\bbeta) := \frac{1}{2} \left\| \nabla_{K} \widehat{L}^{(e)}(\bbeta^*) \right\|^2.
\end{equation}
Recalling \eqref{upp-bd-J-beta-beta*},  these results yield the following upper bound for $\triangle J(\bbeta,\bbeta^*)$, 
\begin{equation}\label{eq:sum-T}
\triangle J(\bbeta,\bbeta^*) \leq \frac{2}{E } \sum_{e=1}^{E} \sum_{i=1}^6  T_i^{(e)}(\bbeta)=\frac{2}{E } \sum_{i=1}^6  \sum_{e=1}^{E}  T_i^{(e)}(\bbeta).
\end{equation}
Let ${\bbeta\in\mathbb S}$. If ${\bbeta = \bbeta^*}$, then ${\triangle J(\bbeta, \bbeta^*) = 0}$, and  \eqref{eq:A2t} holds trivially. In the sequel, we assume $\bbeta \neq \bbeta^*$, and derive an upper bound for each term $|\frac{1}{E } \sum_{e=1}^{E}  T_i^{(e)}(\bbeta)|$ for $i\in[6]$. 
Define
\begin{equation*}
    T:=\Gamma(\bbeta)\cup S^*,
    \qquad
    \bw_{\bbeta}:=\frac{\bDelta}{\|\bDelta\|},
    \qquad
    \btheta_{\bbeta,r}:=\bbeta^*+r\bDelta.
\end{equation*}
Then $|T|\le s+s^*$, $\bw_{\bbeta}\in\mathbb U(T)$, and
$\Gamma(\btheta_{\bbeta,r})\subseteq T$ for every $r\in[0,1]$.

\underline{\color{blue}Upper bound for $F_1(\bbeta):=|\frac{1}{E } \sum_{e=1}^{E}  T_1^{(e)}(\bbeta)|$.}  From \eqref{def-T1234}, we have
\begin{equation}\label{eq:T1-expansion}
\begin{aligned}
   \chi_1(S) := F_1(\bbeta) &= ~\left| \frac{1}{E } \sum_{e=1}^{E} \Big\langle  \bmu^{(e)}(S), ~ \bmu^{(e)}(S) -\dfrac{1}{n_e} \sum_{i=1}^{n_e} \varepsilon_i^{(e)}\bX_{i,S}^{(e)} \Big\rangle \right| \\
    &=:\left| \frac{1}{E } \sum_{e=1}^{E} \frac{1}{n_{e}}\sum_{i=1}^{n_{e}} \left( \bbE[Z_{1,i}^{(e)}(S)] - Z_{1,i}^{(e)}(S)  \right)\right|,
\end{aligned}
\end{equation}
where
\begin{equation*}
Z_{1,i}^{(e)}(S) := \varepsilon_i^{(e)} \langle\bmu^{(e)}(S), \bX_{i,S}^{(e)}\rangle.
\end{equation*}

By Assumptions~\ref{ass:subg_cov} and \ref{ass:subg_noise},
there exist universal constants $c_{11},c_{12}>0$ such that
$ \|\varepsilon_i^{(e)} \|_{\psi_2} \le c_{11}\sigma_\varepsilon$ and $ \| \langle\bmu^{(e)}(S),\bX_{i,S}^{(e)} \rangle \|_{\psi_2}\le c_{12}\sigma_x\sqrt{\kappa_U}\left\|\bmu^{(e)}(S)\right\|$. By Lemma~\ref{lem:subgau-exp}, there exists a universal constant $C_{Z1}>0$ such that
\begin{equation*}
\left\|Z_{1,i}^{(e)}(S)\right\|_{\psi_1} \le C_{Z1}\sigma_\varepsilon\sigma_x\sqrt{\kappa_U} \left\|\bmu^{(e)}(S)\right\|,
\end{equation*}
Therefore, applying Lemma~\ref{lem:subexp-concentration}, there exists a universal constant $C_1>0$ such that, for every fixed $S$ and every $u>0$, with probability at least $1-2\exp(-u)$,
% Since both 
% $\langle \bmu^{(e)}(S), \bX_{i,S}^{(e)} \rangle$ and  $\varepsilon_i^{(e)}$ are the zero-mean sub-Gaussian random variables with parameters $\|\bmu^{(e)}(S)\| \sqrt{\kappa_U} \sigma_x$  and  $\sigma_\varepsilon$, respectively,  Lemma \ref{lem:subgau-exp} states that $Z_{1,i}^{(e)}(S)$ is sub-exponential with parameter $\bigl( \Theta(c_{11},0,1/2,1,1)  \|\bmu^{(e)}(S)\|, \Theta(c_{12},0,1/2,1,1)  \|\bmu^{(e)}(S)\| \bigr)$,  where $c_{11},c_{12} > 0$ and $\|\bmu^{(e)}(S)\|$ is defined by \eqref{def-varpi-S}. By Lemma~\ref{lem:subexp-concentration} and $\|\bmu^{(e)}(S)\|\leq \sigma_\varepsilon \sqrt{\kappa_U}$ by Lemma~\ref{lem:cross_moment_bound}, there exists $C_1 > 0$ such that for every fixed $S$ and $u > 0$, the following inequality holds with probability at least $1-2{\rm exp}(-u)$,
\begin{equation*}
    \begin{aligned}
        \chi_1(S) &\le \Theta(C_1,0,1/2,1,1)  \left( 
        \sqrt{u \sum_{e=1}^{E} \frac{1}{n_{e} E ^2}
        \|\bmu^{(e)}(S)\|^2}
        + u \max_{e \in [E]} \frac{\|\bmu^{(e)}(S)\|}{En_{e} } 
        \right) \\
        &\le \Theta(C_1,0,1/2,1,1) \mu_S \sqrt{\frac{u}{E{N_0}}}
        + \Theta(C_1,0,1,1,2) \frac{u}{E{N_0}} =: D_1(S, u)
    \end{aligned}
\end{equation*}
Let $N_s = \sum_{i=1}^s \binom{p}{i}  \leq  \left(  {ep}/{s} \right)^s$ and specify
\begin{equation*}
    u = t + \log(2N_s) \le 2 \left( t + s \log\left( \frac{ep}{s}\right) \right)  \le 2V(t).
\end{equation*}
Applying the union bound over all $S\subseteq[p]$ with
$|S|\le s$ yields
    \begin{align}\label{eq:T1-prebound}
        &\mathbb P\Big(\forall S\subseteq[p],\ |S|\le s,\
        \chi_1(S)\le D_1(S, 2V(t))\Big) \nonumber\\[0.5ex]
        \ge~&\mathbb P\Big(\forall S\subseteq[p],\ |S|\le s,\
        \chi_1(S)\le D_1(S,\log(2N_s e^t))\Big) \nonumber\\[0.5ex]
        \ge~& 1-2 N_s {\rm exp}\left( -\log(2N_s e^t)\right) \nonumber\\[0.5ex]
         = ~&1-{\rm exp}(-t),
    \end{align}
We note that
\begin{equation*}
    D_1(S, 2V(t)) \leq \Theta(2C_1,0,1/2,1,1)  
    \mu_S \sqrt{\frac{V(t)}{E{N_0}}}
    + \Theta(2C_1,0,1,1,2)  \frac{V(t)}{E{N_0}}=:U_1(S,t)  
\end{equation*}
Combining \eqref{eq:T1-expansion} and \eqref{eq:T1-prebound} and letting $\mathcal{C}_{1}(t) := \left\{
\forall \bbeta \in \mathbb{S},F_1(\bbeta) \le U_1(S,t) \right\}$, we obtain
\begin{equation}\label{eq:C1t}
\mathbb{P}\Big(\mathcal{C}_{1}(t) \Big) \ge \mathbb P\Big(\forall S\subseteq[p],\ |S|\le s,\ \chi_1(S)\le U_1(S,t)\Big) \ge 1-{\rm exp}(-t).
\end{equation}

\underline{\color{blue}Upper bound for $F_2(\bbeta):=|\frac{1}{E } \sum_{e=1}^{E}  T_2^{(e)}(\bbeta)|$.}
For every $\bbeta \in \mathbb{S}$, we have
    \begin{align}\label{eq:T2-expansion}
        F_2(\bbeta)&=\left|\frac{1}{E}\sum_{e=1}^{E}\left\langle\bmu^{(e)}(S),\left(\widehat{\bG}_{S,T}^{(e)}(\bbeta)-\widehat{\bH}_{S,T}^{(e)}(\bbeta)\right) \bDelta_T \right\rangle\right| \nonumber\\ 
        &\leq \frac{1}{E}\sum_{e=1}^{E}\left\|\bmu^{(e)}(S)\right\|\left\|\widehat{\bG}_{S,T}^{(e)}(\bbeta)-\widehat{\bH}_{S,T}^{(e)}(\bbeta)\right\|_{\mathrm{op}}\left\|\bDelta_T\right\| \nonumber\\ 
        &\leq \sigma_\varepsilon\sqrt{\kappa_U} \left\|\bDelta\right\| \frac{1}{E}\sum_{e=1}^{E} \int_0^1\left\|\bG_{T,T}^{(e)}(\btheta_{\bbeta,r})-\bH_{T,T}^{(e)}(\btheta_{\bbeta,r})\right\|_{\mathrm{op}}\,dr\nonumber\\ 
        &\leq \sigma_\varepsilon\sqrt{\kappa_U} \left\|\bDelta\right\| \frac{1}{E}\sum_{e=1}^{E} \mathcal H_e,
    \end{align}
where the last two inequalities  use Lemma \ref{lem:cross_moment_bound}, the definition of $\mathcal H_e$ in \eqref{eq:He-def}, and the following fact
    \begin{align*}
        \left\|\widehat{\bG}_{S,T}^{(e)}(\bbeta)-\widehat{\bH}_{S,T}^{(e)}(\bbeta)\right\|_{\mathrm{op}} 
        &\le \left\|\int_0^1 \bG_{T,T}^{(e)}(\btheta_{\bbeta,r})-\bH_{T,T}^{(e)}(\btheta_{\bbeta,r})\,dr\right\|_{\mathrm{op}}\nonumber\\[1ex]
        &\le \int_0^1 \left\|\bG_{T,T}^{(e)}(\btheta_{\bbeta,r})-\bH_{T,T}^{(e)}(\btheta_{\bbeta,r})\right\|_{\mathrm{op}}\,dr\nonumber\\[1ex]
        & \le  \mathcal H_e \int_0^1 1\,dr \le \mathcal H_e.
    \end{align*}   
By Lemma~\ref{lem:uniform-hessian}, combining \eqref{eq:sum-He-bound} and \eqref{eq:T2-expansion}, defining the event
\begin{equation*}
    \mathcal C_2(t) := \Big\{\forall\,\bbeta\in\mathbb S, F_2(\bbeta)
    \le \Theta(C_2,1,3/2,2,1) W_E(t)\|\bDelta\|\Big\},
\end{equation*}
we can conclude that
\begin{equation}\label{eq:C2t}
    \mathbb P\left(\mathcal C_2(t)\right)
    \ge \mathbb P\left(\frac1{E}\sum_{e=1}^E\mathcal H_e \le \Theta\left(C_2,1,1,2,0\right)W_E(t) \right)
    \ge 1-\exp(-t),
\end{equation}
\underline{\color{blue}Upper bound for $F_3(\bbeta):=|\frac{1}{E } \sum_{e=1}^{E}  T_3^{(e)}(\bbeta)|$.} 
For every $\btheta \in \mathbb{R}^p$, 
    \begin{align*}
    \|\bH^{(e)}(\btheta)\|_{\mathrm{op}} &= \sup_{\|\bw\|=1} |\langle \bw, \bH^{(e)}(\btheta) \bw \rangle| \nonumber\\[1ex]
    &= \sup_{\|\bw\|=1} \bbE [ \psi'(\langle\btheta, \bX^{(e)}\rangle) \langle \bw, \bX^{(e)} \rangle^2 ] \nonumber\\[1ex]
    &\leq L_\psi \kappa_U.
    \end{align*}
Hence, by \eqref{def-4-H},  $\|\widehat{\bH}^{(e)}(\bbeta)\|_{\mathrm{op}} \leq \int_0^1\|\bH^{(e)}(\btheta_{\bbeta,r})\|_{\mathrm{op}}\,dr
\leq L_\psi \kappa_U$ for every $\bbeta \in \mathbb{S}$, thereby  
    \begin{align}\label{eq:T3-expansion}
        F_3(\bbeta) &= \left|\frac{1}{E } \sum_{e=1}^{E} \Big\langle \bb_3^{(e)}(S), ~ \widehat{\bH}^{(e)}_{S,T}(\bbeta) \bDelta_{T}  \Big\rangle\right|\nonumber\\
        &\leq \frac{1}{E } \sum_{e=1}^{E} \|\widehat{\bH}^{(e)}_{S,T}(\bbeta) \bDelta_{T}\| \|\bb_3^{(e)}(S)\| \nonumber\\
        &\leq L_\psi \kappa_U \|\bDelta\| \frac{1}{E } \sum_{e=1}^{E} \|\bb_3^{(e)}(S)\|,
    \end{align}
where $\bb_3^{(e)}(S)$ is defined by
\begin{equation*}
\bb_3^{(e)}(S) := \dfrac{1}{n_e} \sum_{i=1}^{n_e} \varepsilon_i^{(e)}\bX_{i,S}^{(e)}  - \bmu^{(e)}(S).
\end{equation*}
One can check from Lemma~\ref{lem:covering} that
\begin{equation}\label{eq:b3-bound} 
\begin{aligned}
 \frac{1}{2} \sup_{|S| \leq s} \|\bb_3^{(e)}(S)\| &= \frac{1}{2} \sup_{|S| \leq s} \sup_{\|\bw\|=1} |\langle \bw, \bb_3^{(e)}(S) \rangle| \\
& \leq \sup_{|S| \leq s, k \in [M_S]} |\langle \bw_k^{(S)}, \bb_3^{(e)}(S) \rangle| := \chi_3^{(e)},
\end{aligned}\end{equation}
where $\{\bw_k^{(S)}\}_{k=1}^{M_S}$ is the $1/4$-covering of $\mathbb{U}(S)$. In addition, 
for each $(e,S)$ and $k \in [M_S]$,
\begin{equation*}
\langle \bw_k^{(S)}, \bb_3^{(e)}(S) \rangle = \frac{1}{n_{e}} \sum_{i=1}^{n_{e}} \left(Z_{3,ik}^{(e)}(S) - \bbE[Z_{3,ik}^{(e)}(S)]\right),
\end{equation*}
where
\begin{equation*}
Z_{3,ik}^{(e)}(S) := \varepsilon_i^{(e)} \left\langle \bw_k^{(S)}, \bX_{i,S}^{(e)} \right\rangle.
\end{equation*}
% Since both $\varepsilon_i^{(e)}$ and $\langle \bw_k^{(S)}, \bX_{i,S}^{(e)} \rangle$ are zero-mean sub-Gaussian random variables with parameters $\sigma_\varepsilon$ and $\sqrt{\kappa_U} \sigma_x$, respectively,   Lemma~\ref{lem:subgau-exp} states that $Z_{3,ik}^{(e)}(S)$ is sub-exponential with parameter  $\bigl( \Theta(c_{31},0,1/2,1,1), \Theta(c_{32},0,1/2,1,1) \bigr)$, where $c_{31}, c_{32}>0$. By Lemma~\ref{lem:subexp-concentration}, there exists $C_3 > 0$ such that for any $u > 0$ and fixed $k$ and $S$,
By Assumptions~\ref{ass:subg_cov} and \ref{ass:subg_noise},
there exist universal constants $c_{31},c_{32}>0$ such that
$\|\varepsilon_i^{(e)}\|_{\psi_2}\le c_{31}\sigma_\varepsilon$ and $\|
\langle\bw_k^{(S)},\bX_{i,S}^{(e)}\rangle\|_{\psi_2}\le c_{32}\sigma_x\sqrt{\kappa_U}$. By Lemma~\ref{lem:subgau-exp}, there exists a universal constant $C_{Z3}>0$ such that
\begin{equation*}
\left\|Z_{3,ik}^{(e)}(S)\right\|_{\psi_1} \le C_{Z3}\sigma_\varepsilon\sigma_x\sqrt{\kappa_U},
\end{equation*}
Therefore, applying Lemma~\ref{lem:subexp-concentration}, there exists a universal constant $C_3>0$ such that, for every $u>0$ and every fixed $(e,S,k)$,
\begin{equation*}
\mathbb{P}\Big( |\langle \bw_k^{(S)}, \bb_3^{(e)}(S) \rangle| \le D_3^{(e)}(u) \Big) \ge 1 - 2{\rm exp}(-u),
\end{equation*}
where $D_3^{(e)}(u)$ is defined by
\begin{equation*}
    D_3^{(e)}(u) := \Theta(C_3,0,1/2,1,1) \left( \sqrt{\frac{u}{n_e} } + \frac{u}{n_e} \right).
\end{equation*}
As $M_1 = \sum_{|S| \leq s} M_S\le \sum_{j=0}^{s} 9^j \binom{p}{j} \le (\frac{9ep}{s})^s$ and taking $u = \log(2M_1e^v) \le 4V(v)$ and applying the union bound yields
\begin{align}\label{eq:T3-concentration}
\mathbb{P}\Big(\chi_3^{(e)} \le D_3^{(e)}(4V(v)) \Big)
\ge~&\mathbb{P}\Big( \chi_3^{(e)} \le D_3^{(e)}(\log(2M_1e^v)) \Big)\nonumber\\
 \ge ~& 1 - 2 M_1 {\rm exp}(-\log(2M_1e^v))\\
 = ~& 1 - {\rm exp}(-v).\nonumber
\end{align}
Let ${\mathcal C_3^{(e)}(v) := \{\chi_3^{(e)} \le D_3^{(e)}(4V(v))\}}$. Then under  event $\bigcap_{e=1}^{E} \mathcal C_3^{(e)}(v)$,  \eqref{eq:T3-expansion} and \eqref{eq:b3-bound} yield
\begin{equation*}
    \begin{aligned}
        F_3(\bbeta) &\le 2 L_\psi \kappa_U \|\bDelta\| \frac{1}{E } \sum_{e=1}^{E} D_3^{(e)}(4V(v)) \\
        &\le \Theta(8C_3,1,3/2,1,1) \|\bDelta \|  \frac{1}{E } \sum_{e=1}^{E} W^{(e)} (v)
    \end{aligned}
\end{equation*}
 Setting $v=\vartheta(t)$ and defining   $ U_3(t) := \Theta(8C_3,1,3/2,1,1) W_E (t)$ 
result  in
\begin{equation*}
    \begin{aligned}
         \mathbb{P} \Big(\forall \bbeta \in \mathbb{S},F_3(\bbeta) \le U_3(t)\|\bDelta \|\Big)  
        \ge~& \mathbb{P}  \left({\bigcap}_{e=1}^{E} \mathcal C_3^{(e)}(\vartheta(t))\right) \\
        \ge~& 1-E {\rm exp}(-\vartheta(t)) \ge 1-{\rm exp}(-t) 
    \end{aligned}
\end{equation*}
Letting $\mathcal{C}_{3}(t) =: \left\{
\forall \bbeta \in \mathbb{S},F_3(\bbeta) \le U_3(t)  \|\bDelta\|
\right\}$, we obtain 
\begin{equation}\label{eq:C3t}
\mathbb{P}\left(\mathcal{C}_{3}(t)  \right) \ge 1 - {\rm exp}(-t).
\end{equation}

\underline{\color{blue}Upper bound for $F_4(\bbeta):=|\frac{1}{E } \sum_{e=1}^{E}  T_4^{(e)}(\bbeta)|$.} 
For every $\bbeta \in \mathbb{S}$, we have
    \begin{align}\label{eq:T4-expansion}
    F_4(\bbeta)
    &=\left|\frac{1}{E}\sum_{e=1}^{E}\left\langle\widehat{\bH}_{S,T}^{(e)}(\bbeta)\bDelta_T,\left[\widehat{\bH}_{S,T}^{(e)}(\bbeta) - \widehat{\bG}_{S,T}^{(e)}(\bbeta) \right] \bDelta_T \right\rangle \right| \nonumber\\
    &\le \frac{1}{E}\sum_{e=1}^{E} \left| \left\langle \widehat{\bH}_{S,T}^{(e)}(\bbeta)\bDelta_T, \left[\widehat{\bH}_{S,T}^{(e)}(\bbeta)-\widehat{\bG}_{S,T}^{(e)}(\bbeta)\right] \bDelta_T \right\rangle \right| \nonumber\\
    &\le \frac{1}{E} \sum_{e=1}^{E} \|\bDelta\|^2\left\| \widehat{\bH}_{T,T}^{(e)}(\bbeta) \right\|_{\mathrm{op}} \left\|\widehat{\bH}_{T,T}^{(e)}(\bbeta) - \widehat{\bG}_{T,T}^{(e)}(\bbeta) \right\|_{\mathrm{op}} \nonumber\\
    &\le L_\psi\kappa_U \|\bDelta\|^2 \frac{1}{E} \sum_{e=1}^{E}\int_0^1 \|\bH_{T,T}^{(e)}(\btheta_{\bbeta,r})-\bG_{T,T}^{(e)}(\btheta_{\bbeta,r})\|_{\mathrm{op}}dr\nonumber\\
    &\le L_\psi\kappa_U \|\bDelta\|^2 \frac{1}{E} \sum_{e=1}^{E}\mathcal H_e.
    \end{align}

By Lemma~\ref{lem:uniform-hessian}, combining \eqref{eq:sum-He-bound} and \eqref{eq:T4-expansion} and defining the event
\begin{equation*}
    \mathcal{C}_4(t) :=\left\lbrace \forall\,\bbeta\in\mathbb S,\ 
    F_4(\bbeta) \le \Theta(C_4,2,2,2,0) W_E(t) \|\bDelta\|^2\right\rbrace 
\end{equation*}
we can conclude that
\begin{equation}\label{eq:C4t}
    \mathbb P\left(\mathcal{C}_4(t)\right)
    \ge \mathbb P\left(\frac1{E}\sum_{e=1}^E\mathcal H_e \le \Theta\left(C_4,1,1,2,0\right)W_E(t) \right) 
    \ge 1-\exp(-t).
\end{equation}

\underline{\color{blue}Upper bound for $F_5(\bbeta):=|\frac{1}{E } \sum_{e=1}^{E}  T_5^{(e)}(\bbeta)|$.} Denote  
\begin{equation*}
    \begin{aligned}
        \mathbb{N}^*&:=\left\{\bx\in\mathbb{R}^{s^*}:\|\bx\|=1\right\},\\
        \bb_5^{(e)} &:= \dfrac{1}{n_e} \sum_{i=1}^{n_e} \varepsilon_i^{(e)}\bX_{i,S^*}^{(e)} = \dfrac{1}{n_e} \sum_{i=1}^{n_e} \varepsilon_i^{(e)}\bX_{i,S^*}^{(e)} - \bbE[\varepsilon^{(e)} \bX_{S^*}^{(e)}]\in\mathbb{R}^{s^*},\\
        \bA_5^{(e)}(\bbeta) &:= \int_0^1 \bigl( {\bH}^{(e)}_{S^*,:}(\bbeta^*+r\bDelta) - \bG^{(e)}_{S^*,:}(\bbeta^*+r\bDelta) \bigr) dr .
    \end{aligned}
\end{equation*}
It follows from \eqref{def-T5-e} and $I\subseteq S^*$ that
\begin{align}\label{eq:T5e}
    F_5(\bbeta) &= \left| \frac{1}{E } \sum_{e=1}^{E}\,
    \left\langle \widehat{\bH}^{(e)}_{I,T}(\bbeta) \bDelta_T- \widehat{\bG}^{(e)}_{I,T}(\bbeta) \bDelta_T, ~\dfrac{1}{n_e} \sum_{i=1}^{n_e} \varepsilon_i^{(e)}\bX_{i,I}^{(e)} \right\rangle \right| \nonumber\\
    &\le \frac{1}{E } \sum_{e=1}^{E}\,
    \left\|\widehat{\bH}^{(e)}_{I,T}(\bbeta) \bDelta_T- \widehat{\bG}^{(e)}_{I,T}(\bbeta) \bDelta_T \right\| \left\|\dfrac{1}{n_e} \sum_{i=1}^{n_e} \varepsilon_i^{(e)}\bX_{i,I}^{(e)}\right\| \nonumber\\
    &\le \frac{1}{E } \sum_{e=1}^{E}\,
    \left\|\widehat{\bH}^{(e)}_{S^*,T}(\bbeta) \bDelta_T- \widehat{\bG}^{(e)}_{S^*,T}(\bbeta) \bDelta_T\right\| \left\|\dfrac{1}{n_e} \sum_{i=1}^{n_e} \varepsilon_i^{(e)}\bX_{i,S^*}^{(e)}\right\| \nonumber\\
    &\le \left\|\bDelta\right\| \frac{1}{E} \sum_{e=1}^{E}  \left\| \bb_5^{(e)} \right\| \|\widehat{\bH}_{T,T}^{(e)}(\bbeta) -\widehat{\bG}_{T,T}^{(e)}(\bbeta)\|_{\mathrm{op}}\nonumber\\
    &\le \|\bDelta\| \frac1E\sum_{e=1}^E \left\|\bb_5^{(e)}\right\|\mathcal H_e.
\end{align}
Let $\{\bw_k\}_{k=1}^{M_3}$ be the $1/4$-covering of set $\mathbb{N}^*$ 
with $M_3 \le 9^{s^*}$, by Lemma~\ref{lem:covering}, we have 
\begin{equation}\label{eq:b5e-expansion}
   \frac{1}{2} \left\|\bb_5^{(e)}\right\| =   \frac{1}{2} \sup_{\bw \in \mathbb{N}^*} |\langle \bw, \bb_5^{(e)} \rangle| \le   \sup_{k\in[M_3]} |\langle \bw_k, \bb_5^{(e)} \rangle|=:\chi_{51}^{(e)},
\end{equation}
Then for each $k \in [M_3]$, we have
\begin{equation*}
\langle \bw_k, \bb_5^{(e)} \rangle = \frac{1}{n_{e}} \sum_{i=1}^{n_{e}}  \left( Z_{51,ik}^{(e)}  - \bbE[Z_{51,ik}^{(e)} ] \right),
\end{equation*}
where
\begin{equation*}
Z_{51,ik}^{(e)}   := \left\langle \bw_k, \varepsilon_i^{(e)} \bX_{i,S^*}^{(e)} \right\rangle.
\end{equation*}
% Since both $\langle \bw_k, \bX_{i, S^*}^{(e)} \rangle$ and $\varepsilon_i^{(e)}$ are zero-mean sub-Gaussian random variables with parameters $\sqrt{\kappa_U}\sigma_x$ and $\sigma_\varepsilon$, respectively,  Lemma~\ref{lem:subgau-exp} states that $Z_{51,ik}^{(e)} $ is sub-exponential with parameter $(\Theta(c_{51},0,1/2,1,1), \Theta(c'_{51},0,1/2,1,1))$, where $c_{51}, c'_{51}>0$. By Lemma~\ref{lem:subexp-concentration}, there exists $C_{51}> 0$ such that for any $u > 0$ and each $k$ and $e$,
By Assumptions~\ref{ass:subg_cov} and \ref{ass:subg_noise},
there exist universal constants $c_{51},c_{52}>0$ such that
$\|\varepsilon_i^{(e)}\|_{\psi_2}
\le c_{51}\sigma_\varepsilon$ and $\|\langle
\bw_k,\bX_{i,S^*}^{(e)}\rangle\|_{\psi_2}\le c_{52}\sigma_x\sqrt{\kappa_U}$. By Lemma~\ref{lem:subgau-exp}, there exists a universal constant $C_{Z5}>0$ such that
\begin{equation*}
\left\|Z_{51,ik}^{(e)}\right\|_{\psi_1} \le C_{Z5}\sigma_\varepsilon\sigma_x\sqrt{\kappa_U}.
\end{equation*}
Therefore, applying Lemma~\ref{lem:subexp-concentration}, there exists a universal constant $C_{51}>0$ such that, for every $u>0$ and every fixed
$(e,k)$,
\begin{equation*}
    \mathbb{P}\left( |\langle \bw_k, \bb_5^{(e)} \rangle| \le D_{51}^{(e)}(u) \right) \ge 1 - 2{\rm exp}(-u),
\end{equation*}
where $D_{51}^{(e)}(u)$ is defined by
\begin{equation*}
    D_{51}^{(e)}(u) := \Theta\left( C_{51},0,1/2,1,1\right)  \left( \sqrt{\frac{u}{n_{e}}} + \frac{u}{n_{e}} \right).
\end{equation*}
Since $M_3\le9^{s^*}$, taking $u =  \log(2M_3e^v) \le 3(s^* + v )$ and applying the union bound yields
\begin{equation}\label{eq:b5e-concentration}
\begin{aligned}
 \mathbb{P}\left( \chi_{51}^{(e)} \leq D_{51}^{(e)}(3(s^* + v )) \right) 
 \geq~& \mathbb{P}\left( \chi_{51}^{(e)} \leq D_{51}^{(e)}(\log(2M_3e^v) ) \right) \\
 \geq~& 1 - 2M_3{\rm exp}(- \log(2M_3e^v))=  1 - {\rm exp}(-v).
\end{aligned}\end{equation}
We note that
\begin{equation*}\begin{aligned}
D_{51}^{(e)}(3(s^* + v )) \leq  \Theta\left( 3C_{51},0,1/2,1,1\right)  \left( \sqrt{\frac{s^* + v }{n_{e}}} + \frac{s^* + v }{n_{e}} \right)=:U_{51}^{(e)}(v ).
\end{aligned}\end{equation*}
Combining \eqref{eq:b5e-expansion} and \eqref{eq:b5e-concentration} and defining event $\mathcal C_{51}^{(e)}(v ):=  \{ \|\bb_5^{(e)} \|\le 2 U_{51}^{(e)}(v )  \}$, we obtain
\begin{equation}\label{eq:c51e-prob}
\mathbb{P}\left(\mathcal C_{51}^{(e)}(v)\right) \ge 1 - {\rm exp}(-v ).
\end{equation}
By Lemma \ref{lem:uniform-hessian},  defining the event $\mathcal C_{52}^{(e)}(v) := \{\mathcal H_e \le \Theta(C_{52},1,1,2,0)\,W^{(e)}(v)\}$,
we have
\begin{equation}\label{eq:c52e-prob}
    \mathbb{P}\left(\mathcal C_{52}^{(e)}(v)\right) \ge 1-{\rm exp}(-v).
\end{equation}
Under the event $\bigcap_{e=1}^{E} \left\{ \mathcal C_{51}^{(e)}(v ) \cap \mathcal C_{52}^{(e)}(v )\right\}$, we have
\begin{align}\label{eq:T5-expansion}
F_5(\bbeta) &\le \frac{1}{E } \sum_{e=1}^{E} \Theta(3 C_{51} C_{52},1,3/2,3,1) \left( \sqrt{\frac{s^* + v }{n_{e}}} + \frac{s^* + v }{n_{e}} \right) W^{(e)}(v) \|\bDelta\| \nonumber \\
&\le \frac{1}{E } \sum_{e=1}^{E}  \Theta(6 C_5,1,3/2,3,1)  \sqrt{\frac{s^* + v }{n_{e}}}   \left( \sqrt{\frac{V(v )}{n_{e}}} + \frac{V(v )}{n_{e}} \right) \|\bDelta\|\nonumber \\
&\le \Theta(6 C_5,1,3/2,3,1)  \sqrt{s^* + v }   \left(\frac{  \sqrt{  V(v )}}{ N_1}  + \frac{  V(v ) }{ N_2} \right) \|\bDelta\|,
\end{align}
where $C_5:=C_{51}C_{52}$ and the second inequality uses $\sqrt{x}+x\le 2\sqrt{x}$ for $x=(s^*+v)/n_e\in(0,1]$ by $n_e\geq N_0 \geq s^* + v$ for all $e \in [E]$. The probability of the joint event is bounded as
\begin{align}\label{prob-joint-event}
\mathbb{P}\left( \bigcap_{e=1}^{E} \left\{ \mathcal C_{51}^{(e)}(v ) \cap \mathcal C_{52}^{(e)}(v )\right\} \right)
&= 1 - \mathbb{P}\left( \bigcup_{e=1}^{E} \left\{ \overline{\mathcal C_{51}^{(e)}(v)} \cup \overline{\mathcal C_{52}^{(e)}(v)} \right\} \right) \nonumber\\
&\ge 1 - \sum_{e=1}^{E} \mathbb{P}\left( \overline{\mathcal C_{51}^{(e)}(v)} \cup \overline{\mathcal C_{52}^{(e)}(v)} \right) \nonumber\\
&\ge 1 - \sum_{e=1}^{E} \left( \mathbb{P}\left(\overline{\mathcal C_{51}^{(e)}(v)}\right) + \mathbb{P}\left(\overline{\mathcal C_{52}^{(e)}(v)}\right) \right) \nonumber\\
%&\ge 1 - \sum_{e=1}^{E} \left( \exp(-v) + \exp(-v) \right) \\
&\ge 1 - 2E \exp(-v),
\end{align}
where the last inequality is from \eqref{eq:c51e-prob} and \eqref{eq:c52e-prob}.
Specifying $v = \vartheta(t)$ and define
\begin{equation*}
    \begin{aligned}
        U_{5}(t) &:= \Theta(6 C_5,1,3/2,3,1)  \sqrt{ s^* +\vartheta(t)  }   \left(\frac{  \sqrt{  V(\vartheta(t))}}{ N_1}  + \frac{  V(\vartheta(t)) }{ N_2} \right),
    \end{aligned}
\end{equation*} 
combining \eqref{eq:T5-expansion} and \eqref{prob-joint-event}, we obtain
\begin{equation*}
    \begin{aligned}
     &\mathbb{P}\Big(\forall \bbeta \in \mathbb{S}, F_5(\bbeta) \le  U_5(t)  \|\bDelta\| \Big) \\[1ex]
     \ge~& \mathbb{P}\left( {\bigcap}_{e=1}^{E} \left\{ \mathcal C_{51}^{(e)}(\vartheta(t) ) \cap \mathcal C_{52}^{(e)}(\vartheta(t) ) \right\} \right) \\[1ex]
     \ge~& 1 - 2E \exp(-\vartheta(t)) = 1 - 2{\rm exp}(-t).
    \end{aligned}
\end{equation*}
Define the event $\mathcal{C}_{5}(t) := \left\{
\forall \bbeta \in \mathbb{S}, F_5(\bbeta) \le U_5(t)  \|\bDelta\| 
\right\}$ , then we have
\begin{equation}\label{eq:C5t}
\mathbb{P}\Big(\mathcal{C}_{5}(t)\Big) \ge 1 - 2{\rm exp}(-t),
\end{equation}
provided that
\begin{equation}\label{eq:cond_n0_C5}
N_0 \ge s^* +\vartheta(t).
\end{equation}
\underline{\color{blue}Upper bound for $F_6(\bbeta):= |\frac{1}{E } \sum_{e=1}^{E}  T_6^{(e)}(\bbeta)|$.}  It follows from \eqref{def-T6-e} that
    \begin{align}\label{expand-F-6}
       F_6(\bbeta)&= \frac{1}{2E } \sum_{e=1}^{E} \left\| \dfrac{1}{n_e} \sum_{i=1}^{n_e} \varepsilon_i^{(e)}\bX_{i,K}^{(e)} \right\|^2\nonumber\\ 
       &= \frac{1}{2E } \sum_{e=1}^{E} \left\| \dfrac{1}{n_e} \sum_{i=1}^{n_e} \varepsilon_i^{(e)}\bX_{i,K}^{(e)} - \bbE[\varepsilon^{(e)} \bX_{K}^{(e)}] \right\|^2 \nonumber\\ 
        &= \frac{1}{2E } \sum_{e=1}^{E}  \sum_{j \in K} \left| \dfrac{1}{n_e} \sum_{i=1}^{n_e} \varepsilon_i^{(e)}\bX_{i,j}^{(e)} - \bbE[\varepsilon^{(e)} \bX_{j}^{(e)}]\right|^2\nonumber\\ 
        & = \frac{1}{2E } \sum_{e=1}^{E}  \sum_{j \in K} \left| b^{(e)}_j\right|^2,
    \end{align}
where the second equation is from $K\subseteq S^*$ and $\bbE[\varepsilon^{(e)}\bX^{(e)}_{S^*}]=0$, and $Z_{6, ij}^{(e)}  := \varepsilon_i^{(e)} \bX_{i,j}^{(e)}$ and 
\begin{equation*}
b^{(e)}_j := \frac{1}{n_{e}} \sum_{i=1}^{n_{e}} \left( Z_{6, ij}^{(e)}  - \bbE[Z_{6, ij}^{(e)}] \right).
\end{equation*}
% Since both $\varepsilon_i^{(e)}$ and $\bX_{i,j}^{(e)}$ are zero-mean sub-Gaussian random variables with parameters $\sigma_\varepsilon$ and $\sqrt{\kappa_U} \sigma_x$, respectively,  Lemma~\ref{lem:subgau-exp} states that $Z_{6, ij}^{(e)}$ is sub-exponential with parameter $(c_{61} \sqrt{\kappa_U} \sigma_x \sigma_\varepsilon, c_{62} \sqrt{\kappa_U} \sigma_x \sigma_\varepsilon)$ where $c_{61}, c_{62}>0$. By Lemma~\ref{lem:subexp-concentration}, there exists $C_{61} > 0$ such that for any $u > 0$ and each $j \in K$ and $e\in[E]$,
By Assumptions~\ref{ass:subg_cov} and \ref{ass:subg_noise},
there exist universal constants $c_{61},c_{62}>0$ such that
$\|\varepsilon_i^{(e)}\|_{\psi_2} \le c_{61}\sigma_\varepsilon$ and $\|\bX_{i,j}^{(e)}\|_{\psi_2}
\le c_{62}\sigma_x\sqrt{\kappa_U}$. By Lemma~\ref{lem:subgau-exp}, there exists a universal constant $C_{Z6}>0$ such that
\begin{equation*}
\left\|Z_{6,ij}^{(e)}\right\|_{\psi_1}\le C_{Z6}\sigma_\varepsilon\sigma_x\sqrt{\kappa_U}.
\end{equation*}
Therefore, by Lemma~\ref{lem:subexp-concentration}, there is a constant $C_{61}>0$ such that, for every $u>0$ and
$(e,j)$,
\begin{equation*}
\mathbb{P}\left( \mathcal C_{6,j}^{(e)}(u)  \right) = \mathbb{P}\left( \Big|b^{(e)}_j \Big| \le D_{6,j}^{(e)}(u)\right) \ge 1 - 2{\rm exp}(-u),
\end{equation*}
where $\mathcal C_{6,j}^{(e)}(u)$ and $D_{6,j}^{(e)}(u)$ are defined by
\begin{equation*}
\begin{aligned}
\mathcal C_{6,j}^{(e)}(u) &:= \left\{\Big|b^{(e)}_j  \Big|
\leq D_{6,j}^{(e)}(u)\right\},\\
   D_{6,j}^{(e)}(u) &:= \Theta\left( C_{61},0,1/2,1,1\right)   \left( \sqrt{\frac{u}{n_{e}}} + \frac{u}{n_{e}} \right). 
\end{aligned}\end{equation*} 
By the union bound,
\begin{equation}\label{prob-joint-event-6}
\mathbb{P}\Bigg(\bigcap_{e \in [E], j \in S^*} \mathcal C_{6,j}^{(e)}(u)\Bigg) \ge 1-\sum_{e=1}^E \sum_{j \in S^*} \mathbb P\left(\overline{\mathcal C_{6,j}^{(e)}(u)}\right) \ge 1-2E s^*{\rm exp}(-u).
\end{equation}
By letting $C_6:=C_{61}^2$ and \eqref{expand-F-6}, under the event $\bigcap_{e \in [E], j \in S^*} \mathcal C_{6,j}^{(e)}(u)$, since $K \subseteq S^*$ for every $\bbeta\in\mathbb S$, we have, simultaneously for every
$\bbeta\in\mathbb S$,
\begin{equation*}\begin{aligned}
F_6(\bbeta) &= \frac{1}{2E } \sum_{e=1}^{E}  \sum_{j \in K} \left| b^{(e)}_j\right|^2 \\
& \leq \frac{1}{2E }\sum_{e=1}^{E}  \sum_{j \in K} \left(\Theta( C_{61},0,1/2,1,1)\right)^2   \left( \sqrt{\frac{u}{n_{e}}} + \frac{u}{n_{e}} \right)^2 \\
& \leq \frac{2 |K|}{E }  \Theta\left( C_6,0,1,2,2\right)  \sum_{e=1}^{E}    \frac{u}{n_{e}} =   \Theta\left(2 C_6,0,1,2,2\right) |K| \frac{u}{N_1},
\end{aligned} \end{equation*}
where the second inequality is from $u/n_e \in(0,1]$ by $n_e\geq {N_0} \geq u$ for any $e\in[E]$. 
Taking $u  = \log(2s^*Ee^t)$, the above two facts lead to  
\begin{equation}\label{eq:C6t}
\mathbb{P}\left(\mathcal{C}_{6}(t) 
\right) \ge \mathbb{P}\Bigg(\bigcap_{e \in [E], j \in S^*} \mathcal C_{6,j}^{(e)}(\log(2s^*Ee^t))\Bigg) \ge 1 - {\rm exp}(-t),
\end{equation}
 provided that
\begin{equation}\label{eq:cond_n0_C6}
N_0 \ge \log(2s^*Ee^t),
\end{equation}
where  $\mathcal{C}_{6}(t) := \left\{
\forall \bbeta \in \mathbb{S}, F_6(\bbeta)\le U_6(t) 
\right\}$ and $U_{6}(t)$ is defined by
\begin{equation*}
    \begin{aligned}
        U_{6}(t) &:=   \Theta\left(2 C_6,0,1,2,2\right) |K| \frac{\log(2s^*Ee^t)}{N_1}. 
    \end{aligned}
\end{equation*}
\underline{\color{blue}Conclusion.} Combining  \eqref{eq:C1t}, \eqref{eq:C2t}, \eqref{eq:C3t}, \eqref{eq:C4t}, \eqref{eq:C5t}, \eqref{eq:C6t} with the decomposition \eqref{eq:sum-T}, and taking $C_J:= \max\{4C_1, 2C_2, 16C_3, 2C_4, 12C_5, 4C_6\}$, we obtain $\bigcap_{k=1}^6\mathcal C_k(t) \subseteq \mathcal A_{2,t}$.
Therefore, by the union bound,
\begin{equation*}
    \mathbb P(\mathcal A_{2,t}) \ge \mathbb P\left({\bigcap}_{k=1}^6\mathcal C_k(t)\right) \ge 1-\sum_{k=1}^6\mathbb P\left(\overline{\mathcal C_k(t)}\right) \ge 1-7{\rm exp}(-t),
\end{equation*}
the inequality in \eqref{eq:A2t} holds provided that $s^*\ge1$ and
\begin{equation}\label{eq:lem-n0-condition}
    {N_0} \geq \max\Big\lbrace  s^* +\vartheta(t), \log(2E s^*e^t)\Big\rbrace .
\end{equation} 
This completes the proof.
\end{proof}

    \subsubsection{Proof of Theorem \ref{thm:strong_convexity_glm}}\label{proof-thm:strong_convexity_glm}
    \begin{proof}
    Let $B$ and $\kappa_B$ be as in Assumption~\ref{ass:population-risk-geometry}.

    For any $\bbeta\in\mathbb S$, let $S=\Gamma(\bbeta)$,
    $T=S\cup S^*$, and $\bDelta=\bbeta-\betastar$. By \eqref{def-R-J-*}, $J(\betastar)=0$. Hence
    \begin{equation}\label{eq:f-minus}
    \begin{aligned} 
        F(\bbeta) - F(\bbeta^*)  =  R(\bbeta) - R(\bbeta^*)  + \lambda J(\bbeta).
    \end{aligned}
    \end{equation}
    When $ \bbeta\in\mathbb{N}_B$, the segment from $\betastar$ to $\bbeta$
    lies in $\mathbb{N}_B$ due to $\betastar\in\mathbb{N}_B$, thereby $\betastar+r\bDelta\in\mathbb{N}_B$ for every $r\in[0,1]$. 
    By the integral form of Taylor expansion,  
        \begin{align}\label{eq:T1}
        \triangle R(\bbeta)  :=&~ R(\bbeta) - R(\bbeta^*)\nonumber\\
         = &~\frac{1}{E } \sum_{e=1}^{E}  \left( L^{(e)}(\bbeta) - L^{(e)}(\bbeta^*) \right)\nonumber\\
          =&~ \frac{1}{E } \sum_{e=1}^{E}  \left( \left\langle \nabla L^{(e)}(\bbeta^*), \bDelta \right\rangle  + \int_0^1 (1-r) \left\langle  \bH^{(e)}(\bbeta^* + r\bDelta) \bDelta, \bDelta\right\rangle  dr \right) \nonumber\\
         =&~ \left\langle -\bu,\bDelta  \right\rangle  + \left\langle \widetilde \bH  \bDelta,  \bDelta\right\rangle,
        \end{align}
    where 
    \begin{align*}
    \widetilde \bH  &:= \frac{1}{E} \sum_{e=1}^{E}  \int_0^1 (1-r)\bH^{(e)}(\bbeta^* + r\bDelta)\, dr,\\
    \bu &: = -\frac{1}{E } \sum_{e=1}^{E}   \nabla L^{(e)}(\bbeta^*) = \frac{1}{E } \sum_{e=1}^{E} \bbE[ \varepsilon^{(e)} \bX^{(e)} ].
    \end{align*}
    By Assumption~\ref{ass:population-risk-geometry},
    \begin{equation}\label{eq:eigen-H}
        \widetilde{\bH}_{T, T} = \frac{1}{E} \sum_{e=1}^{E}  \int_0^1 (1-r)\bH_{T,T}^{(e)}(\bbeta^* + r\bDelta)\, dr \succeq \frac{\kappa_B}{2} \boldsymbol{I}.
    \end{equation}
    Thus $\widetilde{\bH}_{T,T}$ is positive definite, and
    Young's inequality gives
    \begin{align}\label{eq:lower-bound-R}
   \triangle R(\bbeta)
    &=\left\langle - \bu, \bDelta  \right\rangle  + \left\langle \widetilde \bH  \bDelta,  \bDelta\right\rangle =\left\langle - \bu_{T}, \bDelta_{T}  \right\rangle  + \left\langle \widetilde \bH _{T,T}  \bDelta_{T},  \bDelta_{T}\right\rangle\nonumber\\
    &\geq \frac{1}{2} \left\langle \widetilde \bH _{T,T}  \bDelta_{T},  \bDelta_{T}\right\rangle - \frac{1}{2} \left\langle \widetilde \bH _{T, T}^{-1} \bu_{T}, \bu_{T}\right\rangle,
    \end{align}
    where the inequality uses
    \begin{align*}
      \left\langle \bDelta_{T}, \bu_{T}\right\rangle &= \left\langle  \widetilde \bH _{T, T}^{1/2} \bDelta_{T}, \widetilde \bH _{T, T}^{-1/2} \bu_{T} \right\rangle\\[1ex]
      & \leq \frac{1}{2} \left\langle \widetilde \bH _{T, T} \bDelta_{T},  \bDelta_{T}  \right\rangle  + \frac{1}{2} \left\langle \widetilde \bH _{T, T}^{-1} \bu_{T},   \bu_{T} \right\rangle.
    \end{align*}
    Write $b_S=\|\bu_S\|^2$. The zero scores on $S^*$ in \eqref{def-R-J-*}
    imply $\bu_{S^*}=0$, so the coordinates in
    $T\setminus S$ contribute zero, and $\|\bu_T\|^2=b_S$.

    Combining \eqref{eq:f-minus}, \eqref{eq:lower-bound-R}, and \eqref{eq:eigen-H} yields
    \begin{equation}\label{eq:lower-bound-F}
        F(\bbeta)-F(\betastar)
        \ge \frac{\kappa_B}{4}\|\bDelta\|^2+\lambda J(\bbeta)
        -\frac{b_S}{\kappa_B}.
    \end{equation}
    If $S\cap T_E= {\emptyset}$, then $b_S=0$.
    If $S\cap T_E\ne {\emptyset}$, then $J(\bbeta)\ge d_S$ by the
    definition in Assumption~\ref{ass:ident}. The definition of $\lambda_B^*$
    and the condition $\lambda\ge2\lambda_B^*$ give
    \[
    \frac{b_S}{\kappa_B}\le\lambda_B^*d_S\le\frac{\lambda}{2}J(\bbeta).
    \]
    Substitution into \eqref{eq:lower-bound-F} proves \eqref{eq:population-growth}
    in both cases. 
    
    When $\|\bbeta\|>B$, \eqref{eq:population-coercivity} gives
    $R(\bbeta)>R(\betastar)$.
    Since $\lambda J(\bbeta)\ge0$, \eqref{eq:f-minus} gives
    $F(\bbeta)>F(\betastar)$. Together with \eqref{eq:population-growth},
    this proves global uniqueness.
    \end{proof}

    \subsubsection{Empirical Localization and Attainment}
    \begin{lemma}[Empirical localization and attainment]
    \label{lem:empirical-localization}
    Suppose Assumption~\ref{ass:population-risk-geometry} and the
    assumptions of Lemmas~\ref{lem:two_sided_R} and~\ref{lem:one_sided_J}
    hold. Let $B$ and $ \gamma_B $ be as in
    Assumption~\ref{ass:population-risk-geometry}, and let
    $\lambda\ge0$ and $t>0$.
    There exists a constant $C>0$ such that, if
    \begin{equation}\label{eq:localization-sample-size}
    N_0\ge C\max\left\{
    V(\vartheta(t)),\,
    \frac{B^2(1+B)^2}{ \gamma_B ^2}
    V(\vartheta(t)),\,
    \log(2Es^*e^t),\,
    \frac{\lambda s^*\log(2Es^*e^t)}{ \gamma_B }
    \right\},
    \end{equation}
    then, on the event
    $\mathcal A_{1,t}\cap\mathcal C_6(t)$,
    which has probability at least $1-3e^{-t}$,
    \[
    \{\bbeta\in\mathbb S:\widehat F(\bbeta)\le\widehat F(\betastar)\}
    \subseteq
    \{\bbeta\in\mathbb S:\|\bbeta\|<B\}.
    \]
    Moreover, $\widehat F$ attains its minimum over $\mathbb S$,
    and every global minimizer satisfies $\|\betahat\|<B$.
    \end{lemma}

    \begin{proof}
    The sample size condition ensures \eqref{eq:cond_n0_C6}.
    Lemma~\ref{lem:two_sided_R} and \eqref{eq:C6t} give
    $\mathbb P(\overline{\mathcal A_{1,t}})\le 2e^{-t}$ and
    $\mathbb P(\overline{\mathcal C_6(t)})\le e^{-t}$, respectively.
    The union bound yields
    $\mathbb P(\mathcal A_{1,t}\cap\mathcal C_6(t))\ge1-3e^{-t}$.
    All inequalities below hold on this event.

    On $\mathcal A_{1,t}$,
    Lemma~\ref{lem:two_sided_R} gives
    \begin{align*}
    |\triangle R(\bbeta,\betastar)|
    \le \Theta(C_R,0,1/2,1,1)W(t)\|\bbeta-\betastar\|
    +\Theta(C_R,1,1,2,0)W_E(t)\|\bbeta-\betastar\|^2.
    \end{align*}
    For $\bbeta=0$ and for every $\bbeta\in\mathbb S$ with
    $\|\bbeta\|=B$, Assumption~\ref{ass:population-risk-geometry} 
    $\|\bbeta-\betastar\|\le B+\|\betastar\|\le 2B$.
    By \eqref{eq:sample-def}, $N_1\ge N_0$ and $n_e\ge N_0$ for each $e$.
    Since $V(t)\le V(\vartheta(t))\le N_0$, we obtain
    \begin{equation}\label{eq:localization-W-bounds}
    \begin{aligned}
    W(t)
    &=\sqrt{\frac{V(t)}{EN_1}}+\frac{V(t)}{EN_0}
    \le \sqrt{\frac{V(t)}{EN_0}}+\frac{V(t)}{EN_0}
    \le 2\sqrt{\frac{V(t)}{EN_0}},\\
    W_E(t)
    &=\frac1E\sum_{e=1}^E\left(
    \sqrt{\frac{V(\vartheta(t))}{n_e}}+
    \frac{V(\vartheta(t))}{n_e}\right)\\
    &\le \sqrt{\frac{V(\vartheta(t))}{N_0}}+
    \frac{V(\vartheta(t))}{N_0}
    \le 2\sqrt{\frac{V(\vartheta(t))}{N_0}}.
    \end{aligned}
    \end{equation}
    The last inequality in each bound uses $x\le\sqrt{x}$ for $0\le x\le1$.
    Since $2B+(2B)^2\le 4B(1+B)$, at the origin and on the sparse sphere
    we have
    \begin{equation}\label{eq:localization-risk-error}
    |\triangle R(\bbeta,\betastar)|
    \le CB(1+B)\sqrt{\frac{V(\vartheta(t))}{N_0}}
    =:q_n .
    \end{equation}

    By \eqref{expand-F-6}, taking $\bbeta=0$ gives
    $K=S^*\setminus\Gamma(0)=S^*$ and
    \[
    2F_6(0)=\frac1E\sum_{e=1}^E
    \left\|\frac1{n_e}\sum_{i=1}^{n_e}
    \varepsilon_i^{(e)}\bX_{i,S^*}^{(e)}\right\|^2
    =\widehat J(\betastar),
    \]
    where the last equality follows from the empirical score at
    $\betastar$. The bound defining $\mathcal C_6(t)$ in
    \eqref{eq:C6t}, evaluated at $\bbeta=0$, gives
    \begin{equation}\label{eq:localization-reference-penalty}
    \widehat J(\betastar)
    \le C\frac{s^*\log(2Es^*e^t)}{N_1}
    \le C\frac{s^*\log(2Es^*e^t)}{N_0}.
    \end{equation}
    By \eqref{eq:localization-sample-size}, with a sufficiently large
    constant, \eqref{eq:localization-risk-error} and
    \eqref{eq:localization-reference-penalty} imply
    \begin{equation}\label{eq:localization-error-bounds}
    q_n\le \gamma_B /2,
    \qquad
    \lambda\widehat J(\betastar)\le \gamma_B /2.
    \end{equation}
    
    For any $\btheta\in\mathbb S$ with $\|\btheta\|=B$,
    the definition of $\triangle R$ gives
    \begin{align}
    \widehat R(\btheta)-\widehat R(0)
    &=\bigl[\widehat R(\btheta)-\widehat R(\betastar)\bigr]
    -\bigl[\widehat R(0)-\widehat R(\betastar)\bigr]\notag\\
    &=R(\btheta)-R(0)
    -\triangle R(\btheta,\betastar)
    +\triangle R(0,\betastar)\notag\\
    &\ge R(\btheta)-R(0)
    -|\triangle R(\btheta,\betastar)|
    -|\triangle R(0,\betastar)|\notag\\
    &\ge R(\btheta)-R(0)-2q_n
    \ge 2 \gamma_B -2q_n
    \ge  \gamma_B .
    \label{eq:localization-sphere-origin}
    \end{align}
    where the last three inequalities follow from
    \eqref{eq:localization-risk-error} applied at $\btheta$ and $0$,
    \eqref{eq:population-coercivity}, and
    \eqref{eq:localization-error-bounds}, respectively.

    For the same $\btheta$, we also have
    \begin{align}
    \widehat R(\btheta)-\widehat F(\betastar)
    &=\widehat R(\btheta)-\widehat R(\betastar)
    -\lambda\widehat J(\betastar)\notag\\
    &=R(\btheta)-R(\betastar)
    -\triangle R(\btheta,\betastar)
    -\lambda\widehat J(\betastar)\notag\\
    &\ge 2 \gamma_B -q_n-\lambda\widehat J(\betastar)
    \ge  \gamma_B .
    \label{eq:localization-sphere-reference}
    \end{align}
    The first inequality uses \eqref{eq:population-coercivity} and
    \eqref{eq:localization-risk-error}. The second follows from
    $q_n\le \gamma_B /2$ and $\lambda\widehat J(\betastar)\le \gamma_B /2$
    in \eqref{eq:localization-error-bounds}.

    Now take any $\bbeta\in\mathbb S$ with $\|\bbeta\|\ge B$ and set
    $r=B/\|\bbeta\|\in(0,1]$. Since $r>0$, we have
    $\Gamma(r\bbeta)=\Gamma(\bbeta)$ and hence $r\bbeta\in\mathbb S$.
    Also, $\|r\bbeta\|=B$, so both
    \eqref{eq:localization-sphere-origin} and
    \eqref{eq:localization-sphere-reference} apply at $r\bbeta$.
    By convexity of $\widehat R$,
    \[
    \widehat R(r\bbeta)
    =\widehat R((1-r)0+r\bbeta)
    \le (1-r)\widehat R(0)+r\widehat R(\bbeta).
    \]
    Rearranging and using \eqref{eq:localization-sphere-origin}, we obtain
    \begin{equation}\label{eq:localization-radial-risk}
    \widehat R(\bbeta)-\widehat R(r\bbeta) \ge \frac{1-r}{r} \bigl[\widehat R(r\bbeta)-\widehat R(0)\bigr] \ge \frac{1-r}{r} \gamma_B 
    \ge 0.
    \end{equation}
    It follows that
    \[
    \widehat F(\bbeta)
    \ge \widehat R(\bbeta)
    \ge \widehat R(r\bbeta)
    \ge \widehat F(\betastar)+ \gamma_B ,
    \]
    where the first inequality follows from $\lambda\widehat J(\bbeta)\ge0$. The second follows from \eqref{eq:localization-radial-risk}, and the last follows from \eqref{eq:localization-sphere-reference} applied at $r\bbeta$.

    Since $ \gamma_B >0$, every $\bbeta\in\mathbb S$ satisfying
    $\widehat F(\bbeta)\le\widehat F(\betastar)$ must have $\|\bbeta\|<B$.

    Finally, if $\bbeta^m\to\bbeta$ in $\mathbb S$, then
    $\Gamma(\bbeta)\subseteq\Gamma(\bbeta^m)$ for all sufficiently large $m$.
    By continuity of the empirical score,
    \[
    \liminf_{m\to\infty}\widehat J(\bbeta^m)
    \ge
    \lim_{m\to\infty}\frac1E\sum_{e=1}^E
    \|\nabla_{\Gamma(\bbeta)}
    \widehat L^{(e)}(\bbeta^m)\|^2
    =\widehat J(\bbeta).
    \]
    Thus $\widehat F$ is lower semicontinuous on the closed set $\mathbb S$.
    Its reference sublevel set is nonempty, closed, and bounded.
    Consequently, $\widehat F$ attains its minimum on that sublevel set.
    Every point outside it has objective value greater than
    $\widehat F(\betastar)$, so this minimum is global.
    \end{proof}

\subsubsection{Proof of Theorem \ref{thm:l2-error-bound}}\label{proof-thm:l2-error-bound}
\begin{proof}
For any $\bbeta \in \mathbb{S}$, let $\bDelta := \bbeta - \bbeta^*$ and $K := S^* \setminus S$. Recalling definitions of $\triangle R(\bbeta,\bbeta^*)$ in \eqref{def-T-R-beta} and  $\triangle J(\bbeta,\bbeta^*)$ in \eqref{def-T-J-beta}, we expand the difference of the objective function as
\begin{align}\label{eq:obj-diff}
 F(\bbeta) - F(\bbeta^*)
&=  \widehat{F}(\bbeta) - \widehat{F}(\bbeta^*)+  F(\bbeta) - \widehat{F}(\bbeta)   +    \widehat{F}(\bbeta^*) - F(\bbeta^*) \nonumber\\[1ex]
&=    \widehat{F}(\bbeta) - \widehat{F}(\bbeta^*) +R(\bbeta) - R(\bbeta^*) - \left( \widehat{R}(\bbeta) - \widehat{R}(\bbeta^*) \right) \nonumber\\[0.5ex]
&+ \lambda \left[ J(\bbeta) - J(\bbeta^*) - \left( \widehat{J}(\bbeta) - \widehat{J}(\bbeta^*) \right)\right] \nonumber\\[0.5ex]
& =    \widehat{F}(\bbeta) - \widehat{F}(\bbeta^*)   + \triangle R(\bbeta,\bbeta^*) + \lambda \triangle J(\bbeta,\bbeta^*) .
\end{align}
It follows from \eqref{eq:sample-def} that ${N_1} \geq {N_0}$ and $N_2 \geq N_1 \sqrt{{N_0}}$. Since $$V( \vartheta(t))= \vartheta(t) +s^* + s\log ( {ep}/{s} ) \geq  s^*+\vartheta(t),$$ there is
$$\sqrt{ s^* + \vartheta(t)}\sqrt{V(\vartheta(t))}\leq V(\vartheta(t)).$$
Denote
$$\widetilde V(t):=\frac{V(t)}{E{N_0}},\qquad  \widetilde V_{\vartheta}(t):= \frac{V(\vartheta(t))}{{N_0}}.$$
From  \eqref{lower-bd-ne-min} that
\begin{equation}\label{eq:n0-condition}
    {N_0} \geq \max\left\lbrace V(\vartheta(t)),  s^*+\vartheta(t)  \right\rbrace ,
\end{equation}
then we obtain
\begin{equation*}
    \frac{V(t)}{E{N_1}} \leq \widetilde V(t) \leq \sqrt{\widetilde V(t)}
\end{equation*}
and 
    \begin{align*}
       \sqrt{s^*+\vartheta(t)}
        \left(
        \frac{\sqrt{V(\vartheta(t))}}{{N_1}}    + \frac{V(\vartheta(t))}{N_2}
        \right)  \leq  
        \frac{ V(\vartheta(t)) }{{N_1}}    + \frac{ V(\vartheta(t))}{N_1  } \sqrt{\frac{s^*+\vartheta(t)  }{ N_0 } }
         \leq  2 \widetilde V_{\vartheta}(t).
    \end{align*} 
By \eqref{eq:localization-W-bounds},
$W(t)\le2\sqrt{\widetilde V(t)}$ and
$W_E(t)\le2\sqrt{\widetilde V_{\vartheta}(t)}$. Hence,
    \begin{align*}
   \overline W_E(t) &\le 2(\sigma_x+1) \sqrt{\widetilde V_{\vartheta}(t)} +  2\sigma_x^2\widetilde V_{\vartheta}(t)  \le 2( \sigma_x^2+\sigma_x+1)\sqrt{\widetilde V_{\vartheta}(t)}.
    \end{align*}
Therefore, by Lemma~\ref{lem:one_sided_J}, we can choose a universal constant  $$C := \max\Big\{2 C_J, (2+2/\sigma_x) C_J, 2L_\psi C_J, 2C_R\Big\}$$  such that the following event  holds with probability at least $1-7{\rm exp}(-t)$, 
\begin{equation*}
\mathcal{A}_{3,t} := \Big\{ \forall \bbeta \in \mathbb{S}, \  \lambda \triangle J(\bbeta,\bbeta^*)   \leq I_1 + I_2 + I_3 + I_4 + I_5
\Big\},
\end{equation*}
where $I_1$-$I_5$ are defined by
\begin{align}\label{eq:I1-I5}
I_1 &:=   \Theta(\lambda C,0,1/2,1,1 ) \mu_S\sqrt{\widetilde V(t)},  \nonumber\\[1ex]
I_2 &:=   \left( \Theta(\lambda C,1,3/2,2,1 ) + \Theta( \lambda C,1,3/2,3,1 )\right)
\sqrt{\widetilde V_{\vartheta}(t)} \|\bDelta\|
, \nonumber\\[1ex]
I_3 &:=    \Theta(\lambda C,2,2,2,0 )  \sqrt{\widetilde V_{\vartheta}(t)} \|\bDelta\|^2, \\[2ex]
I_4 &:=   \Theta(\lambda C,0,1,1,2) \widetilde V(t), \nonumber\\[1ex]
I_5 &:=   \Theta(\lambda C,0,1,2,2)  \frac{ |K| \log(2s^*E e^t )}{{N_0}}.\nonumber
\end{align}
Similarly, by Lemma \ref{lem:two_sided_R} and $\lambda\geq1$, the following event  holds with probability at least $1-2{\rm exp}(-t)$, 
\begin{equation}\label{eq:A1t-0}
\begin{aligned}
\mathcal{A}_{4,t} = \Big\{ \forall \bbeta \in \mathbb{S}, ~
 \triangle R(\bbeta,\bbeta^*) \leq I_6+I_7 \Big\},
\end{aligned}\end{equation}
where $I_6$ and $I_7$ are defined by
\begin{equation}
\begin{aligned} 
I_6 &:= \Theta(\lambda C,0,1/2,1,1)   \sqrt{\widetilde V(t)} \|\bDelta\|, \\[1ex]
I_7 &:=  \Theta(\lambda C,1,1,2,0) \sqrt{\widetilde V_{\vartheta}(t)} \|\bDelta\|^2.  
\end{aligned}
\end{equation}
Define
\begin{equation}
\begin{aligned}
\Theta_1&:=\Theta(16C^2,2,3,2,2)+\Theta(1.5C^2,0,1,2,2),\\[0.5ex]
\Theta_{21}&:=\Theta(C,0,1/2,1,1),\\[0.5ex]
\Theta_{22}&:=\Theta(C,1,3/2,2,1)+\Theta(C,1,3/2,3,1),\\[0.5ex]
\Theta_3&:=\Theta(C,2,2,2,0)+\Theta(C,1,1,2,0),\\[0.5ex]
\Theta_4&:=\Theta(C,0,1,1,2),\\[0.5ex]
\Theta_5&:=\Theta(8C^2,0,2,4,4)\\[0.5ex]
\end{aligned}
\end{equation}
By the definition of $\Theta(\cdot,\cdot,\cdot,\cdot,\cdot)$ in \eqref{eq:def-Theta},  these constants depend only on $(L_\psi,\kappa_U,\sigma_x,\sigma_\varepsilon,A,v_0)$, since the same is true of the concentration constant $C$.

Since $\log(2Es^*e^t)\le s^*+\vartheta(t)\le V(\vartheta(t))$,
the terms in $N_2(t)$ cover the complexity and sphere-risk requirements,
and $N_1(t)$ covers the reference penalty requirement.
For sufficiently large $c_1$, \eqref{lower-bd-ne-min} thus implies
\eqref{eq:lem-n0-condition} and \eqref{eq:localization-sample-size}.

The joint event $\mathcal A_{1,t}\cap\bigcap_{k=1}^6\mathcal C_k(t)$
has probability at least $1-9e^{-t}$ by the union bound in the proofs
of Lemmas~\ref{lem:two_sided_R} and~\ref{lem:one_sided_J}.
On this event, both $\mathcal A_{3,t}$ and $\mathcal A_{4,t}$ hold,
so the following event holds as well. 
\begin{equation}\label{eq:At}
\mathcal{A}_{t} = \Big\{ \forall \bbeta \in \mathbb{S}, \ \triangle R(\bbeta,\bbeta^*) + \lambda \triangle J(\bbeta,\bbeta^*) \leq  I_1 + I'_2 + I'_3 + I_4 + I_5
\Big\},
\end{equation}
where $I'_2$ and $I'_3$ are defined by
\begin{equation}
\begin{aligned} 
I'_2 := I_6  +  I_2 &= \lambda\Theta_{21} \sqrt{\widetilde V(t)} \|\bDelta\|+\lambda \Theta_{22} \sqrt{\widetilde V_{\vartheta}(t)}\|\bDelta\|,\\[1ex]
I'_3 :=  I_7 +  I_3 &=\lambda \Theta_3 \sqrt{\widetilde V_{\vartheta}(t)}\|\bDelta\|^2,\\
\end{aligned}
\end{equation}

\underline{\color{blue} For $I_1$}, it follows that
\begin{align}
I_1& \leq  \Theta(\lambda C,0,1/2,1,1 ) \sqrt{\widetilde V(t)} \sqrt{2J(\bbeta) + 2L_\psi^2 \kappa_U^2 \|\bDelta\|^2} \nonumber\\[1ex]
&\leq \Theta(\lambda C,0,1/2,1,1 ) \sqrt{\widetilde V(t)} \left(  \sqrt{2L_\psi^2 \kappa_U^2 \|\bDelta\|^2} +\sqrt{2J(\bbeta)} \right) \nonumber\\[1ex]
&= \Theta(\lambda C,1,3/2,1,1 )  \sqrt{\widetilde V(t)} \sqrt{2\|\bDelta\|^2} + \Theta( \sqrt{\lambda } C,0,1/2,1,1 )  \sqrt{\widetilde V(t)}  \sqrt{2  \lambda J(\bbeta)}  \nonumber\\[2ex]
&\leq \frac{\Theta(16\lambda^2C^2,2,3,2,2) \widetilde V(t)}{\kappa_B} +\frac{\kappa_B \|\bDelta\|^2}{32} + \Theta(\lambda C^2,0,1,2,2)  \widetilde V(t)+ \frac{\lambda J(\bbeta)}{2} \nonumber\\[1ex]
&\leq   \frac{\Theta_1 \lambda^2\widetilde V(t)}{\kappa_B} +\frac{\kappa_B \|\bDelta\|^2 }{32}   + \frac{\lambda J(\bbeta)}{2},
\label{eq:l2EB-I1}
\end{align}
where the first inequality is by Lemma \ref{lem:expectation_bound}, the second inequality uses $\sqrt{a+b} \leq \sqrt{a} + \sqrt{b}$, and the third inequality follows from Young's inequality $2ab \le a^2/\tau + \tau b^2$ with $\tau = {\kappa_B}/{32}$ and $\tau = {1}/{2}$, respectively, and the last inequality holds from $\lambda\geq \kappa_B $.

\underline{\color{blue} For $I'_2$}, it follows from  {Young's inequality} that
\begin{align}\label{eq:l2EB-I2}
I'_2 &\le \frac{\kappa_B\|\bDelta\|^2}{64}+ \frac{16\Theta_{21}^2\lambda^2\widetilde V(t)}{\kappa_B}+\frac{\kappa_B\|\bDelta\|^2}{64} + \frac{16\Theta_{22}^2\lambda^2\widetilde V_{\vartheta}(t)}{\kappa_B}\nonumber\\[1ex]
& = \frac{\kappa_B\|\bDelta\|^2}{32}   + \frac{16\Theta_{21}^2\lambda^2\widetilde V(t)}{\kappa_B} + \frac{16\Theta_{22}^2\lambda^2\widetilde V_{\vartheta}(t)}{\kappa_B} 
\end{align}
\underline{\color{blue} For $I'_3$}, it follows that
\begin{equation}\label{eq:l2EB-I3}
\begin{aligned}
I'_3 =  \lambda \Theta_3 \sqrt{\widetilde V_{\vartheta}(t)}\|\bDelta\|^2 
 \leq \frac{\kappa_B\|\bDelta\|^2}{32 } ,
\end{aligned}\end{equation}
which is due to \eqref{lower-bd-ne-min}, namely, 
\begin{equation}\label{eq:n_star_condition}
     N_0 \geq  \frac{c_1\lambda^2V(\vartheta(t))}{(\kappa_B)^2}\qquad \text{with}~ c_1\ge(32\Theta_3)^2.
\end{equation}
\underline{\color{blue} For $I_4$}, it follows from $\lambda\geq \kappa_B $ that
\begin{equation}\label{eq:l2EB-I4}
\begin{aligned}
I_4 =   \Theta_4 \lambda \widetilde V(t)\leq     \frac{  \Theta_4  \lambda^2 \widetilde V(t)}{ \kappa_B}.
\end{aligned}
\end{equation}
\underline{\color{blue} For $I_5$}, it follows from  {Young's inequality} that
\begin{align}\label{eq:l2EB-I5}
I_5 &= \Theta(\lambda C,0,1,2,2)  \frac{ |K| \log(2s^*E e^t )}{N_0}\nonumber\\[1ex]
&\leq  \frac{\Theta_5  |K|}{ (\beta_0^*)^2} \left( \frac{\lambda^2}{\kappa_B} \right) \left( \frac{\log(2s^*E e^t )}{N_0} \right)^2 +\frac{\kappa_B|K| (\beta_0^*)^2 }{32} \nonumber\\[1ex]
&\leq  \frac{\Theta_5  s^*}{ (\beta_0^*)^2} \left( \frac{\lambda^2}{\kappa_B} \right) \left( \frac{\log(2s^*E e^t )}{N_0} \right)^2 +\frac{\kappa_B\|\bDelta\|^2}{32 } ,
\end{align}
where the last inequality follows from $|K|\leq s^*$ and  $$|K| (\beta_0^*)^2 \leq \|\bbeta^*_{K} \|^2 =  \| \bbeta_{K} - \bbeta^*_{K} \|^2 \leq \|\bbeta - \bbeta^*\|^2.$$
Putting \eqref{eq:At}--\eqref{eq:l2EB-I5} together,
the following bound 
\begin{align}\label{eq:tr_tj_bound}
\triangle R(\bbeta,\bbeta^*) + \lambda \triangle J(\bbeta,\bbeta^*)
\leq~& \frac{\kappa_B\|\bDelta\|^2}{8}  + \frac{\lambda J(\bbeta)}{2}  \nonumber\\[1ex]
+~ & \frac{(\Theta_1+16\Theta_{21}^2+\Theta_{4})\lambda^2\widetilde V(t)}{\kappa_B} + \frac{16\Theta_{22}^2\lambda^2\widetilde V_{\vartheta}(t)}{\kappa_B}
 \nonumber\\[1ex]
+~ & \frac{\Theta_5 s^* \lambda^2}{ (\beta_0^*)^2 \kappa_B} \left( \frac{\log(2s^*E e^t )}{N_0} \right)^2,
\end{align}
holds for all $\bbeta\in\mathbb S$ on the joint event.  {The joint event above} is contained in $\mathcal A_{1,t}\cap\mathcal C_6(t)$.
By Lemma~\ref{lem:empirical-localization}, the empirical minimum is
attained and every global minimizer lies in the ball of radius $B$.
Applying \eqref{eq:population-growth} at $\betahat$ and using
\eqref{eq:obj-diff}, we obtain
\begin{equation}\label{eq:error_decomposition}
\frac{\kappa_B}{4} \|\betahat - \bbeta^*\|^2 + \frac{\lambda}{2} J(\betahat) \leq F(\betahat) - F(\bbeta^*) \leq \triangle R(\betahat,\bbeta^*) + \lambda \triangle J(\betahat,\bbeta^*),
\end{equation}
where the second inequality is from $\widehat{F}(\betahat)\leq \widehat{F}(\bbeta^*)$ because $\betahat$ minimizes $\widehat{F}(\bbeta)$ over $\mathbb{S}$ by \eqref{eq:beta_hat} and $s^*\leq s$. 
Combining \eqref{eq:tr_tj_bound} and \eqref{eq:error_decomposition},
the terms $\lambda J(\betahat)/2$ cancel. Subtracting
$\kappa_B\|\betahat-\betastar\|^2/8$ from both sides and taking square roots gives
\begin{equation*}
\frac{\kappa_B}{C_{\mathrm{err}}\lambda}\|\betahat - \bbeta^*\|
\leq  \sqrt{\widetilde V(t)} +  \sqrt{\widetilde V_{\vartheta}(t)}  +  \frac{\sqrt{s^*}}{\beta_0^*} \frac{ \log(2s^*E e^t)}{{N_0}},
\end{equation*}
where $C_{\mathrm{err}}:=\sqrt{8}\max\{\sqrt{\Theta_1+16\Theta_{21}^2+\Theta_4},4\Theta_{22}, \sqrt{\Theta_5}\}$. This completes the proof.
\end{proof}

\subsubsection{Proof of Theorem \ref{thm:variable-selection}}\label{proof-thm:variable-selection}
\begin{proof}
The first two terms in \eqref{cond-N0-variable-selection} imply
\eqref{lower-bd-ne-min}, so the joint event and the localization
conclusion from the proof of Theorem~\ref{thm:l2-error-bound} apply.
By Lemma~\ref{lem:empirical-localization}, it suffices to consider
$\bbeta\in\mathbb S$ with $\|\bbeta\|<B$.
Let $d_S=0$ for $S\notin\mathbb T_s$.
Similar to the decomposition in \eqref{eq:obj-diff}, we have
\begin{equation}\label{eq:f_decomp}
\widehat{F}(\bbeta) - \widehat{F}(\bbeta^{*})
= F(\bbeta) - F(\bbeta^{*}) - \triangle R(\bbeta,\bbeta^*) - \lambda \, \triangle J(\bbeta,\bbeta^*).
\end{equation}
Now define three constants 
\begin{align*}
\Theta_7&:=   \Theta(16C^2,2,3,2,2)  +  \Theta(3C^2,0,1,2,2),\\[0.5ex]
\Theta_8&:=    \Theta( C,0,1,2,2),\\[0.5ex]
c_2&:=\max\left\lbrace32   \Theta_8,  24 (\Theta_7+16\Theta_{21}^2+\Theta_4) , 384 \Theta_{22}^2  \right\rbrace.  
\end{align*}
and
$$\widetilde V(t):=\frac{V(t)}{E{N_0}},\qquad  \widetilde V_{\vartheta}(t):= \frac{V(\vartheta(t))}{{N_0}}.$$
 {Since $V(t)/E\le V(\vartheta(t))$, the condition $N_0\ge c_2N_3(t)$ implies all five bounds below.}
\begin{equation}\label{eq:nbar_condition}
  N_0 \geq c_2 \max\left\lbrace  \frac{ \lambda V(\vartheta(t)) }{\kappa_B (\beta_{0}^{*})^2}, \frac{ \lambda V(t)}{E\kappa_B \inf_{\substack{S \in \mathbb{T}_s }}  {d}_S}, \frac{\lambda V(\vartheta(t))}{\kappa_B\inf_{\substack{S \in \mathbb{T}_s }}  {d}_S}, \frac{ \lambda^2   V(t)}{E (\kappa_B \beta_0^*)^2},  \frac{\lambda^2 V(\vartheta(t))}{(\kappa_B \beta_0^*)^2}\right\rbrace. 
\end{equation}
We have shown   $\mathcal{A}_t$ defined in \eqref{eq:At} occurs with probability at least $1 - 9{\rm exp}(-t)$. Next we refine the bounds for $I_1$ in \eqref{eq:l2EB-I1} and for $I_5$ in \eqref{eq:l2EB-I5}. It follows from \eqref{eq:l2EB-I1} that
\begin{align}\label{eq:VSP-I1}
I_1&  \leq \Theta(\lambda C,1,3/2,1,1 )  \sqrt{\widetilde V(t)} \sqrt{2\|\bDelta\|^2} + \Theta( \sqrt{\lambda } C,0,1/2,1,1 )  \sqrt{\widetilde V(t)}  \sqrt{2  \lambda J(\bbeta)}  \nonumber\\[1ex]
&\leq \frac{\Theta(16\lambda^2C^2,2,3,2,2)\widetilde V(t) }{\kappa_B} +\frac{\kappa_B\|\bDelta\|^2}{32}  + {\Theta(3\lambda C^2,0,1,2,2)} \widetilde V(t)+ \frac{\lambda J(\bbeta)}{6}\nonumber\\[1ex]
&\leq   \frac{\Theta_7 \lambda^2\widetilde V(t)}{\kappa_B} +\frac{\kappa_B \|\bDelta\|^2}{32}    + \frac{\lambda J(\bbeta)}{6},
\end{align}
where the last inequality follows from $\lambda \geq \kappa_B$.
For $I_5$, it follows from \eqref{eq:l2EB-I5} that
\begin{equation}\label{eq:VSP-I5}
\begin{aligned}
I_5 =  \frac{ \lambda \Theta_8 |K| \log(2s^*E e^t )}{N_0}
\leq   \frac{ \lambda \Theta_8\log(2s^*E e^t )}{N_0(\beta_0^*)^2}  \|\bDelta\|^2\leq \frac{\kappa_B}{32 } \|\bDelta\|^2,
\end{aligned}
\end{equation} 
where the first inequality holds by
$$|K| (\beta_0^*)^2 \leq \|\bbeta^*_{K} \|^2 =  \| \bbeta_{K} - \bbeta^*_{K} \|^2 \leq \|\bbeta - \bbeta^*\|^2,$$
and the last inequality is due to  \eqref{eq:nbar_condition} that
\begin{equation*} 
 N_0 \geq \frac{32 \Theta_8 \lambda V(\vartheta(t)) }{\kappa_B (\beta_{0}^{*})^2} \geq \frac{32 \Theta_8 \lambda \log(2s^*E e^t) }{\kappa_B (\beta_{0}^{*})^2}. 
\end{equation*}
Combining \eqref{eq:At}, \eqref{eq:l2EB-I2}, \eqref{eq:l2EB-I3}, \eqref{eq:l2EB-I4}, \eqref{eq:VSP-I1}, and \eqref{eq:VSP-I5} yields
\begin{align}\label{eq:TR_TJ}
\triangle R(\bbeta,\bbeta^*) + \lambda \triangle J(\bbeta,\bbeta^*) 
\leq~& \frac{\kappa_B \|\bDelta\|^2}{8} + \frac{\lambda J(\bbeta)}{6} \nonumber\\[1ex]
+~ & \frac{(\Theta_7+16\Theta_{21}^2+\Theta_4)\lambda^2\widetilde V(t)}{\kappa_B}   + \frac{16\Theta_{22}^2 \lambda^2\widetilde V_{\vartheta}(t)}{\kappa_B}  .
\end{align}
Inserting \eqref{eq:TR_TJ} into the decomposition \eqref{eq:f_decomp} gives
\begin{align*}
\widehat{F}(\bbeta) - \widehat{F}(\bbeta^{*})
& \ge F(\bbeta) - F(\bbeta^{*})
- (\triangle R(\bbeta,\bbeta^*) + \lambda \triangle J(\bbeta,\bbeta^*)) \\[1ex]
& \ge  \frac{\kappa_B \|\bDelta\|^2}{4} + \frac{\lambda J(\bbeta)}{6} + \frac{\lambda d_S}{6}
- (\triangle R(\bbeta,\bbeta^*) + \lambda \triangle J(\bbeta,\bbeta^*)) \\[1ex]
&\ge \frac{\kappa_B\|\bDelta\|^2 }{8} + \frac{\lambda d_S}{6} - \frac{(\Theta_7+16\Theta_{21}^2+\Theta_4)\lambda^2\widetilde V(t)}{\kappa_B}    - \frac{16\Theta_{22}^2 \lambda^2\widetilde V_{\vartheta}(t)}{\kappa_B},
\end{align*}
where the second inequality follows from \eqref{eq:population-growth}
and $J(\bbeta)\ge d_S$. 
Then for any $\bbeta$ such that $S \cap T_E \neq \emptyset$, 
\begin{equation*}
\widehat{F}(\bbeta) - \widehat{F}(\bbeta^{*})
\ge \frac{\kappa_B \|\bDelta\|^2 }{8}+ \left( \frac{\lambda}{6} -   \frac{2\lambda}{24} \right) \inf_{\substack{S \in \mathbb{T}_s }}  {d}_S > 0,
\end{equation*}
where the first inequality is due to \eqref{eq:nbar_condition} that
\begin{equation*}
    N_0 \ge  \frac{ 24 (\Theta_7+16\Theta_{21}^2+\Theta_4) \lambda V(t)}{E\kappa_B \inf_{\substack{S \in \mathbb{T}_s }}  {d}_S}\quad \text{and} \quad N_0 \ge   \frac{384 \Theta_{22}^2\lambda V(\vartheta(t))}{\kappa_B\inf_{\substack{S \in \mathbb{T}_s }} {d}_S}
\end{equation*}
 {By \eqref{eq:beta_hat}, such a $\bbeta$ cannot be a minimizer, so $\Gamma(\betahat)\subseteq\overline{T}_E $.}
For any $\bbeta$ with $S^* \not\subseteq \Gamma(\bbeta)$, it holds
$\|\bDelta\| \geq \beta_0^*>0,$ 
which by \eqref{eq:nbar_condition} indicates that
\begin{align*}
    N_0 \ge  \frac{ 24 (\Theta_7+16\Theta_{21}^2+\Theta_4) \lambda^2   V(t)}{E (\kappa_B \beta_0^*)^2}\quad \text{and} \quad N_0 \ge   \frac{384 \Theta_{22}^2\lambda^2 V(\vartheta(t))}{(\kappa_B \beta_0^*)^2}
\end{align*} 
Therefore, 
\begin{equation*}
\widehat{F}(\bbeta) - \widehat{F}(\bbeta^*)
\ge \frac{\kappa_B \|\bDelta\|^2 }{8}-  \frac{2 \kappa_B (\beta_0^*)^2}{24} 
\ge \frac{\kappa_B (\beta_0^*)^2 }{24}> 0.
\end{equation*}
 {By \eqref{eq:beta_hat}, it follows that $S^*\subseteq\Gamma(\betahat)$.} Under \eqref{cond-N0-variable-selection}, it follows that
\begin{align*}
S^*\subseteq\Gamma(\widehat{\bbeta})\subseteq \overline{T}_E 
&\qquad\text{when }s^*<s,\\
S^*=\Gamma(\widehat{\bbeta})
&\qquad\text{when }s^*=s,
\end{align*}
holds with probability at least $1 - 9{\rm exp}(-t)$, showing the desired result.
\end{proof}

 \subsection{Proofs of Theorems in Section \ref{sec:Exact Penalty Theory}} \label{sec:appendix c} 
 
\subsubsection{Proof of Theorem \ref{thm:equivalence}}\label{proof-thm:equivalence}
 \begin{proof} 
    (a) By the objective functions in \eqref{EIGLM} and \eqref{EIGLM-BD}, there are  
    \begin{equation}\label{def-F-H}
        \begin{aligned}
              \widehat{F}(\bbeta)   &=   \frac{1}{E}\sum_{e=1}^E  \left[   \widehat{L}^{(e)}(\bbeta)
    +    \lambda  \left\|  \mathbbm{1}\{\bbeta \neq {\bf 0}\} \odot  \nabla  \widehat{L}^{(e)}(\bbeta)\right\|^2 \right] ,\\     
        H(\ba ,\bb )  &=   \frac{1}{E} \sum_{e=1}^E  \left[  \widehat{L}^{(e)}(\ba \odot \bb ) +  \lambda \left\|  \ba \odot \nabla \widehat{L}^{(e)}(\ba \odot \bb )\right\|^2\right]   +  \eta   \|(\mathbf{1}-\ba) \odot\bb \|^2.
        \end{aligned}
    \end{equation}
    Note from Table \ref{tab:notation} that $\Gamma(\ba ) = \{i \in [p] \mid a_i \neq 0\}$ and $\Gamma(\bb )= \{i \in [p] \mid b_i \neq 0\}$, thereby 
    $$\Gamma(\ba \odot\bb ) =  \Gamma(\ba ) \cap \Gamma(\bb )\subseteq \Gamma(\ba ),$$
 which by \eqref{def-F-H},  $T:=\Gamma(\ba )\setminus \Gamma(\ba \odot\bb )$, $J:= \Gamma(\bb )\setminus \Gamma(\ba )$,  and $\ba\in\mathbb{F}\subseteq\{0,1\}^p$ yields that
\begin{equation}\label{gap-H-F}
 H(\ba ,\bb ) - \widehat{F}(\ba \odot\bb ) \\[1ex]
 =    \frac{1}{E} \sum_{e=1}^E  \lambda  \left\| \ba _{T} \odot (\nabla  \gfix{\widehat{L}^{(e)}}(\ba \odot \bb ))_T \right\|^2 +  \eta  \left\|\bb _{J}\right\|^2 \geq 0.
\end{equation}

(b) Let $(\widehat{\ba },\widehat{\bb })$ be a minimizer of (\ref{EIGLM-BD}) and let ${\widehat{\bbeta} =  \widehat{\ba }\odot\widehat{\bb } }$. By \eqref{gap-H-F}, $${\widehat{F}(\widehat{\bbeta}) \leq H(\widehat{\ba },\widehat{\bb })}.$$ Suppose $\widehat{\bbeta}$ is not a minimizer of \eqref{EIGLM}.
        Then there is a ${\bbeta } \in \mathbb{S}$ such that
        $\widehat{F}({\bbeta }) < \widehat{F}(\widehat{\bbeta})$.
       Now let ${\ba = \mathbbm{1}({\bbeta }\neq {\bf0})\in \mathbb{F}}$ and ${\bb = \bbeta } $, it follows  $(\mathbf{1}-\ba) \odot\bb={\bf0}.$ Substituting these into \eqref{def-F-H} leads to  $ H({\ba }, {\bb })
        = \widehat{F}({\bbeta })$.  Consequently,
        \[
        H({\ba }, {\bb })
        = \widehat{F}({\bbeta })
        < \widehat{F}(\widehat{\bbeta})
        \leq H(\widehat{\ba }, \widehat{\bb }).
        \]
   As ${\ba } \in \mathbb{F}$, the above condition contradicts the optimality of $(\widehat{\ba }, \widehat{\bb })$.

(c) Let  $\widehat{\bbeta}$ be a minimizer of (\ref{EIGLM}),  ${\widehat{\ba }=\mathbbm{1}(\widehat{\bbeta}\neq{\bf 0})\in\mathbb{F}}$, and ${\widehat{\bb }= \widehat{\bbeta}}$. Then 
  $ (\mathbf{1}-\widehat{\ba}) \odot\widehat{\bb}={\bf0}. $ Substituting these into \eqref{def-F-H} yields  $ H({\widehat{\ba }}, {\widehat{\bb }})
        = \widehat{F}({\widehat{\bbeta}})$.  Suppose that $(\widehat{\ba },\widehat{\bb })$ is not a minimizer of  \eqref{EIGLM-BD}. Then there exists $({\ba },{\bb }) \in \mathbb{F} \times \mathbb{R}^p$ such that $$  \widehat{F}(\widehat{\bbeta}) = H(\widehat{\ba },\widehat{\bb }) > H({\ba },{\bb }) \geq \widehat{F}({\ba }\odot{\bb }), $$ where the last inequality holds due to \eqref{gap-H-F}. Since ${\ba }\odot{\bb }\in\mathbb{S}$ from $({\ba },{\bb }) \in \mathbb{F} \times \mathbb{R}^p$,  the above condition contradicts with the optimality of $\widehat{\bbeta}$.
    \end{proof}

  \subsubsection{Proof of Lemma \ref{lem:H-coercivity}}
    \label{proof-lem:H-coercivity}

\begin{proof}
For any $\ba\in\mathbb{K}$ and $\bb\in\mathbb{R}^p$, define
 \begin{equation}
    \bbeta:=\ba\odot\bb,
    \qquad
    {\bf r}:=(\mathbf{1}-\ba)\odot\bb.
   \label{eq:b-decomposition}
\end{equation}
Since $\ba\in\mathbb{K}\subseteq\mathbb{S}$, we have
$ \Gamma(\bbeta)\subseteq\Gamma(\ba)$ and $\|\bbeta\|_0\leq\|\ba\|_0\leq s,$ 
thereby $\bbeta\in\mathbb{S}$. 
By Assumption~\ref{ass:hat-L-e} (P1), $\widehat R$ is continuous
and coercive on the closed set $\mathbb S$, hence bounded below there.
Namely, there is a constant $\underline R\in\mathbb R$ such that for all $\bbeta\in\mathbb S$,
\begin{equation}
    \widehat R(\bbeta)\geq \underline R.
    \label{eq:G-lower-bound}
\end{equation}
We prove \eqref{eq:H-coercive-lim} by contradiction. Suppose that
\eqref{eq:H-coercive-lim} does not hold. Then there exist a constant
$M\in\mathbb{R}$ and a sequence
$\{(\ba^k,\bb^k)\}\subseteq\mathbb{K}\times\mathbb{R}^p$ such that
\[
    \|\bb^k\|\to\infty,
    \qquad
    H(\ba^k,\bb^k)\leq M.
\]
Let $\bbeta^k:=\ba^k\odot\bb^k$ and ${\bf r}^k:=(\mathbf{1}-\ba^k)\odot\bb^k.$
Clearly, $\bbeta^k\in\mathbb{S}$. By the definition of $H$ and the
nonnegativity of the squared terms,
\[
    \widehat R(\bbeta^k)
    \leq
    H(\ba^k,\bb^k)
    \leq M.
\]
Since $\widehat R(\cdot)$ is coercive on $\mathbb{S}$, the sequence
$\{\bbeta^k\}$ must be bounded. In addition,  \eqref{eq:G-lower-bound} yields
\begin{align*}
    M
    \geq H(\ba^k,\bb^k)
    =
    \widehat R(\bbeta^k)
    +
     \frac{\lambda}{E}\sum_{e=1}^{E}
    \left\|
        \ba^k\odot\nabla\widehat L^{(e)}(\bbeta^k)
    \right\|^2
    +
    \eta\| {\bf r}^k\|^2
    \geq
    \gfix{\underline R}+\eta\| {\bf r}^k\|^2.
\end{align*}
Therefore, $\| {\bf r}^k\|^2
    \leq ({M-\gfix{\underline R}})/{\eta},$
so $\{ {\bf r}^k\}$ is bounded, which by  $\bb=\bbeta+ {\bf r}$ from \eqref{eq:b-decomposition} implies that $\{\bb^k\}$ is bounded. This contradicts
$\|\bb^k\|\to\infty$. Hence, \eqref{eq:H-coercive-lim} holds, which immediately shows the compactness of $\mathcal{L}_{\alpha}$. 
\end{proof}

 \subsubsection{Useful Lemmas}
 \begin{lemma}\label{exclude-12}
Let $(\ba^P,\bb^P)$ be a P-stationary point of  (\ref{EIGLM-EPM})
with $\tau>0$. Then
\[
a_i^P\neq \frac12,\qquad \forall~i\in[p].
\]
\end{lemma}

\begin{proof}
Suppose that $a_i^P=1/2$ for some $i\in[p]$. Let
$ {\bf g}^P:=\nabla_{\ba}H(\ba^P,\bb^P)$ and ${\bf e}_i$ denote  the $i$th column of the identity matrix. 
Since $\ba^P$ is a minimizer of problem
     \begin{align} 
       \min_{\ba\in\mathbb K} \frac{1}{2}\Big\|\ba-\left(\ba^P -\tau {\bf g}^	P\right)\Big\|^2 +  \tau \mu \varphi(\ba),  
       \end{align}
for all sufficiently small $t>0$,
$\ba^P\pm t\be_i\in\mathbb K$ and
\begin{align*}
0\le~ & \frac{1}{2}\Big\|\ba^P+t\be_i-\left(\ba^P -\tau {\bf g}^	P\right)\Big\|^2 +  \tau \mu \varphi(\ba^P+t\be_i) \\[1ex]
-~&
 \frac{1}{2}\Big\|\ba^P-\left(\ba^P -\tau {\bf g}^	P\right)\Big\|^2 +  \tau \mu \varphi(\ba^P)\\[1ex]
 =~&\frac12
\Big[
(t+\tau g_i)^2-(\tau g_i)^2
\Big]+
\tau\mu
\left[
\phi\left(\frac12+t\right)
-\phi\left(\frac12\right)
\right]\\[1ex]
 =~&\frac12
\Big[
(t+\tau g_i)^2-(\tau g_i)^2
\Big]+
\tau\mu
\left[\frac15t^2 -\frac65t 
\right].
 \end{align*}
Dividing by $t$ and letting $t\downarrow0$ yields
$g_i\ge 6\mu/5$.
Similarly, using $\ba^P-t\be_i$ gives
$g_i\le-6\mu/5$, a contradiction.
Hence $a_i^P\neq1/2$ for every $i\in[p]$.
\end{proof}

 Let $\widehat N_{\mathbb{B}^p}(\ba )$ be the regular normal cone \citep{rockafellar1998variational} of $\mathbb{B}^p$ at $\ba $. Then any $\mathbf{v} \in \widehat N_{\mathbb{B}^p}(\ba )$ satisfies
   \begin{equation}
\label{norm-cone-B}
    v_i \in
    \begin{cases}
    (-\infty, 0], & \text{if } a_i = 0, \\
    \{0\}, & \text{if } a_i \in (0, 1), \\
    [0, +\infty), & \text{if } a_i = 1.
    \end{cases}
 \end{equation}
    Let $\widehat N_{\mathbb{S}}(\ba )$ be the regular  normal cone \citep{rockafellar1998variational} of $\mathbb{S}$ at $\ba $. Then any $\bw \in \widehat N_{\mathbb{S}}(\ba )$ satisfies
   \begin{equation}
\label{norm-cone-S}
    w_i \in
    \begin{cases}
    \{0\}, & \text{if } \|\ba \|_0 < s, \\
    \{0\}, & \text{if } \|\ba \|_0 = s \text{ and } i \in \Gamma(\ba ), \\
    \mathbb{R}, & \text{if } \|\ba \|_0 = s \text{ and } i \notin \Gamma(\ba ).
    \end{cases}
 \end{equation}

    \begin{lemma}\label{thm:P-stationary_properties} 
         A $P$-stationary point $(\ba^P ,\bb^P ) \in \mathbb{K} \times \mathbb{R}^p$  of (\ref{EIGLM-EPM}) with  $\tau>0$  satisfies
        \begin{eqnarray}
        \label{eq:a-optimality-condition}
           && \mathbf{0} \in \nabla_{\ba } H(\ba^P , \bb^P ) + \mu \widehat \partial \varphi(\ba^P ) + \widehat N_{\mathbb{B}^p}(\ba^P ) + \widehat N_{ {\mathbb S}}(\ba^P ),\\[1ex]
\label{eq:b-optimality-condition}
           && \mathbf{0}  = \nabla_{\bb } H(\ba^P , \bb^P ).
        \end{eqnarray}
        Conversely,  $(\ba^P ,\bb^P )$ satisfying the above conditions is also a $P$-stationary point of (\ref{EIGLM-EPM}) with  some sufficiently small $\tau>0$. 
    \end{lemma}  
\begin{proof}
We first prove the necessity.
Let $(\ba^P,\bb^P)$ be a P-stationary point of (\ref{EIGLM-EPM}).
By Lemma~\ref{exclude-12}, $a_i^P\neq 1/2,$ for any $  i\in[p].$ 
Hence, by the definition  of $\phi$ in \eqref{spf-phi}, 
$\varphi(\ba)=\sum_{i=1}^p\phi(a_i)$ is continuously differentiable
in a neighborhood of $\ba^P$, and therefore $ \widehat{\partial}\varphi(\ba^P)
    =
    \{\nabla\varphi(\ba^P)\}.$ 
By Definition~\ref{def-P-stationarity},
$\ba^P$ is a global, and hence local, minimizer of
\[
    \min_{\ba\in\mathbb K} 
        \frac12
        \left\|
            \ba-
            \bigl(
                \ba^P-\tau
                \nabla_{\ba}H(\ba^P,\bb^P)
            \bigr)
        \right\|^2
        +
        \tau\mu\varphi(\ba) .
\]
Since the smooth part of the above objective is continuously differentiable around $\ba^P$, the regular Fermat rule gives
\begin{align*}
\mathbf0 &\in
\left.\widehat\partial_{\ba}\left[
\frac12\|\ba-(\ba^P-\tau\nabla_{\ba}H(\ba^P,\bb^P))\|^2
+\tau\mu\varphi(\ba)+\delta_{\mathbb K}(\ba)
\right]\right|_{\ba=\ba^P}\\
&=\tau\nabla_{\ba}H(\ba^P,\bb^P)
+\tau\mu\nabla\varphi(\ba^P)+\widehat N_{\mathbb K}(\ba^P).
\end{align*}
Since $\widehat N_{\mathbb K}(\ba^P)$ is a cone and $\tau>0$,
we obtain 
\begin{align}
    \boldsymbol{0}
    &\in
    \nabla_{\ba}H(\ba^P,\bb^P)
    +\mu\widehat{\partial}\varphi(\ba^P)
    +\widehat N_{\mathbb K}(\ba^P)\nonumber\\ 
    &=\nabla_{\ba}H(\ba^P,\bb^P)
    +\mu\widehat{\partial}\varphi(\ba^P) + 
    \widehat N_{\mathbb S}( {\ba^P})
    +
    \widehat N_{\mathbb B^p}( {\ba^P}).
    \label{eq:regular-normal-decomposition}
\end{align}
where the second equation follows from Corollary~2.9 of \citet{pan2017optimality} that, for any $\ba\in\mathbb{K}$,
    \begin{align}\label{normal-cone-decomp}
    \widehat N_{\mathbb{K}}(\ba ) = \widehat N_{\mathbb{S}}(\ba )+   \widehat N_{\mathbb{B}^p}(\ba ).
    \end{align}
Thus, \eqref{eq:a-optimality-condition} follows from
\eqref{eq:regular-normal-decomposition}. 

We next prove the converse.
Suppose that $(\ba^P,\bb^P)$ satisfies
\eqref{eq:a-optimality-condition} and
\eqref{eq:b-optimality-condition}.
Since $\widehat{\partial}\phi\left( 1/2\right)=\emptyset$ and  the separability gives $\widehat{\partial}\varphi(\ba^P)
    = \widehat{\partial}\phi(a_1^P)\times \widehat{\partial}\phi(a_2^P)\times \ldots \times\widehat{\partial}\phi(a_p^P)$,
\eqref{eq:a-optimality-condition} implies $a_i^P\neq 1/2,$ for any $  i\in[p].$ So $\varphi$ is continuously differentiable in a
neighborhood of $\ba^P$, and there is
\[
    \bv:=\nabla\varphi(\ba^P)
    \in\widehat{\partial}\varphi(\ba^P),\quad\text{namely},~v_i\in \widehat{\partial}\phi(a_i^P),~\forall i\in[p].
\]
Let $ \bg^P:=\nabla_{\ba}H(\ba^P,\bb^P)$.
By the expressions \eqref{norm-cone-B} and \eqref{norm-cone-S} of $\widehat N_{\mathbb B^p}$ and
$\widehat N_{\mathbb S}$, condition
\eqref{eq:a-optimality-condition} is equivalent to the following
coordinatewise conditions.
If $\|\ba^P\|_0<s$, then
\begin{equation}
    g^P_i+\mu v_i\in
    \left\{\begin{array}{ll}   
        [0,+\infty), & a_i^P=0,\\
        \{0\}, & a_i^P\in(0,1),\\
        (-\infty,0], & a_i^P=1.
    \end{array}\right.
    \label{eq:regular-case-nonsaturated}
\end{equation}
If $\|\ba^P\|_0=s$, then
\begin{equation}
    g^P_i+\mu v_i\in
   \left\{\begin{array}{ll}   
        \mathbb R, & a_i^P=0,\\
        \{0\}, & a_i^P\in(0,1),\\
        (-\infty,0], & a_i^P=1.
    \end{array}\right.
    \label{eq:regular-case-saturated}
\end{equation}
We show  the first condition in
Definition~\ref{def-P-stationarity} holds for every sufficiently
small $\tau>0$. Let
\[
    \bw_\tau
    \in
    \operatorname{Prox}^{\mathbb K}_{\tau\mu\varphi}
    \left(
        \ba^P-\tau\bg^P
    \right).
\]
Such a point exists because $\mathbb K$ is compact and the proximal
objective is lower semicontinuous. By the definition of the proximal
mapping and the feasibility of $\ba^P$, we have
\begin{equation}
     \frac12
    \left\|
        \bw_\tau-
        \left(
            \ba^P-\tau\bg^P
        \right)
    \right\|^2
    +\tau\mu\varphi(\bw_\tau) \le
    \frac12
    \left\|
        \ba^P-
        \left(
            \ba^P-\tau\bg^P
        \right)
    \right\|^2
    +\tau\mu\varphi(\ba^P).
    \label{eq:proximal-comparison}
\end{equation}
Let $d_\tau:=\|\bw_\tau-\ba^P\|$. 
Expanding the above condition, using
$\varphi(\bw_\tau)\ge0$, and applying the Cauchy--Schwarz inequality
give
\[
    d_\tau^2
    \le
    2\tau \|\bg^P\| d_\tau
    +
    2\tau\mu\varphi(\ba^P).
\]
Solving this quadratic inequality yields
\begin{equation}
    d_\tau
    \le
    \tau \|\bg^P\|+
    \sqrt{
        \tau^2\|\bg^P\|^2
        +2\tau\mu\varphi(\ba^P)
    }
    \longrightarrow0
    \qquad\text{as }\tau\downarrow0.
    \label{eq:proximal-localization}
\end{equation}
Since $a_i^P\neq1/2$ for all $i\in[p]$, there exists
$\delta_1>0$ such that whenever
$\|\ba-\ba^P\|<\delta_1$, each pair
$(a_i,a_i^P)$ lies in the same convex branch of $\phi$.
Thus, for all sufficiently small $\tau>0$,
\eqref{eq:proximal-localization} ensures that
$\bw_\tau$ and $\ba^P$ lie in the same local convex region of
$\varphi$. Therefore,
\begin{equation}
    \varphi(\bw_\tau)-\varphi(\ba^P)
    \ge
    \langle
        \bv,\bw_\tau-\ba^P
    \rangle.
    \label{eq:local-subgradient-inequality}
\end{equation}

We next show
\begin{equation}
    \left\langle
        \bg^P+\mu\bv,\bw_\tau-\ba^P
    \right\rangle
    \ge0
    \qquad
    \text{for all sufficiently small }\tau>0.
    \label{eq:q-inner-product}
\end{equation}
Case 1, $\|\ba^P\|_0<s$: 
Since $\bw_\tau\in\mathbb K\subseteq\mathbb B^p$, we have
${\bf 0}\le\bw_\tau \le {\bf 1}$, which by \eqref{eq:regular-case-nonsaturated} allows us to show that  
$\langle \bg^P+\mu\bv,\bw_\tau-\ba^P\rangle\geq 0$, proving
\eqref{eq:q-inner-product} in this case.

Case 2, $\|\ba^P\|_0=s$: 
If $s=0$, then $\mathbb K=\{\boldsymbol{0}\}$ and the desired
conclusion is immediate. Consider $s\ge1$.
Since $|\Gamma(\ba^P)|=s$ and $a_i^P>0$ for every $i\in \Gamma(\ba^P)$, define $\delta_2
    := 
    \min_{i\in \Gamma(\ba^P)}a_i^P/2
    >0.$
By \eqref{eq:proximal-localization}, for all sufficiently small
$\tau>0$, $\|\bw_\tau-\ba^P\|_\infty<\delta_2.$ 
Consequently, $w_{\tau,i}
    >
     a_i^P/2
    >0$ for any $ i\in \Gamma(\ba^P),$ 
so that $ \Gamma(\ba^P) \subseteq\Gamma(\bw_\tau).$ 
Due to $\bw_\tau\in\mathbb S$ and $|\Gamma(\ba^P)|=s$, we necessarily have
 $\Gamma(\bw_\tau)=\Gamma(\ba^P).$ 
Therefore, this condition and \eqref{eq:regular-case-saturated} result in
\begin{equation*}
    \left\langle
        \bg^P+\mu\bv,\bw_\tau-\ba^P
    \right\rangle = \left\langle
        (\bg^P+\mu\bv)_{\Gamma(\ba^P)},(\bw_\tau-\ba^P)_{\Gamma(\ba^P)}
    \right\rangle 
    \ge0. 
\end{equation*}
Hence \eqref{eq:q-inner-product} also holds when
$\|\ba^P\|_0=s$. Finally, expanding \eqref{eq:proximal-comparison} gives
\[
\begin{aligned}
    -\|\bw_\tau-\ba^P\|^2
    &\ge
    2\tau
    \left\langle
        \bg^P,\bw_\tau-\ba^P
    \right\rangle
    +
    2\tau\mu
    \bigl(
        \varphi(\bw_\tau)-\varphi(\ba^P)
    \bigr)
    \\
    &\ge
    2\tau
    \left\langle
        \bg^P+\mu\bv,
        \bw_\tau-\ba^P
    \right\rangle
    \\
    & 
    \ge0,
\end{aligned}
\]
where the  last two inequalities follow  from
\eqref{eq:local-subgradient-inequality}  and \eqref{eq:q-inner-product}.
Therefore, $\bw_\tau=\ba^P.$  
As $\bw_\tau$ was an arbitrary proximal solution, it follows that
for every sufficiently small $\tau>0$,
\[
    \ba^P
    \in
    \operatorname{Prox}^{\mathbb K}_{\tau\mu\varphi}
    \left(
        \ba^P-\tau
        \nabla_{\ba}H(\ba^P,\bb^P)
    \right).
\]
Together with \eqref{eq:b-optimality-condition}, this is precisely
Definition~\ref{def-P-stationarity}. 
\end{proof}

\subsubsection{Proof of Lemma \ref{thm:P-stationary-binary}}\label{proof-thm:P-stationary-binary}
    
\begin{proof} Suppose $\ba^P\notin\{0,1\}^p$ and let $ \bg^P:=\nabla_{\ba}H(\ba^P,\bb^P)$.  Then there is an index $i$ such that $ {a^P_i \in (0, 1)}$. By \eqref{eq:regular-case-nonsaturated} and \eqref{eq:regular-case-saturated}, there is ${v_i \in \partial \widehat \phi( a^P_i)}$ satisfying ${g^P_i = -\mu v_i}$, thereby ${|g^P_i|\geq \mu}$ from \eqref{eq:sharp_peak_subgradient_bound-phi}. 	As ${(\ba^P , \bb^P )\in\Omega(\bu,\bv)}$,  the definition of $\overline{\mu}(\bu,\bv)$ in \eqref{eq:mu_bar} yields
        \[
   \overline{\mu}(\bu,\bv) \ge  \|\bg^P\|_{\infty} \ge  |g^P_i|    \geq \mu,
        \]
which contradicts $\mu > \overline{\mu}(\bu,\bv)$. Therefore, $\ba^P$ must be binary.
\end{proof}
   
    \subsubsection{Proof of Theorem \ref{thm:stationary_properties}}
     \label{proof-first-order-theorem}
     \begin{proof}
(a) Let $(\widehat{\ba }, \widehat{\bb })$ be a local  minimizer of \eqref{EIGLM-EPM}. We first show that
\[
    \widehat a_i\neq \frac12,\qquad i\in[p].
\]
Suppose, to the contrary, that $\widehat a_i=1/2$ for some
$i\in[p]$. Since $\widehat a_i\in(0,1)$, for all sufficiently
small $t>0$, both $\widehat{\ba}+t{\bf e}_i\in\mathbb K$ 
     \text{and} $\widehat{\ba}-t{\bf e}_i\in\mathbb K,$ 
where ${\bf e}_i$ denotes the $i$th column of the identity matrix.
Moreover, by the definition of $\phi$ in \eqref{spf-phi},
\[
    \phi\Big(\frac12\pm t\Big)
    -\phi\Big(\frac12\Big)
    =
    -\frac{6t}{5} +\frac{t^2}{5}.
\]
Let $ \widehat \bg:=\nabla_{\ba}H
    (\widehat{\ba},\widehat{\bb}).$
Since $H$ is continuously differentiable,
\begin{align*}
&Q(\widehat{\ba}+t{\bf e}_i,\widehat{\bb};\mu)
-Q(\widehat{\ba},\widehat{\bb};\mu) = 
t\left(\widehat g_i- 6\mu/5\right)+o(t),
\\[1ex]
&Q(\widehat{\ba}-t{\bf e}_i,\widehat{\bb};\mu)
-Q(\widehat{\ba},\widehat{\bb};\mu)  =
t\left(-\widehat g_i- 6\mu/5\right)+o(t).
\end{align*}
Note that the two coefficients $\widehat g_i- 6\mu/5$ \text{and} $-\widehat g_i- 6\mu/5$ 
cannot both be nonnegative. Thus one of the above two feasible
directions strictly decreases $Q$ for all sufficiently small
$t>0$, contradicting the local optimality of
$(\widehat{\ba},\widehat{\bb})$. Hence, $\widehat a_i\neq 1/2$ for any $i\in[p].$
Consequently, $\varphi$ is continuously differentiable in a
neighborhood $\Omega$ of $\widehat{\ba}$ and $\widehat{\partial}\varphi(\widehat{\ba})
    =
    \{\nabla\varphi(\widehat{\ba})\}.$ 
Since $(\widehat{\ba},\widehat{\bb})$ is a local minimizer of \eqref{EIGLM-EPM}, 
the regular Fermat rule yields
\begin{align*}
\mathbf0 &\in
\left.\widehat\partial_{(\ba,\bb)}
\left[H(\ba,\bb)+\mu\varphi(\ba)
+\delta_{\mathbb K\times\mathbb R^p}(\ba,\bb)\right]
\right|_{(\ba,\bb)=(\widehat\ba,\widehat\bb)}\\
&=
\begin{pmatrix}
\nabla_{\ba}H(\widehat\ba,\widehat\bb)+\mu\nabla\varphi(\widehat\ba)\\
\nabla_{\bb}H(\widehat\ba,\widehat\bb)
\end{pmatrix}
+\widehat N_{\mathbb K\times\mathbb R^p}(\widehat\ba,\widehat\bb).
\end{align*}
where the equation holds because $H(\cdot,\cdot)+\mu\varphi(\cdot)$ is continuously differentiable around $(\widehat{\ba},\widehat{\bb})$.  
In addition, condition \eqref{normal-cone-decomp} gives 
\begin{align*}
    \widehat N_{\mathbb K\times\mathbb R^p}
    (\widehat{\ba},\widehat{\bb})
     =
    \widehat N_{\mathbb K}(\widehat{\ba})
    \times\{\boldsymbol{0}\}  =
    \left( \widehat N_{\mathbb S}(\widehat{\ba})
    +N_{\mathbb B^p}(\widehat{\ba})\right)\times\{\boldsymbol{0}\}.
\end{align*}
These give \eqref{eq:a-optimality-condition} and \eqref{eq:b-optimality-condition}, which by Lemma~\ref{thm:P-stationary_properties} shows 
$(\widehat{\ba},\widehat{\bb})$ is a P-stationary point.

        (b) According to (a),  the minimizer $(\widehat{\ba }, \widehat{\bb })$ is also a P-stationary point. Suppose $\widehat{\ba }\notin\{0,1\}^p$ and let $ \widehat \bg:=\nabla_{\ba}H
    (\widehat{\ba},\widehat{\bb}).$ Then there is an index $i$ such that $\widehat{a }_i \in (0, 1)$. By conditions \eqref{eq:regular-case-nonsaturated} and \eqref{eq:regular-case-saturated}, there is $v_i \in \partial \phi(\widehat{a }_i)$ satisfying $\widehat g_i = -\mu v_i$, thereby $|\widehat g_i|\geq \mu$ due to \eqref{eq:sharp_peak_subgradient_bound-phi}. 	Since $(\widehat{\ba }, \widehat{\bb })$ is a minimizer of \eqref{EIGLM-EPM} and $\varphi(\bu )=0$ for any $(\bu,\bv)\in\mathbb{F}\times\mathbb{R}^p$,  $$H(\bu,\bv) = H(\bu ,\bv ) + \mu\varphi(\bu ) \geq H(\widehat{\ba }, \widehat{\bb })+ \mu\varphi(\widehat \ba ) \geq H(\widehat{\ba }, \widehat{\bb }),$$  thereby  $(\widehat{\ba }, \widehat{\bb })\in\Omega(\bu,\bv)$ due to \eqref{def-Omega-ab}. This and  the definition of $\overline{\mu}(\bu, \bv)$ in \eqref{eq:mu_bar} yield
        \[
   \overline{\mu}(\bu, \bv) \ge  \|\widehat\bg\|_{\infty} \ge  |\widehat g_i|    \geq \mu,
        \]
which contradicts $\mu > \overline{\mu}(\bu, \bv)$. Therefore, $\widehat{\ba }$ must be binary. \end{proof}
\vspace{-5mm}
    \subsubsection{Proof of Theorem \ref{thm:exact_penalty}}
     \label{proof-thm:exact_penalty}
    \begin{proof}
        Let $(\widehat{\ba }, \widehat{\bb })\in \mathbb{K}\times \mathbb{R}^p$ and $(\widetilde{\ba }, \widetilde{\bb })\in \mathbb{F}\times \mathbb{R}^p$ be a minimizer of \eqref{EIGLM-EPM} with  $\mu > \overline{\mu}(\bu, \bv)$ and problem \eqref{EIGLM-SPF}, respectively. It follows from Theorem \ref{thm:stationary_properties} (b) that $\widehat{\ba } \in \{0, 1\}^p$, thereby $(\widehat{\ba }, \widehat{\bb }) \in \mathbb{F}\times \mathbb{R}^p$. Note that the feasible region of problem \eqref{EIGLM-SPF} is $\mathbb{F}\times \mathbb{R}^p$. So,
        $$H(\widetilde{\ba }, \widetilde{\bb })\leq H(\widehat{\ba }, \widehat{\bb })=H(\widehat{\ba }, \widehat{\bb })+\mu\varphi(\widehat{\ba }).$$
As both $\widetilde{\ba }, \widehat{\ba }\in\mathbb{F}\subseteq\{0, 1\}^p$, $\varphi(\widetilde{\ba })=\varphi(\widehat{\ba })=0$, which by the above condition yields
\begin{align*}
    Q(\widehat{\ba }, \widehat{\bb };\mu)&\leq Q(\widetilde{\ba }, \widetilde{\bb };\mu)
    =H(\widetilde{\ba }, \widetilde{\bb })+\mu\varphi(\widetilde{\ba })
    =H(\widetilde{\ba }, \widetilde{\bb })\\
    &\leq H(\widehat{\ba }, \widehat{\bb })
    =H(\widehat{\ba }, \widehat{\bb })+\mu\varphi(\widehat{\ba })
    =Q(\widehat{\ba }, \widehat{\bb };\mu),\end{align*}    
    where the first inequality is because $(\widehat{\ba }, \widehat{\bb })$ is a minimizer of problem \eqref{EIGLM-EPM} and  $(\widetilde{\ba }, \widetilde{\bb })\in \mathbb{F}\times \mathbb{R}^p$ is feasible to problem \eqref{EIGLM-EPM}. The above condition implies  
    \begin{align*}
    Q(\widehat{\ba }, \widehat{\bb };\mu) = Q(\widetilde{\ba }, \widetilde{\bb };\mu)
    = H(\widetilde{\ba }, \widetilde{\bb })
    =H(\widehat{\ba }, \widehat{\bb }),\end{align*}
    establishing the equivalence.
    \end{proof}
    
 \subsection{Proofs of Theorems in Section \ref{sec:algorithm}} \label{sec:appendix d} 
\subsubsection{Proof of Lemma \ref{lem:lipschitz}}\label{proof-lem:lipschitz}
 \begin{proof}
 
By \eqref{eq:G-lower-bound}, for all $\bbeta\in\mathbb S$, 
 \begin{equation}
   \widehat R(\bbeta)\geq \underline R.
     \label{hat-P-lower-bound}
\end{equation}
 
%For notational convenience, define
%\begin{equation}
%    \widehat P(\bbeta)
%    :=
%    \frac{1}{E}\sum_{e=1}^E
%    \widehat L^{(e)}(\bbeta).
%    \label{def-hat-P}
%\end{equation}
%By Assumption \ref{ass:hat-L-e}, each $\widehat L^{(e)}$ is continuous and coercive
%on $\mathbb S$. Hence, $\widehat P$ is also continuous and coercive
%on $\mathbb S$. Since $\mathbb S$ is closed, there exists a constant
%$\underline P\in\mathbb R$ such that
%\begin{equation}
%    \widehat P(\bbeta)\geq \underline P,
%    \qquad
%    \forall\,\bbeta\in\mathbb S.
%    \label{hat-P-lower-bound}
%\end{equation}

We first prove that $\Lambda_1$ is compact. Define 
\begin{equation}
     h(\bb):=
    \min_{\ba\in{\mathbb K}} H(\ba,\bb),\qquad\bbeta^k:=\ba^k\odot\bb^k,
    \qquad
    {\bf r}^k:=(\boldsymbol{1}-\ba^k)\odot\bb^k.
    \label{beta-r-Lambda1-h}
\end{equation}
Since ${\mathbb K}$ is compact and $H$ is continuous, $h$ is continuous.
Therefore,
\begin{equation*}
    \mathcal B_1
    :=
    \left\{
        \bb\in\mathbb R^p
        \ \middle|\
        h(\bb)\leq H(\ba^0,\bb^0)
    \right\} 
    \label{def-B1-Lambda1}
\end{equation*}
is closed. To show the compactness of $\Lambda_1={\mathbb K}\times\mathcal B_1$, it remains to show that $\mathcal B_1$ is bounded because ${\mathbb K}$ is compact. Suppose, to the
contrary, that $\mathcal B_1$ is unbounded. Then there exists a
sequence $\{\bb^k\}\subseteq\mathcal B_1$ such that $\|\bb^k\|\rightarrow+\infty.$ 
Since ${\mathbb K}$ is compact, for each $k$ there exists $\ba^k\in{\mathbb K}$
satisfying
\begin{equation*}
    H(\ba^k,\bb^k)
    =
    \min_{\ba\in{\mathbb K}}H(\ba,\bb^k)
    \leq
    H(\ba^0,\bb^0).
    \label{H-ak-bk-upper}
\end{equation*}
From \eqref{beta-r-Lambda1-h}, one has
\begin{equation}
    \bb^k=\bbeta^k+{\bf r}^k.
    \label{b-beta-r-Lambda1}
\end{equation}
Since $\ba^k\in{\mathbb K}$, we have
$\Gamma(\bbeta^k)\subseteq\Gamma(\ba^k)$ and thus
$\|\bbeta^k\|_0\leq s$, which implies $\bbeta^k\in\mathbb S$.
By the definition of $H$ and the nonnegativity of the squared
regularization terms,
\begin{equation}
    \widehat R(\bbeta^k)
    \leq
    H(\ba^k,\bb^k)
    \leq
    H(\ba^0,\bb^0).
    \label{P-beta-upper}
\end{equation}
Since $\widehat R$ is coercive on $\mathbb S$,
\eqref{P-beta-upper} implies that $\{\bbeta^k\}$ is bounded.
Moreover, by \eqref{hat-P-lower-bound} and $\eta>0$,
\begin{equation}
\begin{aligned}
    H(\ba^0,\bb^0)
     \geq H(\ba^k,\bb^k)  
     \geq
    \widehat R(\bbeta^k)
    +
    \eta\|{\bf r}^k\|^2  
     \geq
    \gfix{\underline R}
    +
    \eta\|{\bf r}^k\|^2.
\end{aligned}
\label{r-bound-Lambda1}
\end{equation}
Therefore, $\{{\bf r}^k\}$ is bounded. It follows from
\eqref{b-beta-r-Lambda1} that $\{\bb^k\}$ is bounded, contradicting
$\|\bb^k\|\rightarrow+\infty.$  Hence, $\mathcal B_1$ is bounded. Thus, $\mathcal B_1$ is compact, showing $\Lambda_1$ is compact.

Under Assumption \ref{ass:hat-L-e},
$H$ is continuously differentiable, and hence
$\nabla_b H$ is continuous, which implies that function  $(\ba,\bb)
    \mapsto
    \|\bb\|
    +
    c_b\|\nabla_bH(\ba,\bb)\|$ 
is continuous on the compact set $\Lambda_1$, thereby $ 0\leq\delta_0     <+\infty.$
Since ${\mathbb K}$ is compact and
$\{\bb\in\mathbb R^p:\|\bb\|\leq\delta_0\}$ is compact, so is
$ \Lambda_2$.

Finally, we establish the Lipschitz continuity of $\nabla H$ on
 {$\Lambda$}. Let $\bbeta:=\ba\odot\bb.$ 
Under  Assumption \ref{ass:hat-L-e}, $\widehat L^{(e)}$ is twice continuously
differentiable and $\nabla^2\widehat L^{(e)}$ is locally Lipschitz
continuous (LLC). Hence,
$\nabla\widehat L^{(e)}$ and
$\nabla^2\widehat L^{(e)}$ are LLC.
By the definition of $H$, both $\nabla_aH$ and $\nabla_bH$ consist
of finite sums and products of $\ba$, $\bb$,
$\nabla\widehat L^{(e)}(\bbeta)$, and
$\nabla^2\widehat L^{(e)}(\bbeta)$.
Therefore, $\nabla H$ is LLC on
$\mathbb R^{2p}$.  Since
both $\Lambda_1$ and $\Lambda_2$ are compact, so is ${\rm conv}(\Lambda_1\cup\Lambda_2)$. Then a standard finite-cover argument yields that $\nabla H$ is Lipschitz continuous on ${\rm conv}(\Lambda_1\cup\Lambda_2)$.
\end{proof}

 \subsubsection{Proof of Proposition \ref{prop:high-prob-coercivity}}\label{proof-prop:high-prob-coercivity}
 
\begin{proof}
On the event $\mathcal A_{1,t}$ of Lemma~\ref{lem:two_sided_R},
which has probability at least $1-2e^{-t}$, the risk deviation bound
\eqref{eq:A1t} holds at the origin and on   $\mathbb{N}_B$.
At these points $\|\bbeta-\betastar\|\le 2B$ because $\|\betastar\|<B$. By
\eqref{sample-coercivity}, $N_0\ge V(\vartheta(t))$ for $C\ge1$,
so the bounds in \eqref{eq:localization-W-bounds} and
$2B+(2B)^2\le 4B(1+B)$ give
\[
|\triangle R(\bbeta,\betastar)|
\le C'B(1+B)\sqrt{\frac{V(\vartheta(t))}{N_0}}
\le \frac{ \gamma_B }{2}
\]
for sufficiently large $C$. Thus for every $\btheta\in\mathbb S$
with $\|\btheta\|=B$, \eqref{def-T-R-beta} and \eqref{eq:population-coercivity}
give
\begin{align*}
\widehat R(\btheta)-\widehat R(0)
&=R(\btheta)-R(0)-\triangle R(\btheta,\betastar)
  +\triangle R(0,\betastar) \ge 2 \gamma_B - \gamma_B = \gamma_B .
\end{align*}
For $\bbeta\in\mathbb S \setminus \mathbb{N}_B$, let $r=B/\|\bbeta\|$,
so that $r\bbeta\in\mathbb{N}_B$. By convexity of $\widehat R$,
\[
r\widehat R(\bbeta)-r\widehat R(0) 
\ge \widehat R(r\bbeta)-\widehat R(0)\ge \gamma_B .
\]
Dividing by $r$ gives the claimed lower bound and proves coercivity.
\end{proof}

    \subsubsection{Proof of Lemma \ref{thm:descent}}\label{proof-thm:descent}
    
    \begin{proof} We prove the results by induction with first decomposing the following gap,
    \begin{equation}\label{gap-decom} 
    G^{k+1} := Q(\ba ^{k+1}, \bb ^{k+1}; \mu_{k+1}) - Q(\ba ^k, \bb ^k; \mu_k) = G_a^{k+1}+ G_b^{k+1} + G_\mu^{k+1} ,
    \end{equation}
    where
    \begin{align*}
        G_a^{k+1} := ~&Q(\ba ^{k+1}, \bb ^k; \mu_k) - Q(\ba ^k, \bb ^k; \mu_k), \\[0.5ex]
        G_b^{k+1}:=  ~&Q(\ba ^{k+1}, \bb ^{k+1}; \mu_k) - Q(\ba ^{k+1}, \bb ^k; \mu_k), \\[0.5ex]
        G_\mu^{k+1} := ~&Q(\ba ^{k+1}, \bb ^{k+1}; \mu_{k+1}) - Q(\ba ^{k+1}, \bb ^{k+1}; \mu_k)  = (\mu_{k+1} - \mu_k) \varphi(\ba ^{k+1}).
    \end{align*}
    In addition, we denote
     $$ \mathcal B_1
    :=\Big\lbrace \bb\in\mathbb{R}^p~\Big|~ \inf_{\ba\in \mathbb{K}} H(\ba, \bb)\leq H(\ba^0, \bb^0)  \Big\rbrace,\qquad\Lambda_1=\mathbb{K}\times\mathcal{B}_1.$$
    \underline{\color{blue} $\blacktriangleright$ $k=0$:} By the definition of $\Omega_0$ in \eqref{L-H-0} and $(\ba^0,\bb^0)\in (\mathbb{F}\times\mathbb{R}^p)\subseteq (\mathbb{K}\times\mathbb{R}^p)$, it follows that
     \begin{equation}\label{ba0-bb0-Omega}(\ba^0,\bb^0)\in\Omega_0\subseteq \Lambda_1.  \end{equation}
    For $G_a^1$, consider point $\ba^1(\tau)$ satisfying 
    \begin{equation}\label{armijo-a-tau}
    \ba^{1}(\tau) \in \text{Prox}_{\tau \mu_0 \varphi}^{\mathbb{K}} \left( \ba ^0- \tau \nabla_{\ba } H(\ba ^0, \bb ^0) \right),
    \end{equation} 
    for any $\tau>0$. Then $\ba^1(\tau)\in\mathbb{K}$. Moreover, as $\ba^0\in\mathbb{K}$, it has $\bb^0\in\mathcal{B}_1$ and thus 
    \begin{equation}\label{ba1-tau-Omega}
        (\ba^1(\tau),\bb^0)\in  \Lambda_1.
    \end{equation}
    The optimality of \eqref{armijo-a-tau} suffices to
    \[
    \mu_0 \varphi(\ba ^1(\tau)) - \mu_0 \varphi(\ba ^0) + \langle \nabla_{\ba } H(\ba ^0, \bb ^0), \ba ^1(\tau) - \ba ^0 \rangle \le -\frac{1}{2\tau} \|\ba ^1(\tau) - \ba ^0\|^2 .
    \]
From  \eqref{ba0-bb0-Omega} and \eqref{ba1-tau-Omega}, specifying $\ba=\ba ^1(\tau)$, $\ba'=\ba^0$, and $\bb=\bb'=\bb^0$ in \eqref{lip-H-uv} yields 
    \begin{align*}
    & Q(\ba ^1(\tau), \bb ^0; \mu_0) - Q(\ba ^0, \bb ^0; \mu_0)\\[1ex]
    \leq ~&  \mu_0   \varphi(\ba ^1(\tau)) -  \mu_0   \varphi(\ba ^0)  +  \langle \nabla_{\ba} H(\ba ^0, \bb ^0), \ba ^1(\tau)-\ba ^0 \rangle  + ({L_0}/{2})\|\ba ^1(\tau) - \ba ^0\|^2  \\[1ex]
    \le~&  \left({L_0}/{2}-{1}/({2\tau})\right) \|\ba ^1(\tau) - \ba ^0\|^2.
    \end{align*}
    Therefore, as long as $\tau$ satisfies  $0<\tau\leq  {1}/({L_0+2\sigma_a}),$  
    there is
    \begin{equation*} 
    Q(\ba ^1(\tau), \bb ^0; \mu_0) - Q(\ba ^0, \bb ^0; \mu_0)    \le  -\sigma_a \|\ba ^1(\tau) - \ba ^0\|^2.
    \end{equation*}
    This indicates that if
    \begin{equation}\label{range-tau-0}
    0<\tau_0 \leq  \min\left\lbrace c_a,\frac{1}{L_0+2\sigma_a}\right\rbrace =:\overline{\tau},
    \end{equation}
    then point $\ba^1=\ba^1(\tau_0)$ satisfies condition (\ref{armijo-a}), namely, 
    \begin{equation} \label{eq:a_increment_bound-0}
    G_a^1= Q(\ba ^1, \bb ^0; \mu_0) - Q(\ba ^0, \bb ^0; \mu_0)    \le  -\sigma_a \|\ba ^1 - \ba ^0\|^2.
    \end{equation} 
According to the updating rule~\eqref{armijo-a}, 
$\tau_0=c_a\beta_a^{s_0}$. Since condition~\eqref{range-tau-0}
is guaranteed whenever $\tau\leq\bar\tau$, it must be satisfied
no later than $s=
\left\lceil
\log_{\beta_a}\left( {\bar\tau}/{c_a}\right)
\right\rceil,$ where $\lceil t\rceil$ is the ceiling of $t$.
As $s_0$ is the smallest integer satisfying the line-search
condition, we have $s_0
    \leq s$, which by $0<\beta_a<1$ leads to
\begin{equation}\label{s_0-s}
    \tau_0
    =
    c_a\beta_a^{s_0}
    \geq
    c_a\beta_a^{
    \left\lceil
    \log_{\beta_a}(\bar\tau/c_a)
    \right\rceil}
    =:\underline\tau>0.
\end{equation}    
  Hence, \eqref{ba1-tau-Omega} implies
        \begin{equation}\label{ba1-tau-Omega-10}
        (\ba^1,\bb^0)\in  \Lambda_1.
    \end{equation}
%    What is more, by \eqref{eq:a_increment_bound-0},
%       \begin{equation*} 
%    H(\ba ^1, \bb ^0)\leq Q(\ba ^1, \bb ^0; \mu_0) \leq  Q(\ba ^0, \bb ^0; \mu_0) = H(\ba ^0, \bb ^0),
%    \end{equation*}  
%    which gives rise to
%    \begin{equation*}(\ba^1,\bb^0)\in\Omega_0. 
%    \end{equation*}     
    For $G_b^1$, for any given $\alpha\in(0,c_b]$,  consider point $\bb^1(\alpha)$ satisfies
    \begin{equation}
    \label{def-bb1-alpha} 
    \bb^1(\alpha)=\bb^0-\alpha \nabla_{\bb} H(\ba^1, \bb ^0), \end{equation}
    which results in $ \|\bb^1(\alpha)\|\leq \|\bb^0\|+\alpha \|  \nabla_{\bb} H(\ba^1, \bb ^0)\|\leq\delta_0,$ 
     where the second inequality is from $\alpha\in(0,c_b]$ and  \eqref{ba1-tau-Omega-10} and \eqref{L-H-0}. Therefore,
             \begin{equation}\label{ba1-bb1-Lambda-2}
        (\ba^1,\bb^1(\alpha))\in  \Lambda_2.
    \end{equation}  
    Using this and \eqref{ba1-tau-Omega-10}, specifying $\ba=\ba'=\ba^1$, $\bb=\bb ^1(\alpha)$, and $\bb'=\bb^0$ in \eqref{lip-H-uv} yields
    \begin{align*}
  ~& Q(\ba ^1, \bb ^1(\alpha); \mu_0) - Q(\ba ^1, \bb ^0; \mu_0)\\[1ex]
    = ~&H(\ba ^1, \bb ^1(\alpha)) - H(\ba ^1, \bb ^0)\\[1ex]
    \le ~&\langle \nabla_{\bb} H(\ba ^1, \bb ^0), \bb^1(\alpha)-\bb^0 \rangle + ({L_0}/{2})\|\bb^1(\alpha) - \bb^0\|^2 \\[1ex]
    = ~&\left( {L_0}/{2} - {1}/{\alpha} \right)\|\bb^1(\alpha) - \bb^0\|^2,
    \end{align*}
    where the last equality is from  \eqref{def-bb1-alpha}. Therefore, as long as $0<\alpha\leq  {2}/({L_0+2\sigma_b})$,   
    \begin{equation*} 
    Q(\ba ^1, \bb ^1(\alpha); \mu_0) - Q(\ba ^1, \bb ^0; \mu_0)  \leq   -\sigma_b\|\bb^1(\alpha) - \bb^0\|^2.
    \end{equation*} 
    This indicates that if 
    \begin{equation}\label{range-alpha-0}
    0<\alpha_0\leq \min\left\lbrace c_b,\frac{2}{L_0+2\sigma_b}\right\rbrace =: \overline{\alpha},
    \end{equation}
    then point $\bb^1=\bb^1(\alpha_0)$  satisfies  condition \eqref{armijo-b}, namely,
    \begin{equation}\label{eq:b_increment_bound-0}
    G_b^1= Q(\ba ^1, \bb ^1; \mu_0) - Q(\ba ^1, \bb ^0; \mu_0)  \leq   -\sigma_b\|\bb^1 - \bb^0\|^2.
    \end{equation} 
According to the updating rule~\eqref{armijo-b}, 
$\alpha_0= c_b\beta_b^{t_0}$. Since condition~\eqref{range-alpha-0}
is guaranteed whenever $\alpha\leq\bar\alpha$, it must be satisfied
no later than $t=
\left\lceil
\log_{\beta_b}\left( {\bar\alpha}/{c_b}\right)
\right\rceil$.
As $t_0$ is the smallest integer satisfying the line-search
condition, we have $t_0
    \leq t$, which by $0<\beta_b<1$ leads to
    \begin{equation}\label{t_0-t}
  \alpha_0=c_b\beta_b^{t_0}\geq c_b\beta_b^{ \left\lceil   \log_{\beta_b}(\overline{\alpha}/{c_b} )\right\rceil}=:\underline\alpha >0,
    \end{equation} 
    For $G^1_{\mu}$, according to update rule \eqref{eq:mu_update} for $\mu_k$, if mod$(1, k_0) = 0$ and $\varphi(\ba ^1) \neq 0$, then
       $$
        (\mu_1 - \mu_0) \varphi(\ba ^1) \leq \frac{\sigma_a}{2} \|\ba ^1 - \ba ^0\|^2.$$\vspace{-1mm}
        Otherwise, $\mu_{1} = \mu_0$, the above inequality still holds. Hence, in both cases,
        \begin{align}\label{eq:mu_increment_bound-0}
            G_\mu^1=  (\mu_{1} - \mu_0) \varphi(\ba ^1) \leq \frac{\sigma_a}{2} \|\ba ^1 - \ba ^0\|^2.
        \end{align}
    Now combining \eqref{eq:a_increment_bound-0}, \eqref{eq:b_increment_bound-0}, \eqref{eq:mu_increment_bound-0}, and  \eqref{gap-decom}, we obtain
    \begin{equation*} 
    \begin{aligned}
    G^{1}  = G_\mu^1+ G_b^1 + G_a^1  
   % & \leq -\frac{\sigma_a}{2} \|\ba ^1 - \ba ^0\|^2 -   \sigma_b  \|\bb ^1 - \bb^0\|^2\\
      \leq -\frac{\sigma_a}{2} \|\ba ^1 - \ba ^0\|^2 -  \frac{\sigma_b}{2}  \|\bb^1 - \bb ^0\|^2.
    %    & \leq -\frac{\sigma}{2} \|(\ba ^1,  \bb^1)-(\ba^0, \bb ^0)\|^2.
            \end{aligned}\end{equation*}
      This suffices to
      \begin{equation*} 
    \begin{aligned}
H(\ba ^1, \bb ^1)&\leq   Q(\ba ^1, \bb ^1; \mu_1) \leq Q(\ba ^0, \bb ^0; \mu_0)  = H(\ba ^0, \bb ^0)
            \end{aligned}\end{equation*}
 which implies that $(\ba^1, \bb^1) \in \Omega_0.$
 
    \underline{\color{blue} $\blacktriangleright$ $k\geq1$:} Since we have shown $H(\ba ^1, \bb ^1) \leq H(\ba ^0, \bb ^0)$ and $\ba^1\in \mathbb{K}$, it follows
    $$\inf_{\ba\in \mathbb{K}} H(\ba, \bb^1)\leq H(\ba^1, \bb^1)\leq H(\ba ^0, \bb ^0)$$
   this means that $\bb^1\in\mathcal{B}_1$. Consequently,   $(\ba^1,\bb^1)\in \Lambda_1$.  Then repeating the proof for the case $k=0$ can derive statements (a) and (b). Moreover, from \eqref{range-tau-0}, \eqref{s_0-s}, \eqref{range-alpha-0}, and \eqref{t_0-t}, 
    \begin{equation}\label{tau-k-alpha-k}
    \tau_k \in   [\underline\tau , c_a],\qquad \alpha_k\in  [\underline\alpha , c_b],\qquad\forall~k\geq0.
    \end{equation} 
    (c) As $(\ba^k,\bb^k)\in\Omega_0$ for any $k\geq0$ and $\Omega_0$ is compact, then $$Q(\ba^k,\bb^k;\mu_k)\geq \widehat R(\ba^k \odot \bb^k ) \geq \underline R>-\infty,$$
    where the two inequalities are from \eqref{EIGLM-EPM} and \eqref{eq:G-lower-bound}, which by  \eqref{eq:descent} shows the convergence of  $\{Q(\ba^k,\bb^k;\mu_k)\}$. Then taking the limit of both sides of \eqref{eq:descent} results in $$\lim_{k \to \infty} \|(\ba ^{k+1}, \bb ^{k+1}) - (\ba ^k, \bb ^k)\|=0.$$ Finally, by update rule \eqref{eq:mu_update}, if {\rm mod}$(k+1, k_0) = 0$ and $\varphi(\ba ^{k+1}) \neq 0$, it follows
    $$\mu_{k+1}-\mu_k \leq ({\sigma_a}/{\varepsilon}) \|\ba ^{k+1} - \ba ^{k}\|^2. $$
    Otherwise $\mu_{k+1}=\mu_k$. Hence, the above condition holds for both cases for any $k\geq0$, thereby
    \begin{align*}
    \mu_k-\mu_0&=\sum_{j=0}^{k-1}\left(\mu_{j+1}-\mu_j\right) \leq  \sum_{j=0}^{k-1} (\sigma_a/\varepsilon) \|\ba ^{j+1} - \ba ^{j}\|^2 \\[1ex] 
    &\leq  \sum_{j=0}^{k-1}\frac{2\sigma_a}{\varepsilon \sigma}\Big(Q(\ba ^{j}, \bb ^{j}; \mu_{j})-   Q(\ba ^{j+1}, \bb ^{j+1}; \mu_{j+1})\Big)\\[1ex] 
    &= \frac{2\sigma_a}{\varepsilon \sigma}\Big(Q(\ba ^{0}, \bb ^{0}; \mu_{0})-   Q(\ba ^{k}, \bb ^{k}; \mu_{k})\Big)<\infty,
    \end{align*}
    where $\sigma:=\min\{\sigma_a,\sigma_b\}$ and the second inequality is from \eqref{eq:descent}. 
    Therefore, sequence $\{\mu_k\}$ is upper bounded and non-decreasing, so it converges.
    \end{proof}
    
    \subsubsection{Proof of Theorem \ref{thm:subsequence_convergence}}\label{proof-thm:subsequence_convergence}
        
    \begin{proof} Let $(\ba^\infty,\bb^\infty)$ be an arbitrary accumulation point
of $\{(\ba^k,\bb^k)\}$. Then there exists a subsequence
$\{k_j\}$ such that
\begin{equation}
    (\ba^{k_j},\bb^{k_j})
    \to
    (\ba^\infty,\bb^\infty).
\end{equation}
 By Lemma \ref{thm:descent}, $\lim_{k\to\infty}\|\ba^{k+1} - \ba^{k}\| = 0$, thereby $\ba^{k_j+1}  
    \to
     \ba^\infty$. 
By \eqref{tau-k-alpha-k},
$\tau_{k_j}\in[\underline\tau,c_a]$. Hence, by further extracting
a subsequence if necessary, there exists
$\tau_\infty\in[\underline\tau,c_a]$ such that $\tau_{k_j}\to\tau_\infty.$
Moreover, Lemma \ref{thm:descent} (c) gives $\mu_k\to\mu_\infty$.
 Then by the update of $\ba^k$ in \eqref{armijo-a}, we have
   \begin{align*}
     \ba^{k_j+1} & \in \text{Prox}_{\tau_{k_j} \mu_{k_j} \varphi}^{\mathbb{K}} \left( \ba ^{k_j} - \tau_{k_j} \nabla_{\ba } H(\ba ^{k_j}, \bb ^{k_j}) \right)\\
     &=  \text{Prox}_{\tau_{k_j} \mu_{k_j} (\varphi + \delta_{\mathbb{K}}) }  \left( \ba ^{k_j} - \tau_{k_j} \nabla_{\ba } H(\ba ^{k_j}, \bb ^{k_j}) \right),
   \end{align*}
where the last equality is due to \eqref{def-prox-f+indicator}.   Now by Theorem~1.25 of \citet{rockafellar1998variational}, taking the limit of both sides of the above inclusion yields the inclusion,
   \begin{align*}
     \ba^\infty &\in   \text{Prox}_{\tau_{\infty} \mu_{\infty} (\varphi + \delta_{\mathbb{K}}) }  \left( \ba^\infty- \tau_{\infty} \nabla_{\ba } H(\ba^\infty, \bb^\infty) \right) \\
     &=   \text{Prox}_{\tau_{\infty} \mu_{\infty}  \varphi} ^{\mathbb{K}}  \left( \ba^\infty- \tau_{\infty} \nabla_{\ba } H(\ba^\infty, \bb^\infty) \right).
   \end{align*}
 Lemma \ref{thm:descent} (c) shows $\lim_{k\to\infty}\|\bb ^{k+1} - \bb ^{k}\| = 0$, which by \eqref{armijo-b} and $\alpha_k\in  [\underline\alpha, c_b]$ leads to
        \[
   \|\nabla_{\bb } H(\ba^\infty, \bb^\infty)\| = \lim_{{k_j}\to\infty} \|\nabla_{\bb } H(\ba ^{{k_j}+1}, \bb ^{k_j})\| \leq \lim_{{k_j}\to\infty} \|\bb ^{{k_j}+1} - \bb ^{{k_j}}\|/\underline{\alpha} =  0.
        \]
The above two conditions and Definition \ref{def-P-stationarity} mean that $(\ba^\infty, \bb^\infty)$ is a $P$-stationary point of problem \eqref{EIGLM-EPM-infty}, where $\tau=\tau_\infty$.
        Finally, $\ba^{\infty}$ is binary if $ \mu_{\infty} > \overline{\mu}_0$ from Lemma \ref{thm:P-stationary-binary}.
    \end{proof}

      \subsubsection{Proof of Theorem \ref{lem:finite_binary}}
    \label{proof-lem:finite_binary}

    \begin{proof} By Lemma \ref{thm:descent} (c), $\mu_k\to\mu_{\infty}$ and  {$\|\ba^{k+1}-\ba^k\|\to0$}, there is $k_0\geq0$ and $\epsilon>0$ such that 
    \begin{equation}\label{muk-barmu0}
    \mu_k>\overline{\mu}_0+\epsilon, \qquad  \|\ba ^{k+1}-\ba ^k\|_{\infty}\leq \tau_k \epsilon,\qquad \forall~ k\geq k_0
    \end{equation} due to $\mu_{\infty} > \overline{\mu}_0$ and 
    $\tau_k \in   [\underline\tau , c_a]$ from \eqref{tau-k-alpha-k}. 
 It follows from \eqref{armijo-a} that   \begin{equation*}
\ba^{k+1} \in \text{Prox}_{\tau_{k} \mu_k \varphi}^{\mathbb{K}} \left( \ba ^k - \tau_{k} \nabla_{\ba } H(\ba ^k, \bb ^k) \right),
\end{equation*} 
for any $k\geq0$.  By the definition of $\text{Prox}_{\tau_{k} \mu_k \varphi}^{\mathbb{K}}(\cdot)$, we have
        \begin{equation*}
            \ba^{k+1} \in \arg\min_{\bw \in \mathbb{K}} \frac{1}{2}\|\bw - (\ba^k - \tau_{k} \nabla_{\ba } H(\ba^k ,\bb^k ))\|^2 + \tau_{k} \mu_k \varphi(\bw).
        \end{equation*}
        Similar reasoning to prove Lemma \ref{exclude-12} enables us to conclude that $a^{k+1}_i\neq1/2$ for any $i\in[p]$. Then  using this and the reason to derive \eqref{eq:regular-normal-decomposition}, we have the following optimality condition of the above problem, 
        \[
        \mathbf{0} \in \ba^{k+1}  - \ba^k + \tau_{k} \nabla_{\ba } H(\ba^k ,\bb^k ) + \tau_{k} \mu_k \widehat \partial \varphi(\ba^{k+1} ) + \widehat{N}_{\mathbb{B}^p}(\ba^{k+1} ) + \widehat{N}_{ {\mathbb S}}(\ba^{k+1} ).
        \]
        If there is $i$ such that $a^{k+1}_i \in (0,1)$, then
        \[
        a^{k+1}_i - a^k_i + \tau_{k} \left[\nabla_{\ba } H(\ba^k ,\bb^k )\right]_i + \tau_{k} \mu_k v_i = 0,
        \]
        where $\mathbf{v} \in \widehat\partial \varphi(\ba^{k+1} )$. Hence, $|v_i|\geq 1$ by \eqref{eq:sharp_peak_subgradient_bound-phi} and 
        \[
        \begin{aligned}
            \tau_{k} \mu_k  \leq \left| \tau_{k} \mu_k v_i \right| &= \left| a^{k+1}_i - a^k_i + \tau_{k} \left[\nabla_{\ba } H(\ba^k ,\bb^k )\right]_i \right| \\[1ex]
            &\leq \left|a^{k+1}_i - a^k_i \right| + \tau_{k} \left| \left[\nabla_{\ba } H(\ba^k ,\bb^k )\right]_i \right| \\[1ex]
            &\leq \left|a^{k+1}_i - a^k_i \right| + \tau_{k} \overline{\mu}_0  < \tau_{k} \mu_k,  
        \end{aligned}
        \]
        where the last two inequalities follow from \eqref{eq:mu_bar} because of $(\ba^k ,\bb^k ) \in\Omega(\ba^0, \bb^0) $ and \eqref{muk-barmu0} for any $k\geq k_0$. This contradiction indicates that $\ba ^{k+1}$ is binary  for any $k\geq k_0$.  Moreover, Lemma \ref{thm:descent}(c) gives $\|\ba ^{k+1}-\ba ^k\|\to 0$, which implies that $\ba ^{k+1}\equiv\ba ^{k}\equiv\ba ^{\infty}$. 
    \end{proof}  

    \subsubsection{Proof of Theorem \ref{thm:sequence_convergence}}
    \label{proof-thm:sequence_convergence}

\begin{proof}
Let $(\ba^\infty,\bb^\infty)$ be an accumulation point of
$\{(\ba^k,\bb^k)\}$. Since $ {\mu_\infty}> {\overline{\mu}_0}$, 
Theorem~\ref{lem:finite_binary} implies that there exists
an integer $k_1>0$ such that
\begin{equation}
    \ba^k=\ba^\infty\in\{0,1\}^p,
    \qquad \forall k\ge k_1.
    \label{eq:thm9-a-identification}
\end{equation}
Moreover, by Lemma~\ref{thm:descent},
$\{(\ba^k,\bb^k)\}$ is bounded and 
\begin{equation}
    \lim_{k\to\infty}
    \|\bb^{k+1}-\bb^k\|=0.
    \label{eq:thm9-b-asymptotic-regularity}
\end{equation}

We next show that $\bb^\infty$ is the unique accumulation point of
$\{\bb^k\}$ in a neighborhood of $\bb^\infty$.
By Assumption~\ref{locally-strong-convexity}, there exist
$\gamma>0$ and a neighborhood $\mathcal N^\infty$ of
$\bb^\infty$ such that the local structure condition holds.
Consider a small convex open neighborhood 
\begin{equation}
\mathcal{N}_r^{\infty}:=\{\bb\in\mathbb{R}^p:\|\bb-\bb^\infty\|<r\}\subset\mathcal{N}^\infty.  \label{eq:thm9-convex-neighbour}
\end{equation}
Combining Assumption \ref{locally-strong-convexity} and \eqref{cal-hassian-H-b} gives
\begin{equation}
    \nabla_{\bb\bb}^2H(\ba^\infty,\bb)
    \succeq \ell_0 I,
    \qquad
    \forall \bb\in \mathcal{N}_{r}^{\infty},
    \label{eq:thm9-local-hessian}
\end{equation}
where $\ell_0:=\min\{\gamma,2\eta\}>0.$
Define $g(\bb):=H(\ba^\infty,\bb).$  
Since $(\ba^\infty,\bb^\infty)$ is an accumulation point,
Theorem~\ref{thm:subsequence_convergence}  implies that it is a
P-stationary point. Hence,
\begin{equation}
    \nabla g(\bb^\infty)
    =
    \nabla_{\bb}H(\ba^\infty,\bb^\infty)
    =
    \boldsymbol{0}.
    \label{eq:thm9-stationarity-limit}
\end{equation}
Now let $\bar{\bb}\in\mathcal{N}_{r}^{\infty}$ be any
accumulation point of $\{\bb^k\}$. By
\eqref{eq:thm9-a-identification},
$(\ba^\infty,\bar{\bb})$ is also an accumulation point of
$\{(\ba^k,\bb^k)\}$. Therefore,
Theorem~\ref{thm:subsequence_convergence}  again yields
\begin{equation}
    \nabla g(\bar{\bb})
    =
    \nabla_{\bb}H(\ba^\infty,\bar{\bb})
    =
    \boldsymbol{0}.
    \label{eq:thm9-stationarity-cluster}
\end{equation}
Since $\mathcal{N}_{r}^{\infty}$ is convex, for every
$\bb\in \mathcal{N}_{r}^{\infty}$,
\eqref{eq:thm9-local-hessian} gives
\begin{align}
&\left\langle
    \nabla g(\bb)-\nabla g(\bb^\infty),
    \bb-\bb^\infty
\right\rangle
\nonumber\\
 = &
\int_0^1
\left\langle
    \nabla^2 g
    \bigl(
        \bb^\infty+t(\bb-\bb^\infty)
    \bigr)
    (\bb-\bb^\infty),
    \bb-\bb^\infty
\right\rangle
\,dt \ge
\ell_0\|\bb-\bb^\infty\|^2.
\label{eq:thm9-strong-monotonicity}
\end{align}
Applying \eqref{eq:thm9-strong-monotonicity} with
$\bb=\bar{\bb}$ and using
\eqref{eq:thm9-stationarity-limit} and
\eqref{eq:thm9-stationarity-cluster} yield   $ 0
    \ge
    \ell_0\|\bar{\bb}-\bb^\infty\|^2$ and thus 
 \begin{equation}
    \bar{\bb}=\bb^\infty.
    \label{eq:thm9-unique-local-cluster}
\end{equation}
Thus, $\bb^\infty$ is the only accumulation point of
$\{\bb^k\}$ in
$\mathcal{N}_{r}^{\infty}$.

It remains to show that the whole sequence $\{\bb^k\}$ converges
to $\bb^\infty$. Suppose, to the contrary, that
$\bb^k\nrightarrow\bb^\infty$. Then there exists
$\varepsilon>0$ and infinitely many indices $k$ such that
\begin{equation}
    \|\bb^k-\bb^\infty\|\ge\varepsilon.
    \label{eq:thm9-nonconvergence}
\end{equation}
Set $\delta
    :=
    \min\left\{
         {\varepsilon}/{2},
        {r}/{4}
    \right\}>0.$ 
Since $\bb^\infty$ is an accumulation point of $\{\bb^k\}$,
there are infinitely many indices $n$ such that
\begin{equation}
    \|\bb^n-\bb^\infty\|<\frac{\delta}{2}.
    \label{eq:thm9-near-subsequence}
\end{equation}
On the other hand, \eqref{eq:thm9-nonconvergence}  implies that there are infinitely many indices
at which $ \|\bb^k-\bb^\infty\|\ge 2\delta.$
By \eqref{eq:thm9-b-asymptotic-regularity}, for all sufficiently
large $k$,
\begin{equation}
    \|\bb^{k+1}-\bb^k\|<\frac{\delta}{2}.
    \label{eq:thm9-small-step}
\end{equation}
We may therefore choose infinitely many sufficiently large indices
$n_j$ satisfying \eqref{eq:thm9-near-subsequence}, and for each
$n_j$ let $m_j>n_j$ be the first index such that $ \|\bb^{m_j}-\bb^\infty\|\ge\delta.$ 
By the definition of $m_j$, $\|\bb^{m_j-1}-\bb^\infty\|<\delta.$ 
Combining this with \eqref{eq:thm9-small-step} gives
\begin{align*}
    \|\bb^{m_j}-\bb^\infty\|
     \le
    \|\bb^{m_j}-\bb^{m_j-1}\|
    +
    \|\bb^{m_j-1}-\bb^\infty\| <
    \frac{\delta}{2}+\delta
    =
    \frac{3\delta}{2}.
\label{eq:thm9-annulus-upper}
\end{align*}
Hence,
\begin{equation*}
    \delta
    \le
    \|\bb^{m_j}-\bb^\infty\|
    <
     {3\delta}/{2}
    <
    r,
    \qquad \forall j.
    \label{eq:thm9-annulus}
\end{equation*}
Therefore, $\{\bb^{m_j}\}$ lies in the compact annulus
\[
    \left\{
        \bb:
        \delta\le
        \|\bb-\bb^\infty\|
        \le
         {3\delta}/{2}
    \right\}
    \subset \mathcal{N}_{r}^{\infty}.
\]
It therefore admits a convergent subsequence, still denoted by
$\{\bb^{m_j}\}$, such that $\bb^{m_j}\to\widetilde{\bb}$ 
for some $\widetilde{\bb}$ satisfying
\begin{equation}
    \delta
    \le
    \|\widetilde{\bb}-\bb^\infty\|
    \le
     {3\delta}/{2}.
    \label{eq:thm9-second-cluster}
\end{equation}
Thus $\widetilde{\bb}$ is an accumulation point of
$\{\bb^k\}$ contained in
$\mathcal{N}_{r}^{\infty}$, while
\eqref{eq:thm9-second-cluster} gives
$\widetilde{\bb}\neq\bb^\infty$.
This contradicts \eqref{eq:thm9-unique-local-cluster}.
Therefore, $\bb^k\to\bb^\infty,$  which by
\eqref{eq:thm9-a-identification} yields $(\ba^k,\bb^k)
    \to
    (\ba^\infty,\bb^\infty).$ 
\end{proof}
    \subsubsection{Proof of Theorem \ref{thm:linear_convergence}}
    \label{proof-thm:linear_convergence}

\begin{proof}
By Theorem~\ref{lem:finite_binary}, there exists an integer
$k_1>0$ such that
\begin{equation}
    \ba^k=\ba^\infty,
    \qquad \forall k\ge k_1.
    \label{eq:thm10-a-identification}
\end{equation}
Moreover, Theorem \ref{thm:sequence_convergence} yields $\bb^k\to\bb^\infty.$ 
Let $\mathcal N^\infty$ be the neighborhood of $\bb^\infty$
specified in Assumption~\ref{locally-strong-convexity}. Similar to \eqref{eq:thm9-convex-neighbour}, consider a convex neighborhood   $\mathcal{N}_r^{\infty} \subset\mathcal{N}^\infty$.
It follows from $\bb^k\to\bb^\infty$ that there exists
$k_2\ge k_1$ such that
\begin{equation*}
    \bb^k\in\mathcal N^\infty_{r},
    \qquad \forall k\ge k_2.
    \label{eq:thm10-local-region}
\end{equation*}
Define $g(\bb):=H(\ba^\infty,\bb)$ and $\ell_0:=\min\{\gamma,2\eta\}>0.$
By   Assumption  \ref{locally-strong-convexity}  and \eqref{cal-hassian-H-b}, 
\begin{equation*}
    \nabla^2 g(\bb)
    =
    \nabla_{\bb\bb}^2H(\ba^\infty,\bb)
    \succeq \ell_0 I,
    \qquad
    \forall \bb\in\mathcal N^\infty_{r}.
    \label{eq:thm10-strong-hessian}
\end{equation*}
Therefore, $g$ is $\ell_0$-strongly convex on
$\mathcal N^\infty_{r}$.
By Theorem~\ref{thm:subsequence_convergence} and Definition~\ref{def-P-stationarity},
\begin{equation}
    \nabla g(\bb^\infty)
    =
    \nabla_{\bb}H(\ba^\infty,\bb^\infty)
    =
    \boldsymbol{0}.
    \label{eq:thm10-stationarity}
\end{equation}
For any $\bb\in\mathcal N^\infty_{r}$, the strong
convexity of $g$ gives
\[
\begin{aligned}
    g(\bb)-g(\bb^\infty) &\le
    \langle
        \nabla g(\bb),
        \bb-\bb^\infty
    \rangle
    -
    \frac{\ell_0}{2}
    \|\bb-\bb^\infty\|^2 
    \le
    \frac{1}{2\ell_0}
    \|\nabla g(\bb)\|^2,
\end{aligned}
\]
where the last inequality follows from Young's inequality.
Consequently,
\begin{equation}
    \|\nabla g(\bb)\|^2
    \ge
    2\ell_0
    \bigl(
        g(\bb)-g(\bb^\infty)
    \bigr),
    \qquad
    \forall
    \bb\in\mathcal N^\infty_{r}.
    \label{eq:thm10-pl}
\end{equation}

For $k\ge k_2$, it follows from
\eqref{eq:thm10-a-identification} and the update
\eqref{armijo-b} that $\bb^{k+1}
    =
    \bb^k-\alpha_k\nabla g(\bb^k).$ 
Since $\ba^k=\ba^{k+1}=\ba^\infty$ and
$\varphi(\ba^\infty)=0$, the line-search condition
\eqref{armijo-b} reduces to
\begin{align*}
    g(\bb^{k+1})
     \le
    g(\bb^k)
    -
    \sigma_b
    \|\bb^{k+1}-\bb^k\|^2 
     \le
    g(\bb^k)
    -
    \sigma_b\alpha_k^2
    \|\nabla g(\bb^k)\|^2,
    \label{eq:thm10-armijo}
\end{align*} 
which by \eqref{eq:thm10-pl} results in
\begin{equation}
\begin{aligned}
    g(\bb^{k+1})-g(\bb^\infty)
    &\le
    \left(
        1-2\sigma_b\ell_0\alpha_k^2
    \right)
    \bigl(
        g(\bb^k)-g(\bb^\infty)
    \bigr).
\end{aligned}
    \label{eq:thm10-function-contraction-alpha}
\end{equation}
From \eqref{tau-k-alpha-k},  $\alpha_k\in  [\underline\alpha , c_b]$ for any $ k\ge0$. 
Define
\begin{equation*}
    \widehat{\alpha}
    :=
    \min
    \left\{
        \underline{\alpha},
        \frac{1}{2\sqrt{\sigma_b\ell_0}}
    \right\}>0,\qquad q
    :=
    1-2\sigma_b\ell_0\widehat{\alpha}^{\,2}.
    \label{eq:thm10-alpha-hat}
\end{equation*}
It is easy to see that $q\in(0,1)$ and 
    $\alpha_k
    \ge
    \underline{\alpha}
    \ge
    \widehat{\alpha}.$
Therefore,
\[
    1-2\sigma_b\ell_0\alpha_k^2
    \le
    1-2\sigma_b\ell_0\widehat{\alpha}^{\,2}
    =
    q.
\]
This and \eqref{eq:thm10-function-contraction-alpha} derive
\begin{equation*}
    g(\bb^{k+1})-g(\bb^\infty)
    \le
    q
    \bigl(
        g(\bb^k)-g(\bb^\infty)
    \bigr),
    \qquad
    \forall k\ge k_2.
    \label{eq:thm10-function-contraction}
\end{equation*}
By induction,
\begin{equation*}
    g(\bb^k)-g(\bb^\infty)
    \le
    q^{\,k-k_2}
    \bigl(
        g(\bb^{k_2})-g(\bb^\infty)
    \bigr),
    \qquad
    \forall k\ge k_2.
    \label{eq:thm10-function-linear}
\end{equation*}
On the other hand, by the $\ell_0$-strong convexity of $g$ and
\eqref{eq:thm10-stationarity},
\begin{equation*}
    g(\bb^k)-g(\bb^\infty)
    \ge
    \frac{\ell_0}{2}
    \|\bb^k-\bb^\infty\|^2,
    \qquad
    \forall k\ge k_2.
    \label{eq:thm10-quadratic-growth}
\end{equation*}
Combining the above two conditions gives
\begin{equation}
    \|\bb^k-\bb^\infty\|
    \le
    C q^{(k-k_2)/2},
    \qquad
    \forall k\ge k_2,
    \label{eq:thm10-b-linear}
\end{equation}
where
\begin{equation*}
    C
    :=
    \sqrt{
        \frac{2}{\ell_0}
        \bigl(
            g(\bb^{k_2})-g(\bb^\infty)
        \bigr)
    }.
    \label{eq:thm10-C}
\end{equation*}
Let $\rho:=\sqrt{q}\in(0,1).$ 
Then \eqref{eq:thm10-b-linear} becomes
\begin{equation*}
    \|\bb^k-\bb^\infty\|
    \le
    C\rho^{\,k-k_2},
    \qquad
    \forall k\ge k_2.
    \label{eq:thm10-b-rlinear}
\end{equation*}
Finally, by \eqref{eq:thm10-a-identification},
$\ba^k=\ba^\infty$ for every $k\ge k_2$. Hence,
\begin{equation*} 
    \|(\ba^k,\bb^k)-(\ba^\infty,\bb^\infty)\|
    =
    \|\bb^k-\bb^\infty\| \le
    C\rho^{\,k-k_2},
    \qquad
    \forall k\ge k_2. 
    \label{eq:thm10-linear-final}
\end{equation*}
Therefore, the sequence
$\{(\ba^k,\bb^k)\}$ converges to
$(\ba^\infty,\bb^\infty)$ at least R-linearly.
\end{proof}
\subsubsection{Proof of Theorem~\ref{thm:algorithmic-statistical-global}}\label{proof-thm:algorithmic-statistical-global}
\begin{proof} We work on the joint event $\mathcal A_{1,t}\cap\bigcap_{j=1}^{6}\mathcal C_j(t)$
from Appendix~\ref{proof-thm:l2-error-bound}. 
 
(a) By Theorems~\ref{thm:subsequence_convergence} and
\ref{lem:finite_binary}, $\ba^\infty\in\mathbb F$,
$\nabla_{\bb}H(\ba^\infty,\bb^\infty)=0$, and
$\varphi(\ba^\infty)=0$. Therefore, 
\begin{equation}\label{eq:algorithmic-compare}
\widehat F(\bbeta^\infty)
\le H(\ba^\infty,\bb^\infty)
=Q(\ba^\infty,\bb^\infty;\mu_\infty)
\le Q(\ba^0,\bb^0;\mu_0)=H(\ba^0,\bb^0),
\end{equation}
where the first inequality  follows from 
Theorem~\ref{thm:equivalence}(a), the penultimate inequality follows from the descent property
in Lemma~\ref{thm:descent}, and the last equality uses
$\ba^0\in\mathbb F$. The localization argument in the proof of
Lemma~\ref{lem:empirical-localization} establishes, on the
high-probability event used for Theorem~\ref{thm:l2-error-bound},
\[
\widehat F(\bbeta)\ge\widehat F(\betastar)+ \gamma_B ,
\qquad \bbeta\in\mathbb S\setminus\mathbb N_B.
\]
Thus \eqref{eq:algorithmic-reference-gap} with $\delta< \gamma_B $
implies $\bbeta^\infty\in\mathbb S\cap\mathbb N_B$.
Using the decomposition in the proof of
Theorem~\ref{thm:l2-error-bound} and its uniform deviation bound
\eqref{eq:tr_tj_bound}, we obtain, for
$\bDelta=\bbeta^\infty-\betastar$,
\begin{align*}
\frac{\kappa_B}{4}\|\bDelta\|^2+\frac\lambda2 J(\bbeta^\infty)
&\le F(\bbeta^\infty)-F(\betastar)\\
&\le\delta+\triangle R(\bbeta^\infty,\betastar)
+\lambda\triangle J(\bbeta^\infty,\betastar)\\
&\le\delta+\frac{\kappa_B}{8}\|\bDelta\|^2
+\frac\lambda2J(\bbeta^\infty)+\mathcal E_n(t),
\end{align*}
where
\[
\mathcal E_n(t):=\frac{\lambda^2}{\kappa_B}\left[
(\Theta_1+16\Theta_{21}^2+\Theta_4)\frac{V(t)}{EN_0}
+16\Theta_{22}^2\frac{V(\vartheta(t))}{N_0}
+\frac{\Theta_5s^*}{(\beta_0^*)^2}
\left(\frac{\log(2Es^*e^t)}{N_0}\right)^2\right].
\]
Consequently, $\kappa_B\|\bDelta\|^2/8\le\delta+\mathcal E_n(t)$.
The same choice of $C_{\mathrm{err}}$ as in
Theorem~\ref{thm:l2-error-bound}, together with
$\sqrt{u+v}\le\sqrt u+\sqrt v$, proves
\eqref{eq:algorithmic-statistical-bound}. %The sufficient initialization condition follows from \eqref{eq:algorithmic-compare}.

For (b),  work on the same joint event as in the proof of Theorem~\ref{thm:variable-selection}. 
Under \eqref{cond-N0-variable-selection}, the proof of Theorem~\ref{thm:variable-selection}  gives 
\[
\widehat F(\bbeta)-\widehat F(\betastar)
\ge \frac{\kappa_B(\beta_0^*)^2}{24}
\quad \text{for all } \bbeta\in\mathbb S\cap\mathbb N_B
 \text{ with }  S^*\not\subseteq\Gamma(\bbeta).
\]
 For $\bbeta\in\mathbb S\setminus\mathbb N_B$, the localization argument in part (a) gives
$\widehat F(\bbeta)-\widehat F(\betastar)\ge\gamma_B$. 
By \eqref{eq:algorithmic-compare} and the descent inequality \eqref{eq:descent},
for every $k\ge0$,
\[
\widehat F(\bbeta^\infty)\le H(\ba^\infty,\bb^\infty)
=\lim_{j\to\infty}Q(\ba^j,\bb^j;\mu_j)
\le Q(\ba^k,\bb^k;\mu_k).
\]
Thus \eqref{eq:global-basin-condition} excludes every support omitting a true predictor.
This argument holds simultaneously for all iterates, so the index $k$ may depend on the data.
 Since $S^*\subseteq\Gamma(\bbeta^\infty) {\subseteq\Gamma(\ba^\infty)}$ and
$ {|\Gamma(\ba^\infty)|}\le s=s^*$,  both supports equal  $S^*$.
 The same two bounds imply that no true predictor can be omitted by a global minimizer $\widehat{\bbeta}$ of \eqref{eq:beta_hat}, since $\widehat F(\widehat{\bbeta})\le\widehat F(\betastar)$.
 Thus $\Gamma(\widehat{\bbeta})=S^*$ and
$H(\mathbbm{1}_{S^*},\widehat{\bbeta})=\widehat F(\widehat{\bbeta})$.
Because $\nabla_{\bb}H(\ba^\infty,\bb^\infty)=0$ and
$H(\mathbbm{1}_{S^*},\cdot)$ is convex,
\[
H(\ba^\infty,\bb^\infty)
\le H(\mathbbm{1}_{S^*},\widehat{\bbeta})
=\min_{\bbeta\in\mathbb S}\widehat F(\bbeta).
\]
The reverse inequality follows from
$\widehat F(\bbeta^\infty)\le H(\ba^\infty,\bb^\infty)$.
Thus both values equal the global SEIG optimum. By the exact
penalty equivalence, since $\mu_\infty>\overline\mu_0$,
$(\ba^\infty,\bb^\infty)$ is also globally optimal for SNLP.
Finally, Theorem~\ref{thm:l2-error-bound} gives
\eqref{eq:global-statistical-bound}.
\end{proof}

\end{document}